\documentclass[12pt]{article}

\usepackage[normalem]{ulem}
\usepackage{subcaption}
\usepackage{soul}
\input{preamble.sty}

\begin{document}

\title{Symmetry-sensitive quantum information measures in a model of charged black hole evaporation}
\author[1,2]{Giuseppe Di Giulio,}
\author[3]{Thomas K\"ogel,}
\author[3,4]{Ren\'e Meyer\textsuperscript{*,}}

\affiliation[1]{Physikalisches Institut, Universität Bonn, Nußallee 12, 53115 Bonn, Germany}
\affiliation[2]{The Oskar Klein Centre and Department of Physics, Stockholm University, AlbaNova, 106 91 Stockholm, Sweden}
\affiliation[3]{Institute for Theoretical Physics and Astrophysics and W\"urzburg-Dresden Excellence Cluster ct.qmat, Julius Maximilians University W\"urzburg, Am Hubland, 97074 Würzburg, Germany}
\affiliation[4]{Shanghai Institute for Mathematics and Interdisciplinary Sciences (SIMIS), Shanghai, 200433, China}
\emailAdd{gdigiuli@uni-bonn.de}
\emailAdd{thomas.koegel@physik.uni-wuerzburg.de}
\emailAdd{rene.meyer@uni-wuerzburg.de}

\abstract{We consider a model describing the evaporation of a charged black hole and study
the interplay between the quantum information of the emitted radiation and the
symmetries of the system. Our goal is to understand how different gauge sectors
contribute to the entanglement between the radiation and the black hole, and how
to quantify the breaking of the apparent global symmetries additionally present in our
model, which is expected to be induced by quantum gravitational effects.
We generalize the model of Penington, Shenker, Stanford and Yang by coupling
Jackiw-Teitelboim (JT) gravity to a topological BF gauge theory. This allows us
to combine the JT gravitational path integral with techniques from topological
field theory. We compute symmetry-resolved entanglement entropies to determine
how the entanglement of the radiation is split among the gauge sectors, and
relative entropies and entanglement asymmetry to quantify the breaking of the
global symmetries. The analysis is performed for a generic compact gauge group
and in both the canonical and microcanonical ensembles.
We find that radiation in distinct symmetry sectors contributes differently to
the entanglement and is associated with a charge-dependent Page time. Moreover,
we find that relative entropy and entanglement asymmetry detect the symmetry
breaking only after the Page time, when enough Hawking quanta have been
collected to characterize the evaporating black hole.
}

\begingroup
  \renewcommand{\thefootnote}{*}
  \footnotetext{Corresponding author.}
\endgroup
\maketitle


\section{Introduction}

Consider a black hole that forms from a pure state and evaporates completely. Unitarity of quantum mechanics requires the final state of the emitted Hawking radiation to be pure as well. Hawking's original semiclassical calculation, instead, predicts that the outgoing quanta are entangled with their infalling partners behind the horizon. Tracing out these partners and then evolving to the final state leaves the radiation in a mixed state for all future times \cite{Hawking:1974sw, Hawking:1976ra}. Page gave a general argument showing that, for a typical pure state of the black hole and the radiation, the entanglement entropy is controlled by the number of states available to the smaller of the two subsystems \cite{Page:1993df, Page:1993wv}. Hence, for a unitary model of black hole evaporation, the typical entanglement entropy of the Hawking radiation or the black hole must first rise and then fall back to zero. This behavior of the entanglement entropy is called the Page curve.

In the last decade, considerable advancements have been made in semiclassical models of evaporation which reproduce Page's prediction through the island prescription \cite{Penington:2019npb, Almheiri:2019hni}. The island prescription can be seen as a remnant of allowing geometries or saddle points that connect different replicas in the semiclassical gravitational path integral \cite{Penington:2019kki, Almheiri:2019qdq}. Commonly referred to as replica wormholes, these additional saddle points lead to the saturation or the falling branch of the Page curve. 
In this work, we study the interplay between black hole evaporation and the symmetries of the system. To what extent is the entanglement between a black hole charged under a gauge symmetry and the radiation it emits affected by this symmetry? How do different charges of the radiation contribute to the total entanglement? How can we quantify the breaking of the model's apparent global symmetries by quantum effects? In this work, we address some of these questions by studying a model of charged black hole evaporation.

Consider an electrically neutral state of a black hole and its radiation.
If we now measure the charge $q$ of the radiation, the gauge constraint fixes the charge of the remaining black hole to be $-q$. Although Gauss's law fixes their sum to zero, the subsystem charges may generally fluctuate. Correspondingly, the reduced density matrix of the radiation decomposes into charge sectors and the von Neumann entropy in different sectors corresponds to the symmetry-resolved entanglement entropy \cite{Laflorencie:2014cem,Goldstein:2017bua,Castro-Alvaredo:2024azg}. For several many-body systems and quantum field theories, it was observed that symmetry-resolved entanglement entropies satisfy entanglement equipartition, i.e. are independent of the charge sector at leading order in the ultraviolet cutoff \cite{Xavier:2018kqb, Murciano:2019wdl,Bonsignori:2019naz,Calabrese:2020tci, Zhao:2020qmn,Calabrese:2021wvi,Ares:2022hdh,Magan:2021myk,Weisenberger:2021eby,Zhao:2022wnp,DiGiulio:2022jjd,Northe:2023khz,Benedetti:2024dku}.

When we model the evaporation of a charged black hole, Page's argument can be refined by asking how each radiation charge sector contributes to the total entanglement with the black hole. Along this direction, it has been studied how the presence of a global charge affects the Page curve and its symmetry-resolution \cite{Bianchi:2019stn,Murciano:2022lsw}, while other works discuss the effect of charged emission and its distribution on the Page curve \cite{Lau:2022hvc,Li:2023zgy}. Similarly, the fluctuation entropy in Jackiw-Teitelboim (JT) gravity was studied in \cite{Milekhin:2021lmq}.
In the present manuscript, we determine the properties of the radiation entanglement entropies resolved in the gauge sectors of a model of charged black hole evaporation.

A further question regards the global symmetries of the reduced density matrix of the Hawking radiation. Quantum gravity is expected to admit no exact internal zero- or higher-form global symmetries \cite{Misner:1957mt,Polchinski:2003bq,Banks:2010zn, Harlow:2018jwu,Harlow:2020bee}\footnote{{We note that for gravitating systems coupled to a non-gravitating bath this is not necessarily the case. Explicit constructions in which the combined system admits exact global symmetries compatible with the presence of entanglement islands have recently been presented in \cite{Geng:2025gns}.}}. 
The entanglement entropy is not suitable for testing symmetry breaking due to its invariance under unitary transformations. In \cite{Chen:2020ojn}, the authors suggest and study the relative entropy, reporting a non-vanishing value caused by non-perturbative effects around the Page time, signaling measurable symmetry breaking.
To quantify the symmetry breaking, we may alternatively ask how well the state can be distinguished from another one invariant under the symmetry group. The closest invariant state in terms of the relative entropy is the group average of $\rho_R$ \cite{Gour:2009hng}. 
 The relative entropy between this symmetrization and the original state is known as entanglement asymmetry \cite{Ares:2022koq}. This quantity has already been used to study the breaking of an apparent $\mathrm{U}(1)$ symmetry of Hawking radiation in random-state models of black hole evaporation \cite{Ares:2023ggj,Russotto:2024pqg}. {Random states, which reproduce the Page curve, have also been realized experimentally on a superconducting quantum processor, where their entanglement and symmetry properties have been measured~\cite{Yang:2026fnq}}.

To study the symmetry-resolution into gauge sectors of the radiation entanglement entropy and to quantify the breaking of global symmetries due to quantum gravity effects in the evaporation of a charged black hole, we consider a generalization of the model of Penington, Shenker, Stanford and Yang (PSSY) \cite{Penington:2019kki}. In the original model, a JT gravity black hole with an end-of-the-world (EOTW) brane is entangled with an auxiliary radiation system. Each of the $k$ orthogonal radiation states is paired with a black hole state prepared with a particular brane flavor. The elements of the reduced density matrix of the radiation $\rho_R$ are proportional to the overlaps of these black hole states, which are in turn computed via the gravitational path integral.
Although the ensemble-averaged overlap vanishes for different flavors, its powers receive contributions from connected replica geometries after ensemble-averaging \cite{Penington:2019kki}. By varying $k$ as a time parameter, we can identify when the replica geometries become relevant in the radiation entropy. The planar resolvent method gives access to the spectrum throughout this crossover \cite{Penington:2019kki}, allowing the computation of entanglement and relative entropies \cite{Kudler-Flam:2022jwd,Yu:2026ewf}.

In the generalization of the PSSY model that we consider, the JT gravity action is coupled to a BF theory with compact gauge group $G$. The Abelian case is motivated by the appearance of JT gravity coupled to an electromagnetic $\mathrm{U}(1)$ field in the near-horizon description of near-extremal Reissner–Nordström black holes \cite{Iliesiu:2020qvm}. For our choice of mixed boundary conditions, the BF model dynamics is that of a particle moving on the group manifold of $G$. Irreducible representations and their matrix indices label its states, and the energy of a representation is proportional to its quadratic Casimir $\mathcal{C}(Q)$ \cite{Iliesiu:2019lfc, Kapec:2019ecr}.
Hence, we can use states already present in the BF theory to specify the charge on the EOTW brane without introducing further fictitious brane flavors. At fixed topology, we find that the gravitational and gauge sector amplitudes factorize. Higher moments of these amplitudes may then be obtained by cut-and-glue techniques which are standard in topological field theories \cite{Witten:1991we, Kapec:2019ecr}.

When considering a bipartition of this model, we have to deal with the subtleties introduced by the gauge constraint. We follow the approach from \cite{Donnelly:2016auv}, where the two subsystems carry representations of a surface symmetry $G_S$ associated with the entangling surface. A gluing consistent with the gauge constraint requires invariance under the diagonal action of $G_S$. Since the charged PSSY model is two-dimensional, we can choose $G\simeq G_S$, assuming the full state to be a singlet of $G$ with vanishing total charge. 
Restricting to a sector with fixed subregion charge, the reduced density matrix carries two distinct indices, the gauge representation index and the original flavor index associated with the $k$ brane flavors.

The charged PSSY model allows for explicit computation of the radiation entanglement entropies resolved in the gauge sectors of the theory, the relative entropies between fixed-charge reduced density matrices and the entanglement asymmetry. These computations are reported in the following sections, which are organized as follows. 
First, in Sec.\,\ref{sec:reviewquantuminfo}, we review quantum information measures relevant for our analysis. In Sec.\,\ref{sec:PSSY_symmetry_def} we introduce the charged PSSY model and derive the leading contributions to the radiation entanglement entropy in each charge sector at early and late times. In Sec.\,\ref{sec:PSSY_symmetry} we exploit the symmetry-resolved resolvent method to compute the Page curves in the various charge sectors when the system is in the canonical or in the microcanonical ensemble. In Sec. \ref{sec:symmetrybreaking} we exploit relative entropy and entanglement asymmetry to test the invariance of the fixed-charge reduced density matrix of the radiation under $U(\dim Q)$ and $U(k)$. We discuss our results and possible extensions in Sec.\,\ref{sec:disc}, and we report computational details in Appendix \ref{appendix-n2n3}.

\section{Entanglement, symmetries and their breaking}
\label{sec:reviewquantuminfo}

In this section, we review the quantum information tools we exploit in this work to study the interplay between entanglement and symmetries and quantify the symmetry breaking. 

\subsection{Entanglement in the presence of symmetries}

Consider a quantum system in a pure state $\vert\psi\rangle$, bipartite into complementary subsystems $A$ and $B$. In doing so, we assume that the Hilbert space factorizes into $\mathcal{H}=\mathcal{H}_A\otimes\mathcal{H}_B$, where the two factors contain degrees of freedom in the two complementary subsystems. The full information on the bipartite entanglement between $A$ and $B$ is encoded in the reduced density matrix of $A$, which is obtained by tracing out the degrees of freedom in $B$, namely $\rho_A={\rm Tr}_{\mathcal{H}_B}(\vert\psi\rangle\langle\psi\vert)$.

We assume that our system is endowed with a global symmetry associated with a
compact Lie group $G$. We require that the generators of $G$, $J^{(a)}$, are
local in the sense that $J^{(a)}=J^{(a)}_A+J^{(a)}_B$, where $J^{(a)}_A$ acts
non-trivially on $\mathcal H_A$ and $J^{(a)}_B$ on $\mathcal H_B$. We choose the
state $|\psi\rangle$ to be invariant under $G$, $J^{(a)}|\psi\rangle=0$ (for
$\mathrm{U}(1)$ it is enough that $|\psi\rangle$ be an eigenvector of the
charge). Since $J_A^{(a)}|\psi\rangle=-J_B^{(a)}|\psi\rangle$, tracing out $B$
gives $[\rho_A,J_A^{(a)}]=0$ for all generators, so $\rho_A$ commutes with the
Casimir operators restricted to the subsystem $A$. This fact induces a
block-diagonal structure for $\rho_A$, where the blocks $\tilde\rho_A(Q)$ are
labeled by the irreducible representations of the group $G$. In the rest of the
work, we refer to these as charge sectors.
To associate a reduced density matrix with each charge sector, we extract the trace $P(Q)={\rm Tr}\tilde\rho_A(Q)$ from the corresponding block.
Formally, we can write
\begin{equation}
\label{eq:blockdiag_structure}
   \rho_A=\bigoplus_Q \tilde\rho_A(Q)=\bigoplus_Q P(Q)\rho_A(Q) \,,
\end{equation}
where $Q$ labels the irreducible representations of $G$, $\sum_Q P(Q)=1$, and ${\rm Tr}\rho_A(Q)=1$. The quantities $P(Q)$ have the interpretation of probabilities of measuring the charge eigenvalues associated with the irreducible representation $Q$ in the subsystem $A$. 

To probe the contribution to the entanglement coming from different charge sectors, we compute the symmetry-resolved Rényi entropies
\begin{equation}
  S_A^{(n)}(Q)=\frac{1}{1-n}\log{\rm Tr}\rho^n_A(Q)=\frac{1}{1-n}\log{\rm Tr}\tilde\rho^n_A(Q)-\frac{n}{1-n}\log P(Q)  \,,
\end{equation}
and, taking the limit $n\to 1$, the symmetry-resolved entanglement entropy \cite{Laflorencie:2014cem,Goldstein:2017bua,Xavier:2018kqb}
\begin{equation}
   S_A(Q)=-{\rm Tr}\left[\rho_A(Q)\log\rho_A(Q)\right]= -\frac{{\rm Tr}\left[\tilde\rho_A(Q)\log\tilde\rho_A(Q)\right]}{P(Q)}+\log P(Q)\,.
\end{equation}
{The symmetry-resolved entanglement entropies in the presence of non-Abelian symmetry groups have been also studied in \cite{Calabrese:2021wvi,Bianchi:2024aim, Bianchi:2026bxu}.}

For later convenience, both Rényi and entanglement entropies have also been written in terms of the non-normalized fixed-charge blocks $\tilde\rho_A(Q)$.
Interestingly, the total entanglement entropy of $A$ can be decomposed into the contributions from the distinct charge sectors as
\begin{equation}
    \label{eq:EEDecomp}
    S_A=-{\rm Tr}\left[\rho_A\log\rho_A\right]=\sum_Q\left[P(Q) S_A(Q)-P(Q)\log P(Q)\right]\,.
\end{equation}
This decomposition has two terms: the weighted average of the symmetry-resolved entanglement entropy over the charge sectors (configurational entanglement) and a classical part that accounts for the correlations among different charge sectors (fluctuation entropy).

Before being used in the context of symmetry-resolved entanglement, the decomposition \eqref{eq:EEDecomp} was proposed as a way to compute the entanglement entropy in a gauge theory \cite{Donnelly:2011hn,Casini:2013rba}. Indeed, in the presence of local gauge constraints, the definition of a bipartition has subtleties due to the degrees of freedom across the entanglement surface, which can be localized inside or outside by performing a gauge transformation. To solve these ambiguities, various approaches have been proposed in the literature \cite{Donnelly:2011hn,Donnelly:2016auv,Casini:2013rba,Casini:2014aia,Casini:2015dsg,Huerta:2018xvl,Casini:2019nmu,Agon:2013iva,Ghosh:2015iwa,Soni:2015yga,Soni:2016ogt}. In \cite{Buividovich:2008gq}, it was proposed that a way to define a bipartition in a (lattice) gauge theory is to enlarge the Hilbert space to make it invariant under all the gauge transformations, including the ones that act non-trivially on the degrees of freedom at the boundary surface. Within this approach, \cite{Donnelly:2011hn} showed that the entanglement entropy can be decomposed as \eqref{eq:EEDecomp}. In the model we study in Sec.\,\ref{sec:PSSY_symmetry}, we consider the resolution with respect to a gauge symmetry. As we explain in detail,
the bipartition is intrinsic in the definition of the model we focus on. Computing the entanglement entropy via its symmetry resolution and \eqref{eq:EEDecomp}, we implicitly assume the framework of \cite{Buividovich:2008gq}, even if, due to the simplicity of the model, we do not need an extension of the Hilbert space.

In \cite{Murciano:2022lsw}, the symmetry-resolved entanglement in an ensemble of U(1)-symmetric random states has been computed, and the so-called symmetry-resolved Page curves have been obtained. These results showed that distinct charge sectors are associated with different behaviors and exhibit different Page times, when the entanglement entropy stops growing and starts to decrease. While random states are believed to capture features of black hole evaporation, the model considered in \cite{Murciano:2022lsw}, and previously in \cite{Page:1993df,Page:1993wv}, does not encode an explicit gravitational description. To fill this gap, in Sec.\,\ref{sec:PSSY_symmetry}, we determine the Page curves of JT gravity models of black hole evaporation resolved with respect to a gauge symmetry. 
Given the differences between our setup and the model considered in \cite{Murciano:2022lsw} (including the fact that the U(1) symmetry in \cite{Murciano:2022lsw} is global), it is insightful to compare their findings with those reported in this manuscript.

The entanglement entropy is not the only quantum information measure that can be symmetry-resolved. For instance, the symmetry resolution of the relative entropy was first studied in \cite{Capizzi:2021zga}. Consider two reduced density matrices $\rho_A$ and $\sigma_A$ endowed with the block-diagonal structure \eqref{eq:blockdiag_structure}. We call the (normalized) blocks $\rho_A(Q)$ and $\sigma_A(Q)$ and the corresponding probability distributions $P_\rho(Q)$ and  $P_\sigma(Q)$ respectively.
The symmetry-resolved relative entropy is defined as
\begin{equation}
  S(\rho_A(Q)\vert\vert\sigma_A(Q))=
  {\rm Tr}\left[\rho_A(Q)\log\rho_A(Q)\right]-{\rm Tr}\left[\rho_A(Q)\log\sigma_A(Q)\right]\,,
\end{equation}
and quantify the distinguishability between $\rho_A$ and $\sigma_A$ in each of the charge sectors.
In terms of the non-normalized fixed-charge blocks $\tilde\rho_A(Q)$ and $\tilde\sigma_A(Q)$ of the two reduced density matrices, the symmetry-resolved relative entropy can be rewritten as
\begin{equation}
S(\rho_A(Q)\vert\vert\sigma_A(Q))=
 \frac{ {\rm Tr}\left[\tilde\rho_A(Q)\log\tilde\rho_A(Q)\right]-{\rm Tr}\left[\tilde\rho_A(Q)\log\tilde\sigma_A(Q)\right]}{P_\rho(Q)} +\log\frac{P_\sigma(Q) }{P_\rho(Q)}\,.
\end{equation}
The total relative entropy of the two reduced density matrices is related to their symmetry-resolved contributions as
\begin{equation}
\label{eq:relativeentropydecomp}
   S(\rho_A\vert\vert\sigma_A)=
   \sum_Q
   \left[
   P_\rho(Q) S(\rho_A(Q)\vert\vert\sigma_A(Q))
   +
   P_\rho(Q) \log\frac{P_\rho(Q) }{P_\sigma(Q)}
   \right]
   \,.
\end{equation}
In the coming sections, we study these quantities in models that describe black hole evaporation. 

\subsection{Entanglement and symmetry breaking}

Determining how the presence of symmetries influences the entanglement structure of a given system is an insightful question. On the other hand, it has been shown that interesting physical behaviors can be extracted by analyzing the breaking of symmetries from the entanglement perspective, i.e., at the level of subsystems. 
For this purpose, we now allow $\rho_A$ to break the symmetry $G$. For a non-Abelian group, the breaking may occur within an irreducible representation as well as between distinct charge sectors.
As a consequence, the block-diagonal structure \eqref{eq:blockdiag_structure} breaks down due to the presence of non-vanishing off-diagonal terms.

A first way to quantify symmetry breaking is to compute the relative entropy between the reduced density matrix $\rho_A$ and the density matrix obtained after applying a symmetry transformation $U_g$, $g\in G$ \cite{Chen:2020ojn}. Indeed, if the system is symmetric under $G$, $\rho_A=U^\dagger_g \rho_A U_g$, and their relative entropy is zero. Thus, a non-vanishing relative entropy signals the breaking of the symmetry $G$.
Notice that this relative entropy can also be computed within fixed-charge sectors, i.e.\ between $\rho_A(Q)$ and $U\rho_A(Q)U^\dagger$, where $U$ need not belong to $G$ and can be taken from a different group $G'$. If $U\in G$ and the full state is $G$-symmetric, the symmetry-resolved relative entropy vanishes in every sector, since $U$ commutes with $\rho_A(Q)$. For a generic $G'\neq G$, instead, the outcome is non-trivial, and a non-vanishing value signals that $\rho_A(Q)$ is not $G'$-symmetric, i.e.\ that $G'$ is broken at the level of the subsystem $A$.

Another quantum information probe introduced to quantify symmetry breaking at the subsystem level is the entanglement asymmetry \cite{Ares:2022koq} (previously introduced in the context of resource theory in \cite{Vaccaro:2007drw,Gour:2009hng}). Unlike the aforementioned (symmetry-resolved) relative entropy, this quantity does not require studying the effect of all symmetry transformations $U_g$. To compute the entanglement asymmetry, we consider a symmetrized version of $\rho_A$. For this purpose, we 
average the reduced density matrix over the group $G$, defining
\begin{equation}
 \bar\rho_{A}\equiv \int_G dg U^{\dagger}_g  \rho_{A} U_g \,,
 \qquad
 \int_G dg = \boldsymbol{1}\,,
\end{equation}
where, by construction, $ \bar\rho_{A}$ is symmetric under the group $G$. The entanglement asymmetry is defined as a difference between entanglement entropies
\begin{equation}
\label{eq:EAsy_def}
   \Delta S_A \equiv S(\bar\rho_{A})-S(\rho_{A})\,,
\end{equation}
while its Rényi version is given by
\begin{equation}
\label{eq:RenyiEAsy_def}
   \Delta S^{(n)}_A \equiv S^{(n)}(\bar\rho_{A})-S^{(n)}(\rho_{A})\,,
\end{equation}
where $S^{(n)}$ denotes the $n$-th Rényi entropy. 
If the system is symmetric under the action of $G$, then $\bar\rho_{A}=\rho_{A}$ and $\Delta S_A=\Delta S^{(n)}_A=0$. Moreover, due to the structure of $\bar\rho_{A}$, \eqref{eq:EAsy_def} can be rewritten as the relative entropy between $\bar\rho_{A}$ and $\rho_{A}$. This implies that $\Delta S_A\geq 0$ and $\Delta S_A= 0$ if and only if $\bar\rho_{A}=\rho_{A}$, making the entanglement asymmetry a faithful symmetry-breaking detector. Although there is no direct relation to relative entropies, the same properties hold for the Rényi entanglement asymmetry \eqref{eq:RenyiEAsy_def}.

In the forthcoming sections, we use these symmetry-breaking probes to gain insight into the nature of global symmetries in toy models of black hole evaporation, including quantum corrections to classical gravity scenarios.

\section{A symmetry resolution of the black hole radiation}
\label{sec:PSSY_symmetry_def}

In this section, we consider an extension of the PSSY model \cite{Penington:2019kki} to charged EOTW branes. This generalization amounts to introducing a new conserved charge in the black hole evaporation model. It allows us to study how the entanglement between the black hole and radiation splits into distinct charge sectors.

\subsection{The charged PSSY model}
\label{sec:model_def}
The original PSSY model is a toy model of black hole evaporation consisting of two idealized subsystems, $BH$ and $R$, with $BH$ representing the black hole and $R$ representing the radiation degrees of freedom.
We assume that the total Hilbert space factorizes into the contributions $\mathcal{H}_{BH}$ and $\mathcal{H}_R$ associated with the two subsystems, i.e., $\mathcal{H}=\mathcal{H}_{BH}\otimes\mathcal{H}_R$.
Note the change in notation relative to Sec.\,\ref{sec:reviewquantuminfo}: we now call $R$ and $BH$ the subsystems we previously called $A$ and $B$.
The Hilbert space $\mathcal{H}_R$ is assumed to have dimensionality $k$. Since the dimensionality of $\mathcal{H}_R$ should increase with the amount of radiation collected after emission, we can think of the $k$ states in $\mathcal{H}_R$ as describing Hawking radiation.
By considering the $k$ radiation states and their entangled interior partners, the total state of the system is given by
\begin{align}
    \vert \Psi\rangle=\frac{1}{\sqrt{k}}\sum_{i=1}^k \vert\psi_i\rangle_{BH}\otimes\vert i\rangle_{R}.
    \label{eq:PSSYstate}
\end{align}
The index $i$ runs over all the $k$ radiation states, which in the gravitational description of the model are represented by fictitious brane flavors. Since the number of them increases with time during evaporation, here and throughout the rest of the manuscript we treat $k$ as a stand-in for time.
These flavors are orthogonal when gravity is treated perturbatively at the semiclassical level, but their overlaps acquire non-trivial contributions when nonperturbative quantum gravity corrections are included.
The reduced density matrix of the radiation region $\rho_R$ associated with this state is now given by
\begin{align}
\label{eq:PSSY_radiationRDM}
    \rho_R=\frac{1}{k}\sum_{i,j=1}^k\vert j \rangle \langle i \vert_R\times\langle \psi_i \vert \psi_j \rangle_{BH}.
\end{align}
The overlaps $\langle \psi_i \vert \psi_j \rangle_{BH}$ are genuine quantum-gravity amplitudes and are thus computed from a gravitational path integral. In the case of the PSSY model in the planar limit, this is done by evaluating the classical gravity solution of JT gravity with one boundary consisting of an EOTW brane of tension $\mu$ and the asymptotic boundary of length $\beta$. Higher moments like $\rho_R^n$ and their traces are computed by considering all possible geometries with $n$ boundaries in the gravitational path integral. Taking into account the additional index structure from the brane flavors as a boundary condition, one finds that,  in the micro-canonical ensemble, there are in fact not infinitely many of these states as $k\rightarrow\infty$, but a finite number of them. This ultimately leads to saturation of the radiation's entanglement entropy and thus to the Page curve.\\

We now extend this model to include charged EOTW branes by introducing an additional BF-model of a compact gauge group $G$ to the JT gravity action. 
The total action of the model will thus be $I_{\mathrm{JT}}+I_{\mathrm{BF}}$\footnote{The sum of the JT gravity and BF model actions appears as the effective description of the low-energy sector of near-extremal four-dimensional Reissner--Nordstr\"om black holes, including their charge fluctuations around a macroscopic charge. Here, we use the charge sectors of the BF theory to play the role of the black hole charge itself.}. On a manifold  $\mathcal{M}(g,n)$ with genus $g$, $n$ boundaries $\partial\mathcal{M}_i$, and appropriate boundary conditions, the Euclidean JT gravity action takes the form
\begin{align}
\label{eq:JTaction}
    I_{\mathrm{JT}}=-S_0\chi-\frac{1}{16\pi G_N}\int_{\mathcal{M}(g,n) }\;\sqrt{g}\,\phi(R+2)-\frac{1}{8\pi G_N}\sum_i^n\int_{\partial\mathcal{M}_i }\sqrt{h}\, \phi(K-1),
\end{align}
where $G_N$ is the two dimensional Newton's constant,  $\phi$ is the dilaton, $\chi$ is the Euler characteristic of $\mathcal{M}(g,n)$, and $S_0$ is the topological coupling. In the semiclassical regime, $S_0$, which scales as $G_N^{-1}$, is much larger than one. The BF-action instead reads
\begin{align}
\label{eq:BFaction}
    I_{\mathrm{BF}}=\frac{1}{2}\int_{\mathcal{M}(g,n) }\;\mathrm{Tr}\;BF-\frac{1}{4}\sum_i^n\int_{\partial\mathcal{M}_i }\mathrm{Tr}\;BA,
\end{align}
where $A$ is the gauge-connection, $F$ the field strength, and $B$ a scalar field.
These actions are coupled in a non-trivial manner via the gravitational path integral. However, since the total action is the sum of $I_{\mathrm{JT}}$ and $I_{\mathrm{BF}}$, their contributions to the partition function factorize if we consider a fixed term of the topological expansion.

Thus, we will focus on the properties of the quantized BF theory for now.\\

This choice of action is useful for its simplicity since it is a purely topological theory. Still, it also mimics JT gravity in the sense that JT gravity itself can be seen, at least locally, as a $SL(2,\mathbb{R})$ BF theory \cite{Mertens:2022ujr}. For a non-trivial theory in the gauge sector, we choose mixed boundary conditions on the asymptotic boundary, where we impose
\begin{align}
    \label{eq:BFbdycond}
    A_t^i\; \vert_{\partial \mathcal{M}}=B^i\; \vert_{\partial \mathcal{M}},
\end{align}
where $i$ labels a (sub)set of the generators of $G$. Depending on whether or not $i$ exhausts all generators of $G$, the Hilbert space of the model corresponds to that of either a free or constrained quantum particle moving on the group $G$ (PoG).
This is straightforward to see, since, by the bulk equations of motion, $A_\mu$ is locally pure gauge, and, therefore, it can be written as $A=g^{-1}dg$, where $g$ is a gauge transformation, i.e., an element of $G$. 
Thus, once evaluated on shell, the action \eqref{eq:BFaction}, considering for simplicity only one boundary, becomes
\begin{align}
\label{eq:onshellaction}
    I_{\mathrm{BF}}^{\mathrm{on-shell}}[g]=-\frac{1}{4}\int_{\partial\mathcal{M}} dt \Tr(g^{-1}\partial_t g)^2.
\end{align}
When all generators are fixed at the boundary, we have a free PoG action.

To construct the Hilbert space of the BF model, we observe that
for PoG models, there exists a natural choice of basis which includes orthogonal square-integrable wavefunctions $Q_{i,ab}(g)$, each corresponding to the irreducible representations $Q_{i}$ of $G$ and their elements, in turn, labeled by the pair of indices $a,b=1,\dots,\dim Q_i$. By virtue of the Schur orthogonality relation, the wavefunctions satisfy
\begin{align}
    \label{eq:Schur}
    \int dg\; Q_{i,ab}(g)Q_{j,cd}(g^{-1})=\frac{\delta_{ij}}{\dim Q_j}\delta_{ad}\delta_{bc}.
\end{align}
The corresponding completeness relation is given by
\begin{align}
    \sum_{Q,a,b}\dim Q\, Q_{ab}(g_1)Q_{ba}(g_2^{-1})=\delta_G(g_1g_2^{-1}),
\end{align}
where the delta function is defined with respect to an integration measure on the group $G$, e.g. the Haar measure.
We can restate Schur's lemma by writing the normalized wavefunctions\footnote{We only use irreducible unitary representations, hence also $\langle g \vert Q,a,b \rangle=\dim Q^{\frac{1}{2}} Q_{ba}(g^{-1})$} as
\begin{align}
    \label{eq:BFwavefunction}
    f^{Q}_{ab}(g)=\dim Q^{\frac{1}{2}} Q^*_{ab}(g)= \langle g \vert Q,a,b \rangle.
\end{align}
In this notation, $\vert g \rangle$ are eigenstates of the group elements, which also generate an orthonormal basis, while the basis vectors $\vert Q,a,b \rangle$ are the states associated with the matrix element labeled by the indices $a,b$ of the irreducible representation $Q$. These two bases can be thought of as, in spirit, position and momentum bases on the group manifold. Using the relations above, we can expand $\vert g \rangle$ in terms of the basis elements $\vert Q,a,b \rangle$ as
\begin{align}
    \vert g \rangle = \sum_{Q,a,b}\dim Q^\frac{1}{2} Q_{ab}(g)\vert Q, a,b\rangle.
    \label{eq:group_element}
\end{align}
From the on-shell action \eqref{eq:onshellaction}, in our units, we find that the Hamiltonian
\begin{align}
    H_{\rm BF}=\hat{\mathcal{C}},
\end{align}
is the quadratic Casimir of the group. Thus, the Hamiltonian acts  diagonally on the states $\vert Q,a,b \rangle$, i.e.
\begin{align}
    e^{-\beta H_{\rm BF}}\vert Q,a,b\rangle=e^{-\beta \mathcal{C}(Q)}\vert Q,a,b\rangle.
\end{align}
In analogy to the JT gravity description of the PSSY model\footnote{A pure JT gravity state of fixed brane tension/fixed representation $\mu$ is calculated by transforming from a fixed $SL(2,\mathbb{R})$ element/fixed length state via $\vert \mu \rangle = \int d\phi e^{-2\phi}e^{2\mu\phi}\vert \phi\rangle.$}, we conclude that the appropriate boundary state, which describes a brane transforming in representation $Q$ of the group $G$, is given by
\begin{align}
    \int dg\, Q^*_{ab}(g)\vert g\rangle=\sum_{Q',a',b'} \int dg Q^*_{ab}(g)\sqrt{\dim Q'}Q'_{a'b'}(g)\vert Q',a',b' \rangle=\dim Q^{-\frac{1}{2}}\vert Q, a,b\rangle.
    \label{eq:ChargeTrafo}
\end{align}
The next step is to combine the BF theory with gauge group $G$ with the PSSY model, thereby obtaining the charged PSSY model. In addition to the EOTW brane flavor label $i=1,\ldots,k$, the charged model retains a collective charge\footnote{We note that this constitutes a minimal extension of the PSSY model because it contains only the $k$ brane flavors together with their collective charge $Q$. A more refined microscopic model of charged evaporation would have to assign representations to the individual emitted quanta and keep track of all the different ways in which these representations can fuse into the total representation $Q$.} sector $Q$ and a representation index $a=1,\ldots,\dim Q$ within the irreducible representation $Q$. 
At this point, a caveat is in order. Describing a bipartite quantum system in the presence of a gauge symmetry requires care in relating the spatial bipartition to the local gauge constraint. In what follows, we follow the approach in \cite{Donnelly:2016auv}. This consists of letting the symmetry act on the index $a$ as the surface symmetry $G_S$ associated with the action of gauge transformations at the entangling surface, rather than the gauge redundancy of the complete system itself. In two-dimensional Yang-Mills theory, the surface symmetry at each entangling point is a copy of the gauge group $G$ \cite{Donnelly:2016auv}. The same identification holds for the two-dimensional BF theory with the boundary conditions considered here \cite{Mertens:2022ujr}. We may therefore use the same label $Q$ for an irreducible representation of $G$ and for the corresponding irreducible representation of $G_S$. Henceforth we will refer to both the surface and gauge symmetries simply as $G$.

\begin{figure}
\begin{subfigure}{.5\textwidth}
  \centering
  \includegraphics[width=150pt]{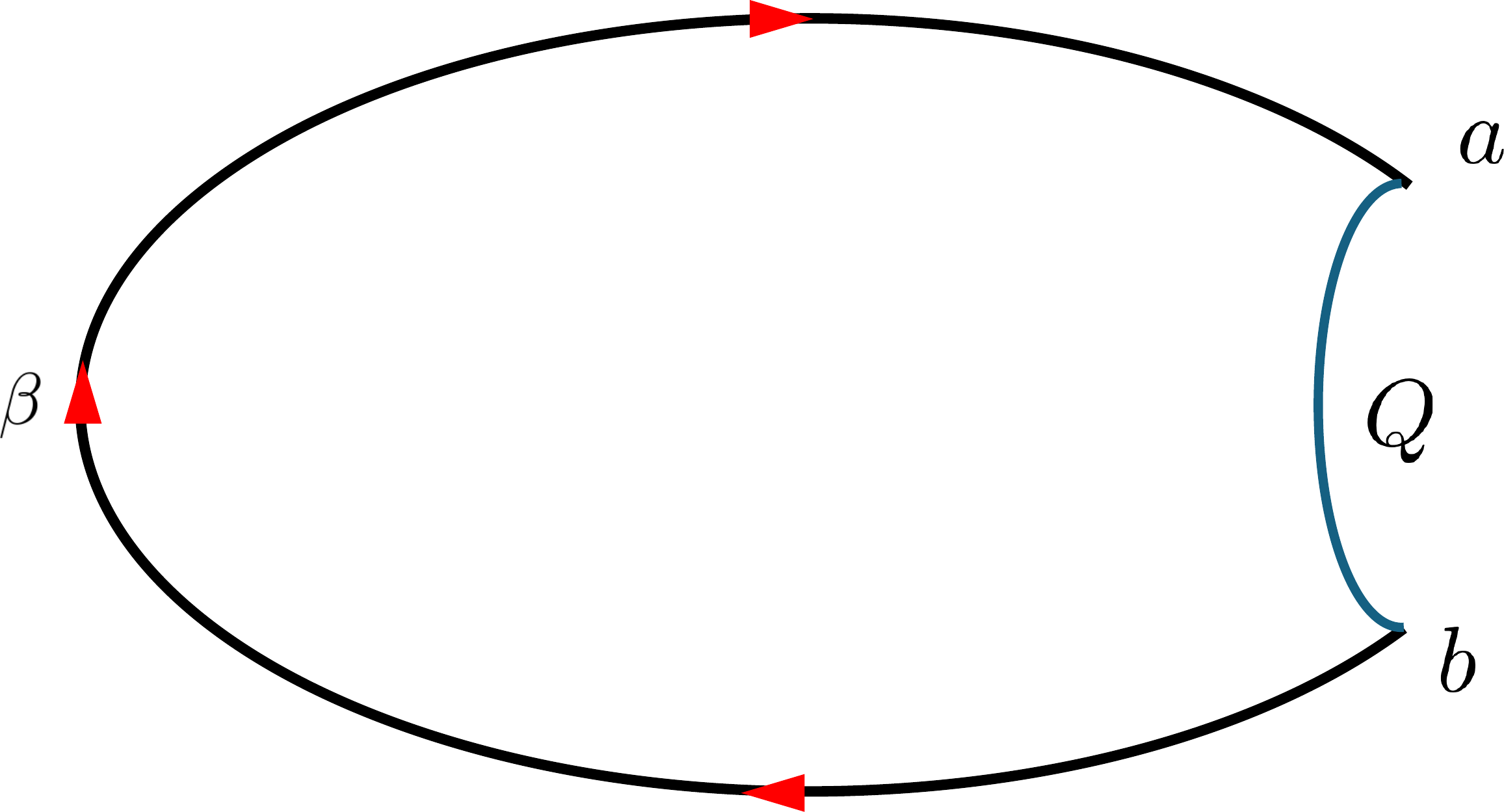}
  \caption{Radial slicing}
  \label{fig:Z1ijradial}
\end{subfigure}
\begin{subfigure}{.5\textwidth}
  \centering
  \includegraphics[width=150pt]{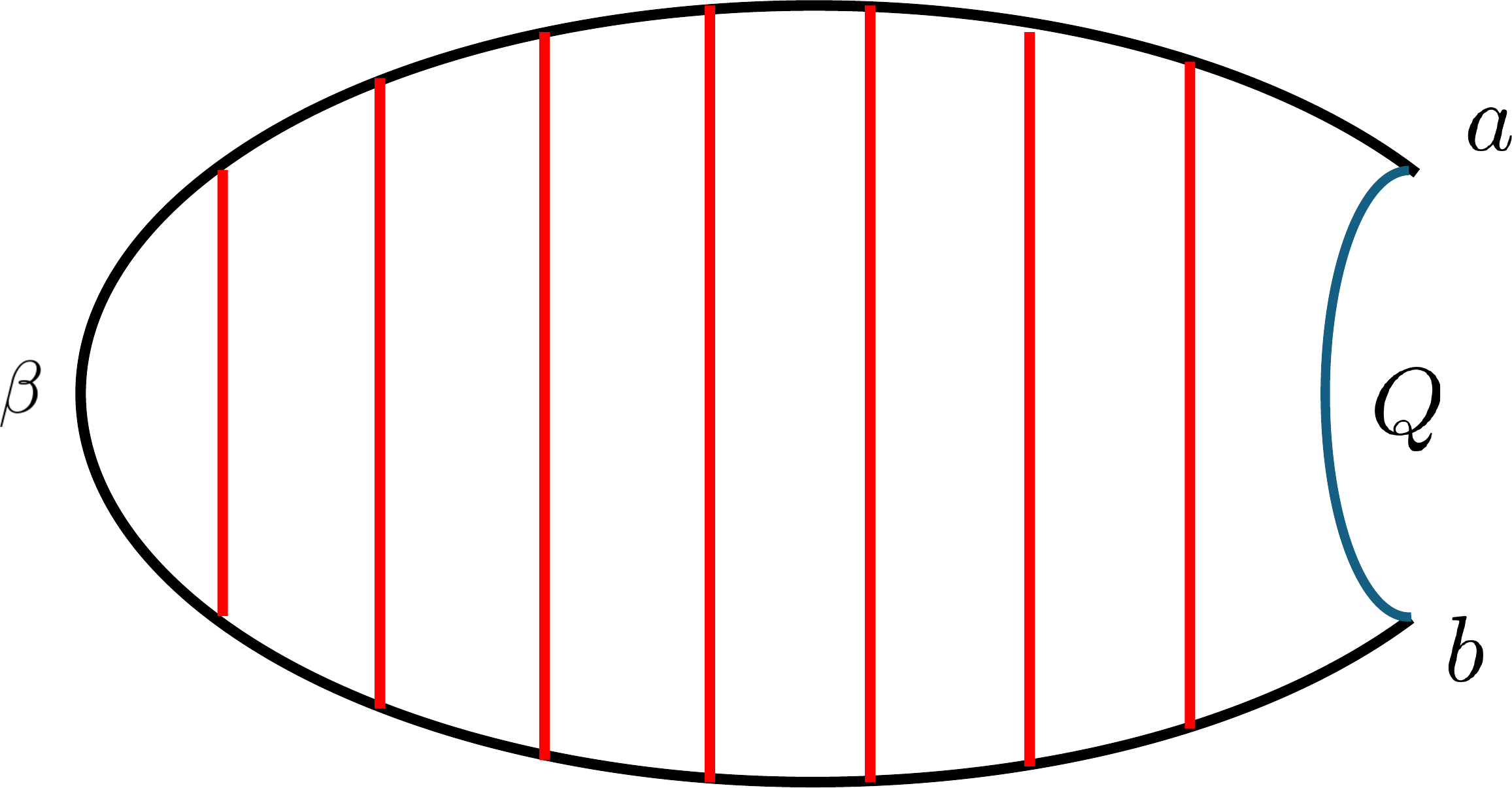}
  \caption{Vertical slicing}
  \label{fig:Z1ijvertical}
\end{subfigure}
\caption{Pictorial representation of the overlap (\ref{eq:Z1G}) in radial (\ref{fig:Z1ijradial}) and vertical (\ref{fig:Z1ijvertical}) slicing. In this work, we will use the slicing in (\ref{fig:Z1ijvertical}) since it is computationally more convenient in the presence of the charged branes that we consider.}
\label{fig:Z1ij}
\end{figure}

This interpretation requires a qualification in the charged PSSY model. The radiation system is a fiducial bath and is not obtained by dividing a microscopic BF gauge theory into spatial subregions. Consequently, the model does not contain a literal entangling surface or edge modes in the radiation system. Instead, we impose the representation-theoretic structure that such a gauge constraint would produce. In particular, we assume that the complete state is neutral, so that the black-hole and radiation sectors transform in conjugate representations $Q$ and $\bar Q$, respectively. The Hilbert space of neutral states is therefore $\bigoplus_Q \left(\mathcal{H}_{BH}^{(Q)}\otimes \mathcal{H}^{(\bar Q)}_{R}\right)^G$, where the superscript $G$ denotes the singlet subspace under the simultaneous action of $G$ on the black hole and the radiation. We denote the corresponding states by $\vert\psi_{i,a}(Q)\rangle_{BH}$ and $\vert i,a,\bar Q\rangle_R$ and write the global state as
\begin{align}
    \vert \Psi\rangle=\frac{1}{\sqrt{\mathcal{N}}}\sum_Q\sum_{a=1}^{\dim Q}\sum_{i=1}^k\vert \psi_{i,a}(Q) \rangle_{BH}\otimes\vert i,a,\bar{Q}\rangle_R,
    \label{eq:charged-state}
\end{align}
where the sum over $Q$ runs over the irreducible representations allowed in the BF sector, and $\mathcal N$ denotes the normalization.
Using the orthonormality of the radiation states in \eqref{eq:charged-state}, which is not true for the black hole states once quantum gravity corrections are included \cite{Penington:2019kki}, we find
\begin{equation}
\label{eq:tracepurestate}
 \mathrm{Tr}\left(\vert \Psi\rangle\langle\Psi\vert\right)=  \frac{1}{\mathcal{N}} \sum_Q\sum_{a=1}^{\dim Q}\sum_{i=1}^k\langle\psi_{i,a}(Q)\vert\psi_{i,a}(Q) \rangle_{BH}\,.
\end{equation}
We now graphically interpret the overlaps in \eqref{eq:tracepurestate}.
We can think of $\vert\psi_{i,a}(Q) \rangle_{BH}$ as corresponding to a boundary of length $\beta/2$, generated by Euclidean evolution, and an EOTW brane with charge $Q$ and flavor indices $a$ and $i$, the latter being the same index appearing in the PSSY model, while $a$ is associated with the irreducible representation $Q$.
Multiplying $\vert\psi_{i,a}(Q) \rangle_{BH}$ and its conjugate amounts to generating and joining two boundaries running in opposite directions via Euclidean evolution. By joining them and matching the free endpoints of the two boundaries and the endpoints of the two branes, we close the corresponding geometry, producing a diagram like the one in Fig.\,\ref{fig:Z1ijradial}. This amplitudes construction is called radial slicing.
Notice that in Fig.\,\ref{fig:Z1ijradial} the indices $a$ and $b$ within the representation $Q$ are different. To graphically reproduce $\langle\psi_{i,a}(Q)\vert\psi_{i,a}(Q) \rangle_{BH}$, we should impose $a=b$ in Fig.\,\ref{fig:Z1ijradial}.
Due to the presence of a single boundary in the corresponding geometry after the gluing, there is a single diagram contributing to $\langle\psi_{i,a}(Q)\vert\psi_{i,a}(Q) \rangle_{BH}$ in the planar limit.
As discussed above, since the JT and the BF actions are decoupled, this leads to the factorization of this contribution into a BF-model factor and a JT gravity one, which we formally write as
\begin{equation}
\label{eq:Z1_factor}
  \langle\psi_{i,a}(Q)\vert\psi_{i,a}(Q) \rangle_{BH}=Z_{1,{\rm JT}}Z^{(aa)}_{1,G}(Q)\delta_{ii}=Z_{1,{\rm JT}}Z^{(aa)}_{1,G}(Q)\,,  
\end{equation}
In the PSSY model, the overlap $\langle \psi_i \vert \psi_j \rangle_{BH}$ in \eqref{eq:PSSY_radiationRDM} without any quantum gravity corrections corresponds to imposing boundary conditions connecting an asymptotic boundary of length $\beta$ and a geodesic boundary with the EOTW brane with tension $\mu$. The corresponding overlap for the BF model is labeled by the element $Q_{ab}$ of an irreducible representation of $G$. This overlap could be alternatively constructed by scattering the identity element of $G$, with the fixed representation state corresponding to $Q_{ab}$. It reads
\begin{align}
    \label{eq:Z1G}
    Z^{(ab)}_{1,G}(Q)&\equiv\int dg\langle g\vert e^{-\beta H_{\rm BF}}Q_{ab}(g)\vert 1\rangle\\&=\sum_{Q'}\int dg Q_{ab}(g)\dim Q' \chi_{Q'}(g^{-1})e^{-\beta \mathcal{C}(Q')}
    \nonumber
    \\&\equiv
    \int dg Q_{ab}(g)\mathcal{Z}_{1,G}(g)
    =\delta_{ab}e^{-\beta \mathcal{C}(Q)},
    \nonumber
\end{align}
where $\chi_Q(g)$ denotes the character of the group element $g$ in the representation $Q$, and we have introduced the quantity $\mathcal{Z}_{1,G}(g) $ for future convenience. 
In the planar limit, where we ignore the subleading genus fluctuations from handles \cite{Penington:2019kki}, this overlap can be represented diagrammatically as shown in Fig.\,\ref{fig:Z1ijvertical}. The asymptotic boundary (black) corresponds to the identity, as there are no group elements moving on it. Instead, as discussed above, the non-trivial part of the BF model lies on the brane (teal), which therefore can take a charge value, labeled by the element $Q_{ab}$ of the irreducible representation $Q$. The operator $e^{-\beta H_{\rm BF}}$ generates the BF contribution to the Euclidean time evolution and, in \eqref{eq:Z1G}, connects the asymptotic boundary to the brane generating, together with the JT contribution, the underlying spacetime. This pictorially corresponds to generating larger and larger portions as the value of $\beta$ increases, following the red vertical lines in the figures. For this reason, we refer to this construction for the overlap as {\it vertical slicing}. The diagram computed in \eqref{eq:Z1G} is the same depicted in Fig.\,\ref{fig:Z1ijradial} and, therefore, corresponds to a different construction of it.
Given that the value of the amplitude does not depend on the construction, the radial slicing and the vertical slicing give the same result for $Z^{(aa)}_{1,G}$ in $\langle\psi_{i,a}(Q)\vert\psi_{i,a}(Q) \rangle_{BH}$.
Using the vertical slicing, \eqref{eq:Z1G} provides the BF contribution in \eqref{eq:Z1_factor}. The final amplitude of the diagram with disk topology to plug in \eqref{eq:tracepurestate} reads
\begin{equation}
\label{eq:overlap_BH}
  \langle\psi_{i,a}(Q)\vert\psi_{i,a}(Q) \rangle_{BH}=Z_{1,{\rm JT}}Z^{(aa)}_{1,G}(Q)=Z_{1,{\rm JT}}e^{-\beta \mathcal{C}(Q)}\,.
\end{equation}
Plugging this result into \eqref{eq:tracepurestate} and imposing that
$\vert\Psi \rangle$ is normalized to one, we obtain
\begin{equation}
\label{eq:normalization}
 \mathcal{N}=k Z_{1,{\rm JT}}   \sum_Q \dim Q\, e^{-\beta \mathcal{C}(Q)}\,.
\end{equation}
Now we can compute the reduced density matrix of the radiation emitted by the black hole, which reads
\begin{equation}
\label{eq:RDM_JTBF}
    \rho_R= \frac{1}{\mathcal{N}}\sum_Q\sum_{i,j=1}^k\sum^{\dim Q}_{a,b=1} \vert j,b,  \bar Q \rangle \langle i,a, \bar Q\vert_{\mathrm{R}}\times\langle \psi_{i,a}(Q) \vert \psi_{j,b}(Q) \rangle_{BH}\,.
\end{equation}
In deriving this equation, we have used that, due to the gauge symmetry induced by the BF action, overlaps between black hole states with different charge give a vanishing contribution.
The overlaps between black hole states are not explicitly evaluated inside the reduced density matrix given that, when powers of $\rho_R$ are considered, several contributions associated with multi-boundary geometries arise from the product of many overlaps via the gravitational path integral. 

The expression \eqref{eq:RDM_JTBF} suggests a decomposition of the reduced density matrix into subsystem charge sectors. More precisely, we can write
\begin{equation}
\label{eq:chargedec_rdm}
\rho_R=\sum_Q\tilde\rho_R(Q)=\sum_QP(Q)\rho_R(Q)\,,
\end{equation}
where
\begin{equation}
\label{eq:RDM_decompostions_gravity}
    \tilde\rho_R(Q)\equiv \frac{1}{\mathcal{N}}\sum_{i,j=1}^k\sum^{\dim Q}_{a,b=1} \vert j,b,  \bar Q \rangle \langle i,a, \bar Q\vert_{\mathrm{R}}\times\langle \psi_{i,a}(Q) \vert \psi_{j,b}(Q) \rangle_{BH}
\end{equation}
and
\begin{equation}
    P(Q)\equiv \frac{\dim Q e^{-\beta \mathcal{C}(Q)}}{\sum_Q \dim Q e^{-\beta \mathcal{C}(Q)}}\,.
\label{eq:probability_final expression}
\end{equation}
The quantity $P(Q)$ yields unity when summed over all the possible irreducible representations of $G$ and is interpreted as the probability of measuring the charge $\bar{Q}$ for the radiation, or equivalently $Q$ for the black hole.
Although the radiation is assumed to transform in the conjugate representation
$\bar Q$, we label each charge sector by
the irreducible representation $Q$ carried by the black hole. The two labels are
equivalent. Indeed, the state \eqref{eq:charged-state} is a singlet of $G$, so the black
hole and the radiation sit in conjugate representations, and $\dim\bar Q=\dim Q$
and $\mathcal C(\bar Q)=\mathcal C(Q)$. Hence, none of the quantities studied below
depends on this choice.

The entanglement entropies computed from $\rho_R(Q)$ are the symmetry-resolved entanglement entropies associated with the gauge symmetry of the charged PSSY model. In the next sections, we study these quantities and their physical meaning.

\subsection{Leading contributions to the symmetry-resolved entanglement entropies}
\label{subsec:leading_entropies}
In this subsection, we begin the analysis of the symmetry-resolved entanglement entropies of the charged PSSY model, i.e., the entanglement entropies of the charged reduced density matrix $\rho_R(Q)$ defined in \eqref{eq:chargedec_rdm}. These quantities are interesting not only to quantify how entanglement between the black hole and radiation splits in the various symmetry sectors, but also to reconstruct the total entanglement entropy via the sum
\eqref{eq:EEDecomp}.

In the following, we start by computing the symmetry-resolved entanglement entropies in each charge sector $Q$ evaluated at the dominant saddles at small and large $k$. In the next section, we perform a symmetry-resolved version of the resummation of all planar diagrams via the resolvent method \cite{Penington:2019kki}.

The main quantities to compute are the $n$-th ensemble-averaged moments of the reduced density matrix $ \rho_R(Q)$, or, equivalently, of $\tilde \rho_R(Q)$. Their formal expression at disk level reads
\begin{align}
    \overline{\mathrm{Tr}\tilde\rho_R^n(Q)}=\frac{1}{\mathcal{N}^n}\sum_{\{i_l,a_l \}}\overline{\prod_{l=1}^n\langle \psi_{i_{l+1},a_{l+1}}(Q) \vert \psi_{i_l,a_l}(Q) \rangle},
\end{align}
where the sums indicate that all the indices $a_1,\dots,a_n$ are summed from $1$
to $\dim Q$, while all the indices $i_1,\dots,i_n$ are summed from $1$ to $k$, and
$\mathcal N$ is given in \eqref{eq:normalization}. Furthermore, we identify $n+1=1$ to make the product
cyclic. Going forward, we drop the ensemble average overline from the trace.

To incorporate quantum gravity corrections, the overlaps receive contributions from the geometries corresponding to all the possible ways to connect multiple boundaries in the replicated theory. Thus, to fully compute a given overlap, one has to first identify all the geometries, then compute all the contributions and finally sum them up.
As in the usual PSSY model, the $n$-th averaged moments receive contributions from several amplitudes associated with different diagrams with $n$ boundaries. Each amplitude has two factors, one of which is the JT gravity contribution from \cite{Penington:2019kki}. Thus, in the small-$k$ and large-$k$ regimes (i.e., the early- and late-time regimes), the dominant contributions come from the same geometry governing both limits in the usual PSSY model. In particular, the JT gravity contributions from the fully connected diagrams are suppressed by powers of $e^{-S_0}$, where $S_0$ is the topological coupling, but not suppressed in $k$, whereas the fully disconnected contributions are suppressed in $k$, but not in powers of $e^{-S_0}$. Thus, at $k\gg e^{S_0}$, the fully connected diagram starts to dominate.

\subsubsection{Behavior at early times}

For the charged PSSY model, we again find that for small $k$ the saddle associated with the fully disconnected diagram dominates. In particular, the trace at early times is given by the product of the overlaps
\begin{align}
    \langle \psi_{i,a}(Q) \vert \psi_{j,b}(Q) \rangle_{BH}=\delta_{ij}\delta_{ab}Z_{1,\mathrm{JT}} e^{-\beta\mathcal{C}(Q)},
    \label{eq:disc-overlap}
\end{align}
where, compared with \eqref{eq:overlap_BH}, in this case both the brane and intra-representation indices of the microstates are different, leading to the two Kronecker deltas.

Combining all the contributions from these individual overlaps, we find the symmetry-resolved Rényi entropy
\begin{align}
    \label{eq:SRdisc}
    S^{(n)}_{R}(Q)\bigg\vert_{\rm discon}=\frac{1}{1-n}\log \frac{\mathrm{Tr}\tilde\rho_R(Q)^n}{P(Q)^n}\bigg\vert_{\rm discon}=\log k + \log\dim Q,
    \qquad
    k\ll e^{S_0}.
\end{align}
Notice that this expression is valid for $k\ll e^{S_0}$, i.e., in the early-time regime, and, being independent of the Rényi index, is also valid in the replica limit $n\to 1$, namely for the entanglement entropy.
The first term on the right-hand side comes from the brane flavors and was already present in the uncharged PSSY model. This contribution sets the initial growth in time of the entanglement entropies. The second term is new and arises from the fixed-charge sector we are focusing on. In particular, it takes into account the $\dim Q$ degeneracy of the irreducible representation that fixes the charge sector.
It is interesting to observe that, even with contributions which can be small for small enough charge sectors, the symmetry-resolved entanglement entropies depend on the charge sector in which they are evaluated.

We can appreciate the specific dependence on $\dim Q$ as stemming from the state degeneracy of the representation $Q$ under which the reduced states in \ref{eq:charged-state} transform. Indeed, by construction $\dim Q$ is the dimensionality of a vector representation. 
We will see that, at late times, the connected replica saddle from the gravitational path integral changes the state counting in the gauge sector.

It is interesting to observe that, although for general groups the early-time growth of the symmetry-resolved entanglement entropies depend on the charge sector irreducible representation, this dependence disappears if $G=\mathrm{U}(1)$ given that all the irreducible representations are in this case one-dimensional. Thus, for the abelian case, the entanglement equipartition is effectively recovered at early times.

\begin{figure}
  \centering
  \includegraphics[width=300pt]{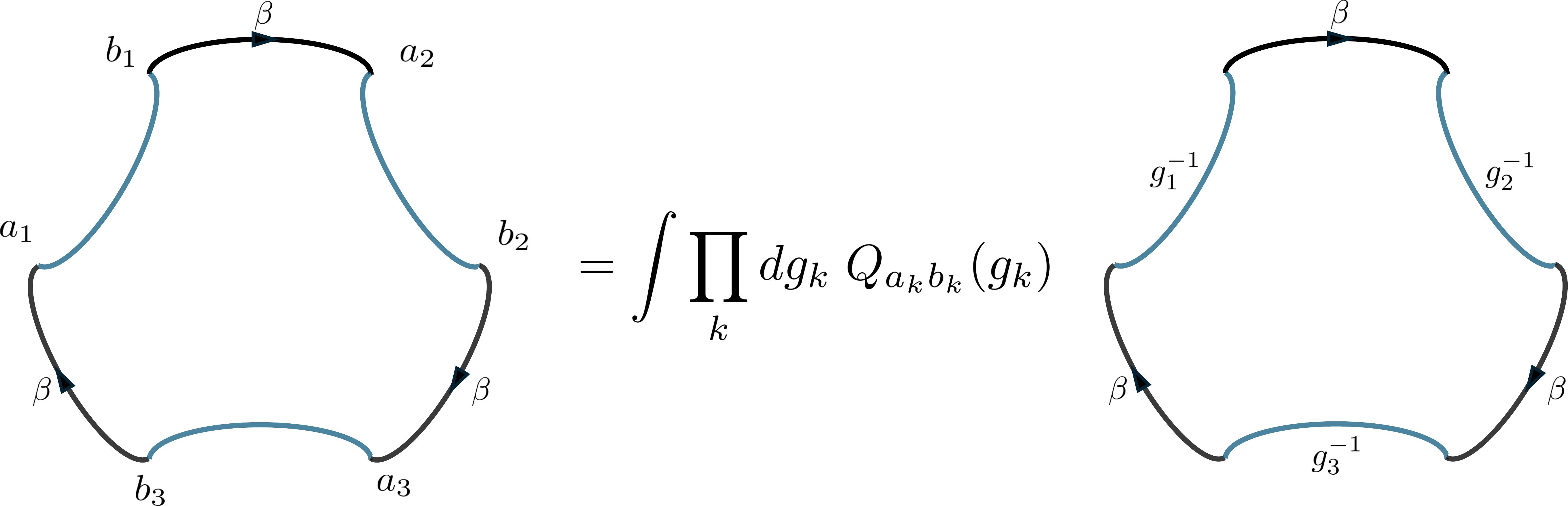}
  \caption{Pictorial representation of the transformation from the fixed group element to the fixed charge basis for replica index $n=3$. The left panel shows the partition function $Z_{3,G}(Q)$ with a fixed charge at the EOTW brane. The right-hand side is then obtained by expressing $Z_{3,G}(Q)$ as integrals over the group of $\mathcal{Z}_{3,G}(g_1,g_2,g_3)$, corresponding to a partition function with fixed group elements on the brane. This picture graphically realizes the formula (\ref{eq:FTgroupirreducible representation}).}
  \label{fig:FixedChargeTrafo}
\end{figure}

\subsubsection{Behavior at late times}
\label{subsec:behaviourlatetimes}

On the other hand, at large $k$, the contributions from the fully connected diagrams are dominant.
An example of a fully connected diagram with $n=3$ boundaries is represented in the left part of Fig.\,\ref{fig:FixedChargeTrafo}.
Fixing $n$, there is a unique fully connected diagram, whose amplitude factorizes into the JT gravity and the BF model contributions. Formally,
\begin{equation}
\label{eq:SRrho_n_conn}
\mathrm{Tr}\tilde\rho_R(Q)^n\bigg\vert_{\rm conn}=\frac{k^nZ_{n,{\rm JT}}Z_{n,G}(Q)}{\mathcal{N}^n}\,.
\end{equation}
As discussed in the previous sections, all the EOTW branes appearing in the diagram have a charge associated with the irreducible representation $Q$. For computational reasons, it is convenient to express the traces in the dual picture where we have group elements on the EOTW branes. This is done by performing an $n$-fold integral on the group $G$, obtaining
\begin{equation}
\label{eq:FTgroupirreducible representation}
   Z_{n,G}(Q)=\int dg_1\dots dg_n \sum_{a_1,\dots,a_n=1}^{\dim Q}\prod_{j=1}^n Q_{a_j a_j}(g_j)\mathcal{Z}_{n,G}(g_1,\dots,g_n)\,,
\end{equation}
where we can determine the index structure following the same logic as in \cite{Penington:2019kki}.
The quantity $\mathcal{Z}_{n,G}(g_1,\dots,g_n)$ is represented in the right part of Fig.\,\ref{fig:FixedChargeTrafo}, where the arrow corresponds to the implementation of the formula
\eqref{eq:FTgroupirreducible representation}. Unlike the left part of the figure, on the right, we have different group elements represented on the boundaries rather than irreducible representations of the same group.
We can compute $\mathcal{Z}_{n,G}(g_1,\dots,g_n)$ for arbitrary $n\geq 2$ by properly combining, both graphically and analytically, $n$ building-blocks.
\\

\noindent
{\bf Late-time symmetry-resolved entanglement entropy with 
$\boldsymbol{n=2}$}
\\

\begin{figure}
\begin{subfigure}{.5\textwidth}
  \centering
  \includegraphics[width=200pt]{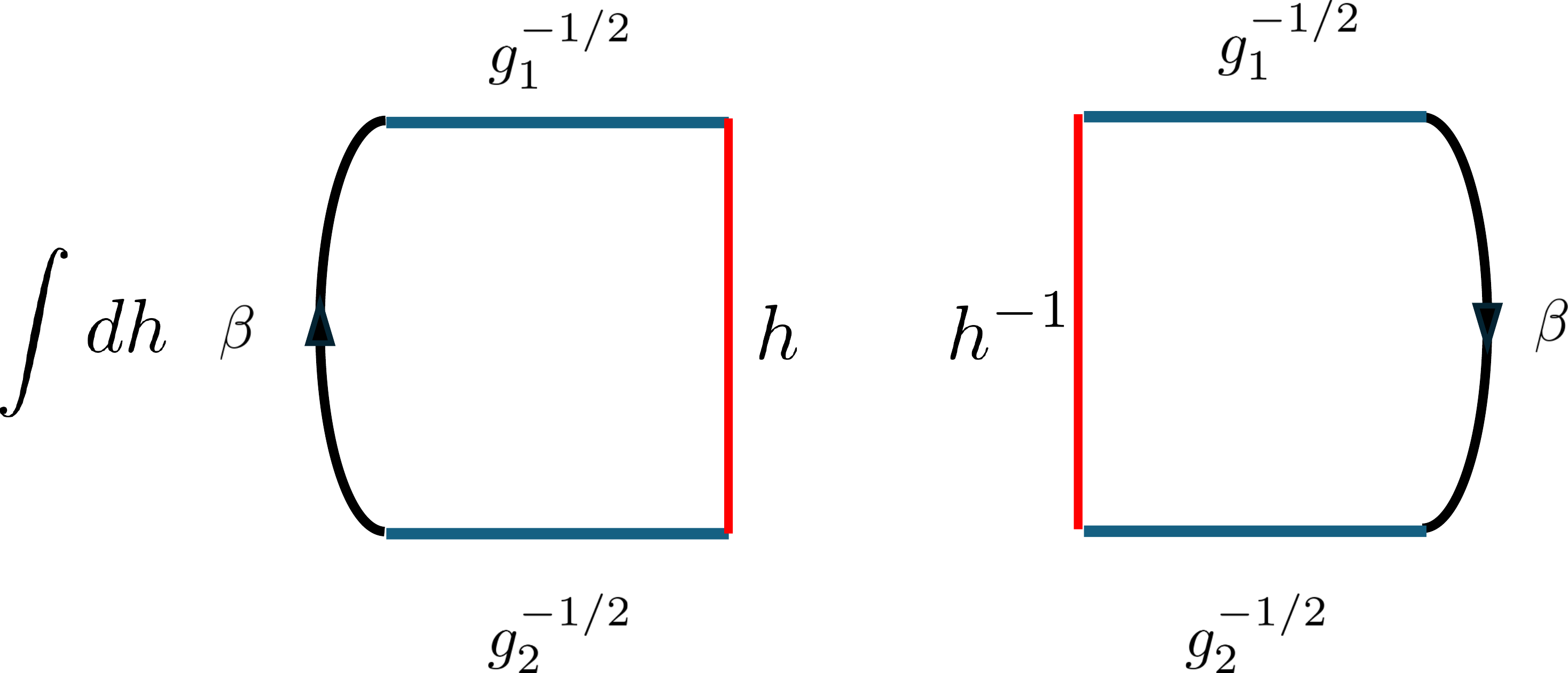}
  \caption{Gluing process for $n=2$.}
  \label{fig:Glue2}
\end{subfigure}
\begin{subfigure}{.5\textwidth}
  \centering
  \includegraphics[width=200pt]{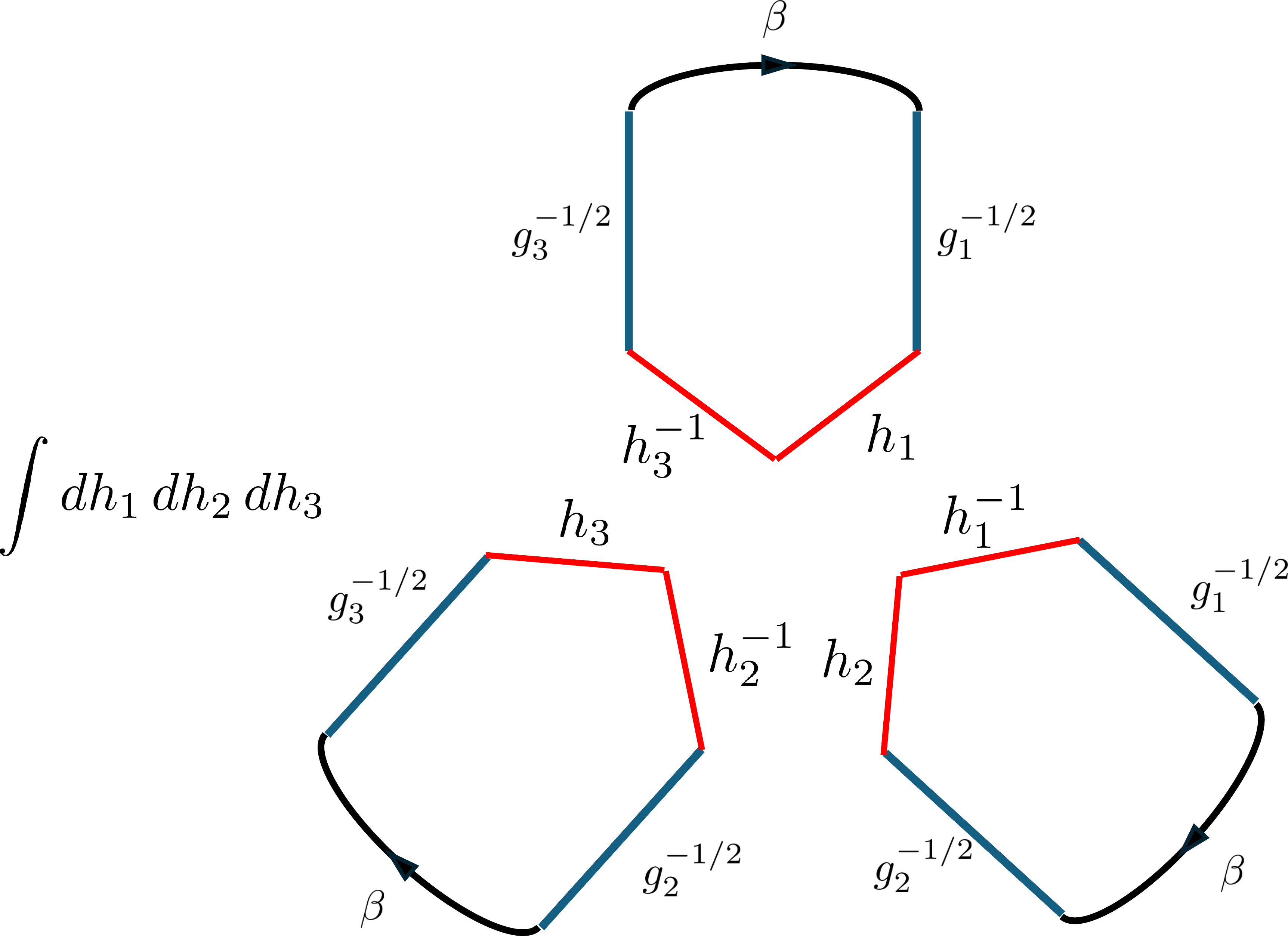}
  \caption{Gluing process for $n=3$}
  \label{fig:Glue3}
\end{subfigure}
\caption{Pictorial representation for the gluing prescription for $n=2$ and $n=3$. For generic $n$, these pictures generalize to the evaluation of \eqref{eq:Zn_conn_g}. The black arrows on the asymptotic boundary indicate the direction of boundary time.}
\label{fig:Glueing}
\end{figure}

We start from the case $n=2$, where the geometry with two boundaries corresponding to $\mathcal{Z}_{2,G}(g_1,g_2)$ is decomposed as in Fig.\,\ref{fig:Glue2}. Each of the individual single-boundary contributions is evaluated using the quantity introduced in \eqref{eq:Z1G}. The expressions for the two parts appearing in Fig.\,\ref{fig:Glue2} read
\begin{align}
\label{eq:piece1}
   \mathcal{Z}_{1,G}(g^{1/2}_2h^{-1}g^{1/2}_1)= \sum_{Q'}\dim Q' \chi_{Q'}(g^{-1/2}_1hg^{-1/2}_2)e^{-\beta\mathcal{C}(Q')},
\end{align}
and
\begin{align}
\label{eq:piece2}
  \mathcal{Z}_{1,G}(g^{1/2}_1h^{}g^{1/2}_2) = \sum_{Q''}\dim Q'' \chi_{Q''}(g^{-1/2}_2h^{-1}g^{-1/2}_1)e^{-\beta\mathcal{C}(Q'')}.
\end{align}
The corresponding diagrams have to be read taking the opposite orientation into account, as represented in Fig.\,\ref{fig:Glue2}.
This orientation is analytically encoded in the order of appearance of the group elements in the character $\chi_Q$.
The gluing of the two pieces of the diagram is obtained by multiplying \eqref{eq:piece1} and \eqref{eq:piece2} and integrating over the group element $h$ along the gluing boundary. 
Doing this computation, we obtain $ \mathcal{Z}_{2,G}(g_1,g_2) $ by the procedure that we call cut-and-glue in the rest of the manuscript. Using the definition of characters, the properties of the group representations, and \eqref{eq:Schur}, its expression is given by
\begin{eqnarray}
  \mathcal{Z}_{2,G}(g_1,g_2)&=&  
  \sum_{Q'}\dim Q' Q'_{ab}(g^{-1/2}_1)Q'_{bd}(g^{-1/2}_1)Q'_{de}(g^{-1/2}_2)Q'_{ea}(g^{-1/2}_2)e^{-2\beta \mathcal{C}(Q')}
  \nonumber
  \\
  &=&\sum_{Q'}\dim Q' \chi_{Q'}(g_1^{-1}g_2^{-1})e^{-2\beta \mathcal{C}(Q')}
  \,.
  \label{eq:Z2G}
\end{eqnarray}
Plugging this expression into \eqref{eq:FTgroupirreducible representation} with $n=2$ and expanding the characters in terms of irreducible representation matrices yields the expression
\begin{align}
\label{eq:Z2GQ}
  Z_{2,G}(Q)=  &\sum_{Q'}\int dg_1 dg_2 \dim Q'\;Q_{aa}(g_1) Q_{bb}(g_2)Q'_{cd}(g_1^{-1})Q'_{dc}(g_2^{-1})e^{-2\beta\mathcal{C}(Q')}\\&=\frac{\delta_{ad}\delta_{ac}\delta_{bd}\delta_{bc}}{\dim Q}e^{-2\beta\mathcal{C}(Q)}=\frac{\delta_{ab}\delta_{ab}}{\dim Q}e^{-2\beta\mathcal{C}(Q)}=e^{-2\beta\mathcal{C}(Q)}.
\end{align}
In Appendix \ref{appendix-n2n3}, the connected contribution $Z_{2,G}(Q)$ is evaluated directly using the vertical slicing, and this alternative computation yields the same result as \eqref{eq:Z2GQ}.
Plugging \eqref{eq:Z2GQ} into \eqref{eq:SRrho_n_conn}, we find
\begin{equation}
\label{eq:SRrho_2_conn}
\mathrm{Tr}\tilde\rho_R(Q)^2\bigg\vert_{\rm conn}=\frac{k^2Z_{2,{\rm JT}}e^{-2\beta\mathcal{C}(Q)}}{\mathcal{N}^2}\,,
\end{equation}
which leads to
\begin{align}
    \mathrm{Tr}\frac{\tilde \rho_R(Q)^2}{P(Q)^2}\bigg\vert_{\rm conn}=
    \dim Q^{-2} \frac{Z_{2,{\rm JT}}}{Z^2_{1,{\rm JT}}}.
\end{align}
From this formula, we see that the symmetry-resolved purity saturates at late times, as the total purity does in the uncharged PSSY model, but the saturation value may change as we focus on different charge sectors. This already hints that the Page time in the charge sector labeled by $Q$ depends on $Q$ itself, for instance, via the dimension of the corresponding irreducible representation. A definitive answer requires the result for general $n$.
\\

\noindent
{\bf Late-time symmetry-resolved entanglement entropy with 
$\boldsymbol{n>2}$}
\\

For $n>2$, the geometry of the building blocks for $\mathcal{Z}_{n,G}(g_1,\dots,g_n)$ is slightly modified, as shown in Fig.\,\ref{fig:Glue3} for the exemplary case of $n=3$. This modification requires to adapt the expression of the single-boundary partition functions to combine in order to achieve $\mathcal{Z}_{n,G}(g_1,\dots,g_n)$.  It reads
\begin{align}
    \label{eq:glueWedge}
  \mathcal{Z}_{1,G}(g^{1/2}_{s}h_{{s}}^{-1}h_{{s+1}}g^{1/2}_{s+1})=  \sum_{Q} \mathrm{dim}Q \chi_Q(g_{s+1}^{-\frac{1}{2}}h^{-1}_{s+1}h_{s}g_{s}^{-\frac{1}{2}})e^{-\beta\mathcal{C}(Q)},
\end{align}
where $s$ is an integer running from 1 to $n$ with the condition $n+1=1$.  
 The full expression is then obtained by multiplying all these contributions and integrating over the $n$ group elements $h_{s}$ along the glueings via $\int \prod_{s=1}^{n} dh_{s}$.
 Through a straightforward generalization of the computation discussed above for the $n=2$ connected amplitude, we obtain

\begin{align}
    \mathcal{Z}_{n,G}(g_1,\dots,g_n)=\sum_Q \dim Q\, \chi_Q \left(\prod_{i=1}^{n}g_i^{-1}\right)e^{-n\beta\mathcal{C}(Q)}.
    \label{eq:Zn_conn_g}
\end{align}
The explicit computation for $n=3$ is reported in Appendix \ref{appendix-n2n3}.
Substituting the expression \eqref{eq:Zn_conn_g} in \eqref{eq:FTgroupirreducible representation}, we finally obtain
\begin{equation}
    Z_{n,G}(Q)= \dim Q^{2-n}e^{-n\beta\mathcal{C}(Q)}\,,
    \label{eq:fullyconnectedBFpartition}
\end{equation}
which can be plugged back into \eqref{eq:SRrho_n_conn}, leading to
\begin{equation}
\label{eq:SRrho_n_conn_explicit}
\mathrm{Tr}\tilde\rho_R(Q)^n\bigg\vert_{\rm conn}=\frac{k^n Z_{n,{\rm JT}}e^{-n\beta\mathcal{C}(Q)}}{\dim Q^{n-2}\mathcal{N}^n}\,.
\end{equation}
We notice that $Z_{1,G}(Q)=\sum_{a=1}^{\dim Q} Z^{(aa)}_{1,G}(Q)= \dim Qe^{-\beta\mathcal{C}(Q)}$, which gives the relation between the two different quantities in \eqref{eq:fullyconnectedBFpartition} and \eqref{eq:Z1G} denoted with similar symbols.
Using \eqref{eq:normalization}, \eqref{eq:SRrho_n_conn_explicit} and the JT gravity results of \cite{Penington:2019kki} for the Rényi entropies $S_{\mathrm{JT}}^{(n)}$, the late-time expressions of the symmetry-resolved Rényi entropies are found to be
\begin{align}
    \label{eq:SRconn}
    S^{(n)}_{R}(Q)\bigg\vert_{\rm conn}=\frac{1}{1-n}\log \frac{\mathrm{Tr}\tilde\rho_R(Q)^n}{P(Q)^n}\bigg\vert_{\rm conn}= S_{\mathrm{JT}}^{(n)} + 2\log\dim Q,
    \qquad
    k\gg e^{S_0}.
\end{align}
In the $n\rightarrow 1$ limit we have
\begin{align}
    \label{eq:SRconn1}
    S_{R}(Q)\bigg\vert_{\rm conn}= S_{\mathrm{JT}}+ 2\log\dim Q,
    \qquad
    k\gg e^{S_0},
\end{align}
where $S_{\mathrm{JT}}$ is the JT gravity entropy, namely the coarse-grained entropy of the black hole. As we discuss in the next sections, this value explicitly depends on the statistical ensemble considered for the system, and, in the microcanonical ensemble, develops a dependence on the radiation charge sector.
On the other hand, the second term comes entirely from the BF sector and shows an explicit dependence on the charge sector irreducible representation.

We conclude observing that, while the early-time expression \eqref{eq:SRdisc} of the symmetry-resolved entropies was growing in time, the late time behavior \eqref{eq:SRconn} corresponds to the saturation. If we assume that the Page time corresponds to the value of $k$ at which \eqref{eq:SRdisc} and \eqref{eq:SRconn} are of the same order of magnitude, we obtain 
\begin{align}
    \label{eq:kpage}
    k_{\mathrm{Page}}(Q)=e^{S_{\mathrm{JT}}}\dim Q.
\end{align}
Hence, the Page time observed from the symmetry-resolved entanglement entropies depends on the charge sectors of the radiation. The explicit behavior of $k_{\mathrm{Page}}(Q)$ with respect to the charge sectors is established by the gauge group $G$ and the statistical ensemble of the system. In the next section, we discuss what happens in the canonical and microcanonical ensembles.

We would also like to remark on the difference between the charge-dependent terms in equations \eqref{eq:SRdisc} and \eqref{eq:SRconn}. In the contribution from the disconnected diagrams, the term $\log \dim Q$ has a simple statistical interpretation: after fixing the representation $Q$, the radiation density matrix is approximately maximally mixed over the $\dim Q$ states in the representation space. This contribution can therefore already be anticipated by treating the labels in \eqref{eq:charged-state} as mutually orthogonal. By contrast, the late-time term $\log (\dim Q)^2$ is not obtained from the statistical degeneracy of the emitted charged degree of freedom. Rather, it reflects the full fixed-$Q$ Hilbert space of the BF model, whose dimension is $(\dim Q)^2$, that we are using here to describe the charge degrees of freedom of the black hole. Its appearance in the radiation entropy is therefore a genuinely quantum-gravitational result. The connected replica geometry replaces the early-time counting of radiation states by the counting of black-hole states capable of purifying the radiation.\footnote{The factor $(\dim Q)^2$ is already present in the canonical quantization of the BF sector subject to the boundary conditions \eqref{eq:BFbdycond}. What is genuinely gravitational is not the existence of this degeneracy itself, but its emergence as the relevant late-time entropy bound. The connected replica saddle reveals that the radiation entropy is ultimately limited by the dimension of the full fixed-$Q$ BF Hilbert space associated with the charged black hole, rather than by the apparent statistical degeneracy of the representation carried by the radiation.}

Since we have all the symmetry-resolved entanglement entropies, obtained for $n\to 1$, using the resummation \eqref{eq:EEDecomp}, we can compute the total entanglement entropy. Its expression depends explicitly on the choice of the group $G$ and on the statistical ensemble of the system. In Sect.\,\ref{sec:PSSY_symmetry}, we analyze various examples in which explicit behaviors can be obtained and discussed.

\section{Symmetry-resolved entanglement entropy of the radiation}
\label{sec:PSSY_symmetry}

In the previous sections, we have discussed the early- and late-time behavior of the symmetry-resolved entanglement entropy of the charged PSSY model. To obtain the result for any time, i.e., for any value of $k$, we need to take into account all the multi-boundary geometries arising from the gravitational path integral. For this purpose, in this section, we extend the resolvent method used in \cite{Penington:2019kki} to the charged PSSY model.

\subsection{Resolvent method and its symmetry resolution}
\label{subsec:resolvent}
We begin by studying how the resolvent decomposes into the different charge sectors and how this decomposition reproduces the corresponding decomposition of the entanglement entropy in \eqref{eq:EEDecomp}. 
The resolvent associated with the full radiation density matrix is
\begin{align}
\label{eq:resolve_def}
    \mathcal R(\lambda)= \mathrm{Tr}\left[ \frac{1}{\lambda\boldsymbol{1}-\rho_R} \right],
\end{align}
where $\boldsymbol{1}$ denotes the identity in the radiation Hilbert space. A technical caveat is in order. Since our model can, in principle, have infinitely many charge sectors, the matrix in the trace in \eqref{eq:resolve_def} might be ill-defined. To have a finite trace, we implicitly impose a cutoff excluding the higher-dimensional charge sectors, and we remove it only once the symmetry-resolved entanglement entropy is computed.
The eigenvalue density can be obtained from the discontinuity of the resolvent across the real axis 
\begin{align}
    D(\lambda)=\frac{1}{2\pi i}(\mathcal R(\lambda-{\rm i}\epsilon)-\mathcal R(\lambda+{\rm i}\epsilon)),
\end{align}
and determines the entanglement entropy through \cite{Penington:2019kki}
\begin{align}
    \label{eq:EERes}
    S_R=-\int_0^\infty d\lambda\; D(\lambda)\lambda \log(\lambda).
\end{align}
According to \eqref{eq:chargedec_rdm}, the radiation density matrix decomposes into mutually orthogonal charge sectors $\mathcal{H}_{R}^{(Q)}$, where each $\tilde\rho_R(Q)=P(Q)\rho_R(Q)$ has support on the corresponding $\mathcal{H}_{R}^{(Q)}$. 
The resolvent therefore inherits the same block-diagonal structure as $\rho_R$. Taking the trace separately over each charge sector, we obtain
\begin{align}
\label{eq:decomposit_resolv}
    \mathcal R(\lambda)=\sum_Q \mathrm{Tr}_{\mathcal{H}_{R}^{(Q)}}\left[ \frac{1}{\lambda\boldsymbol{1}_Q-P(Q)\rho_R(Q)} \right]=\sum_Q P(Q)^{-1} \mathrm{Tr}_{\mathcal{H}_{R}^{(Q)}}\left[ \frac{1}{\frac{\lambda}{P(Q)}\boldsymbol{1}_Q-\rho_R(Q)} \right]\,,
\end{align}
where $\boldsymbol{1}_Q$ is the identity on $\mathcal{H}_{R}^{(Q)}$.
We now consider the contribution from a fixed charge sector $Q$. Since $\rho_R(Q)$ is normalized within the corresponding subspace $\mathcal{H}_{R}^{(Q)}$, it is natural to define the symmetry-resolved resolvent as
\begin{align}
\mathcal{R}_Q(\lambda)=\mathrm{Tr}_{\mathcal{H}_{R}^{(Q)}}\left[ \frac{1}{\lambda\boldsymbol{1}_Q-\rho_R(Q)} \right],
\end{align}
in such a way that its discontinuity across the real axis defines the corresponding symmetry-resolved eigenvalue density,
\begin{align}
\label{eq:evaluesdensity}
    D_Q(\lambda)=\frac{1}{2\pi i}(\mathcal{R}_Q(\lambda-i\epsilon)-\mathcal{R}_Q(\lambda+i\epsilon)).
\end{align}
By the same reasoning as for the full resolvent, the symmetry-resolved entanglement entropy can then be written as
\begin{align}
    \label{eq:SREres}
    S_R(Q)=-\int_0^\infty d\lambda\; D_Q(\lambda) \lambda\log(\lambda).
\end{align}
Using the decomposition \eqref{eq:decomposit_resolv}, the full eigenvalue density is related to the symmetry-resolved eigenvalue densities as
\begin{align}
    D(\lambda)=\sum_Q P(Q)^{-1}D_Q\left(\frac{\lambda}{P(Q)}\right).
    \label{eq:DOS_decomp}
\end{align}
This relation can also be understood directly at the level of the eigenvalues. Let $\lambda^{(Q)}_{\alpha}$ denote an eigenvalue of the normalized density matrix $\rho_R(Q)$. Since the corresponding block of the full density matrix is $P(Q)\rho_R(Q)$, the associated eigenvalue of $\rho_R$ is
\begin{align}
    D(\lambda)=\sum_{Q,\alpha}\delta(\lambda-P(Q)\lambda^{(Q)}_{\alpha}),
\end{align}
whereas in a fixed charge sector we have
\begin{align}
    \label{eq:SReigenvaluedensity}D_Q(\lambda)=\sum_{\alpha}\delta(\lambda-\lambda^{(Q)}_{\alpha}).
\end{align}
This is consistent with \eqref{eq:DOS_decomp}. 

We can now use this decomposition to recover the charge-sector decomposition of the entanglement entropy. Substituting \eqref{eq:DOS_decomp} into \eqref{eq:EERes}, we obtain
\begin{align}
    S_R=-\sum_Q \int_0^\infty d\lambda \frac{\lambda\log \lambda}{P(Q)}D_Q\left(\frac{\lambda}{P(Q)}\right).
\end{align}
After a change of variables $\tilde\lambda=\frac{\lambda}{P(Q)}$ we find
\begin{align}
    S_R=-\sum_Q\int_0^\infty d\tilde\lambda \;P(Q)\left[\log P(Q)  \tilde\lambda D_Q(\tilde\lambda)+\tilde\lambda\log \tilde\lambda D_Q(\tilde\lambda)\right].
\end{align}
Since $\rho_R(Q)$ is normalized, its eigenvalue denisty satisfies
\begin{align}
    \int_0^\infty d\tilde\lambda \; \tilde\lambda D_Q(\tilde\lambda)=1.
\end{align}
We, therefore, find
\begin{align}
    S_R=-\sum_Q \;P(Q)\left[\log P(Q)+\int_0^\infty d\tilde\lambda\;\tilde\lambda\log \tilde\lambda D_Q(\tilde\lambda)\right].
    \label{eq:EEdecompRes}
\end{align}
Now, using \eqref{eq:SREres}, we retrieve  \eqref{eq:EEDecomp}, as expected.

Having reduced the computation of the full resolvent to that of the resolvent in each fixed-charge sector, we can now perform the resummation of the planar diagrams associated with $\mathcal R_Q(\lambda)$. We begin by introducing the following notation for the entries of the symmetry-resolved resolvent matrix
\begin{align}
    \left(R_{Q}(\lambda)\right)_{\alpha\beta}=\left[ \frac{1}{\lambda\boldsymbol{1}_Q-\rho_R(Q)} \right]_{\alpha\beta},
\end{align}
and for the trace of this matrix
\begin{align}
    \mathcal{R}_{Q}(\lambda)=\sum_\alpha
    \left(R_{Q}(\lambda)\right)_{\alpha\alpha}.
\end{align}
Here $\alpha$ and $\beta$ are multi-indices that combine the brane flavor and representation indices, e.g.\ $\alpha=(i,a)$. The density matrix $\rho_R(Q)$ acts on the fixed-charge Hilbert space $\mathcal{H}^{(Q)}_{R}$ spanned by these indices, which has dimension $k\dim Q$.
Expanding the resolvent as a geometric series gives
\begin{align}
   \left(R_{Q}(\lambda)\right)_{\alpha\beta}=\frac{\delta_{\alpha\beta}}{\lambda}+\sum_{n=1}\frac{1}{\lambda^{n+1}}\left[\rho_R(Q)^n\right]_{\alpha\beta}.
    \label{eq:Res}
\end{align}
\begin{figure}
  \centering
  \includegraphics[width=400pt]{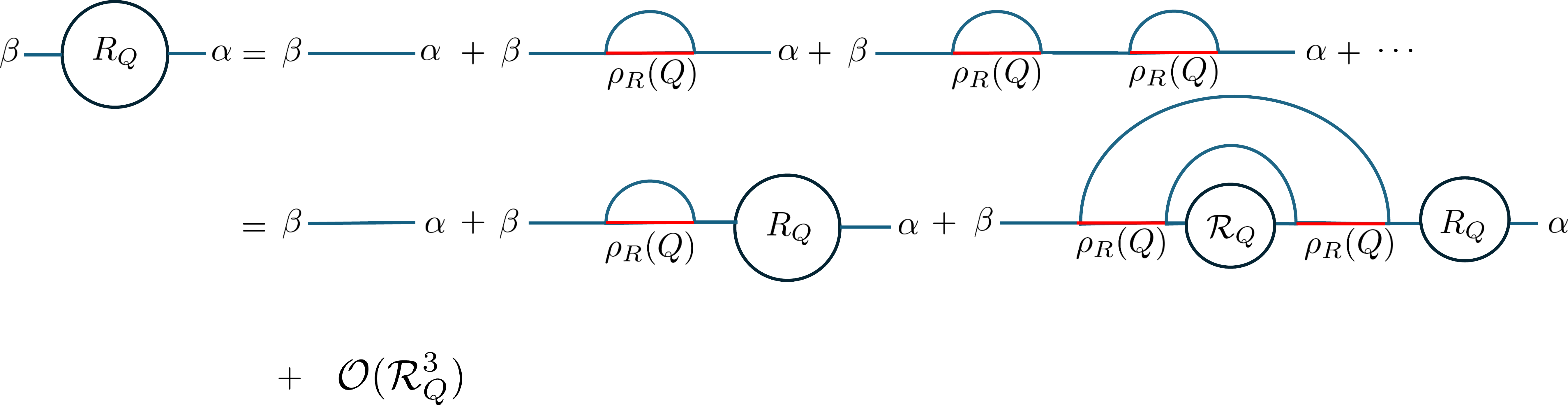}
  \caption{Pictorial representation of the resummation of the equations \eqref{eq:Res} and \eqref{eq:Resres}, adapted from \cite{Penington:2019kki} to our charged extension of the PSSY model. The indices $\alpha,\beta$ are multiindices labeling states in the fixed-charge Hilbert space $\mathcal{H}^{(Q)}_{R}$.
  }
  \label{fig:EntropyResummation}
\end{figure}
In the planar limit, the terms in this expansion can be reorganized according to the same diagrammatic resummation as in the uncharged PSSY model \cite{Penington:2019kki}, as illustrated schematically in Fig.~\ref{fig:EntropyResummation}. Applied within a fixed charge sector, this yields
\begin{align}
    \left(R_{Q}(\lambda)\right)_{\alpha\beta}=\frac{\delta_{\alpha\beta}}{\lambda}+\frac{1}{\lambda}\sum_{n=1}\frac{\mathrm{Tr}\rho_R(Q)^n\vert_\mathrm{con}}{(k\dim Q)^n}\mathcal{R}_Q(\lambda)^{n-1}\left(R_{Q}(\lambda)\right)_{\alpha\beta}.
    \label{eq:Resres}
\end{align}
Taking the trace over $\mathcal{H}^{(Q)}_{R}$ and substituting the fully connected contribution to the fixed-charge moments in \eqref{eq:SRconn}, we obtain the self-consistency equation
\begin{align}
    \mathcal{R}_{Q}(\lambda)=\frac{k\dim Q}{\lambda}+\frac{1}{\lambda}\sum_n \frac{Z_{n,\mathrm{JT}}}{k^nZ_{1,\mathrm{JT}}^n(\dim Q)^{3n-2}}\mathcal{R}_Q(\lambda)^n.
\end{align}
It is useful to rewrite the coefficient in the second term as
\begin{align}
    \mathcal{R}_{Q}(\lambda)=\frac{k\dim Q}{\lambda}+\frac{1}{\lambda}\sum_n \frac{\dim Q^2Z_{n,\mathrm{JT}}}{(k\dim Q)^n(\dim Q^2Z_{1,\mathrm{JT}})^n}\mathcal{R}_Q(\lambda)^n.
    \label{eq:Resres_v2}
\end{align}
This expression takes precisely the same form as the resolvent equation of the uncharged PSSY model \cite{Penington:2019kki}, with the replacements
\begin{align}
\label{eq:rescalingZn_charge}
    k
    &\longrightarrow
    k\,\dim Q,
    &
    Z_{n,\mathrm{JT}}
    &\longrightarrow
    (\dim Q)^2 Z_{n,\mathrm{JT}}.
\end{align}
As already discussed in \cite{Penington:2019kki}, also in the charged PSSY model, the final expression depends on the statistical ensemble that describes our combined system. 
Following the procedure in \cite{Penington:2019kki}, we can write the JT gravity replica partition function as 
\begin{equation}
\label{eq:Z_nfrom JT}
   Z_{n,\mathrm{JT}}=e^{S_0}\int_0^\infty \theta_{\mathrm{JT}}(E)  y^n(E)e^{-n\beta  E} dE
   \,,
   \qquad
   \theta_{\mathrm{JT}}(E)=\frac{1}{2\pi^2}\sinh(2\pi \sqrt{2E})\,,
\end{equation}
where $E$ parametrizes the energy contribution of the JT gravity,  $y(E)$ contains the gravity input in the model, i.e.
\begin{equation}
    y(E)=2^{1-2\mu}\bigg\vert \Gamma\left(\mu-\frac{1}{2}+{\rm i}\sqrt{2E}\right)\bigg\vert^2\,,
    \label{eq:y_def}
\end{equation}
$\mu$ is the brane tension, and $\theta_{\mathrm{JT}}(E)$ is the density of states.
Introducing the reduced resolvent trace $r_Q(\lambda)=\mathcal{R}_Q(\lambda)/(k\dim Q)$ and
plugging \eqref{eq:Z_nfrom JT} into \eqref{eq:Resres_v2}, we obtain
\begin{equation}
\label{eq:rQ_gen}
   \lambda r_Q(\lambda) = 1 + \frac{r_Q(\lambda)e^{S_0}}{k \dim Q}\int_0^\infty \mathrm{d}E\,
\frac{\theta_{\mathrm{JT}}(E)w(E)}{1 - r_Q(\lambda)w(E)/(\dim Q)^2} \,,
\end{equation}
where $w(E)=e^{-\beta  E}y(E)/Z_{1,\mathrm{JT}}$.
Comparing with the expression in \cite{Penington:2019kki}, we find that the same formula holds in the PSSY and the charged PSSY model up to the replacements
\begin{align}
    k
    &\longrightarrow
    k\,\dim Q,
    &
    \theta_{\mathrm{JT}}(E)
    &\longrightarrow
    (\dim Q)^2 \theta_{\mathrm{JT}}(E),
    &
    w(E)
    &\longrightarrow
      w(E)/(\dim Q)^2.
     \label{eq:replacement_densityQ}
\end{align}
These are helpful when specifying the ensemble that describes the system.

\subsection{Canonical ensemble}
\label{subsec:canonical}

In the canonical ensemble, the planar resummation proceeds in complete analogy with the uncharged PSSY model. At fixed charge $Q$, the result is obtained from the canonical resolvent of \cite{Penington:2019kki} through the replacements
\eqref{eq:replacement_densityQ}.
Consequently, the different approximation regimes of the canonical resolvent and entropy discussed in Appendix~F of \cite{Penington:2019kki} carry over separately to each charge sector after these substitutions. 

It is insightful to discuss how the late-time saturation value of the symmetry-resolved entanglement entropy of the radiation behaves in the canonical ensemble compared to the canonical saturation value
found for the entanglement entropy in the uncharged PSSY model. In \cite{Penington:2019kki}, it was found that the entanglement entropy of the radiation saturates at late time to the value
\begin{align}
    S_{\mathrm{JT,can}}=-\frac{e^{S_0}}{Z_{1,\mathrm{JT}}}\int_0^\infty dE\, e^{-\beta E}\; \theta_{\mathrm{JT}}(E)y(E)\log\left(\frac{e^{-\beta  E}y(E)}{Z_{1,\mathrm{JT}}}\right)\,,
\end{align}
where the function $y(E)$ depends on the JT gravity details and is given by \eqref{eq:y_def}.
Due to the rescaling of
$\theta_{\mathrm{JT}}(E)$ in \eqref{eq:replacement_densityQ} and the consequent rescaling of $Z_{1,\mathrm{JT}}$ in \eqref{eq:rescalingZn_charge}, for a fixed-charge sector of the charged PSSY model, the result is obtained by shifting $S_{\mathrm{JT,can}}$ as
\begin{align}
    \label{eq:ScanQ}
    S_{\mathrm{can}}(Q)
    =
    S_{\mathrm{JT,can}}
    +
    2\log\dim Q.
\end{align}
This formula is the late-time saturation value of the symmetry-resolved entanglement entropy in the charge sector $Q$ and in the canonical ensemble. The complete result can be obtained by following the computation in \cite{Penington:2019kki} with the charge-rescaled quantities \eqref{eq:replacement_densityQ}, computing the eigenvalue density \eqref{eq:evaluesdensity} and the symmetry-resolved entanglement entropy \eqref{eq:SREres}.
To avoid repeating an analysis very similar to that in \cite{Penington:2019kki}, we report and discuss here some numerical results for $S_R(Q)$.
\begin{figure}
  \centering
  \includegraphics[scale=0.5]{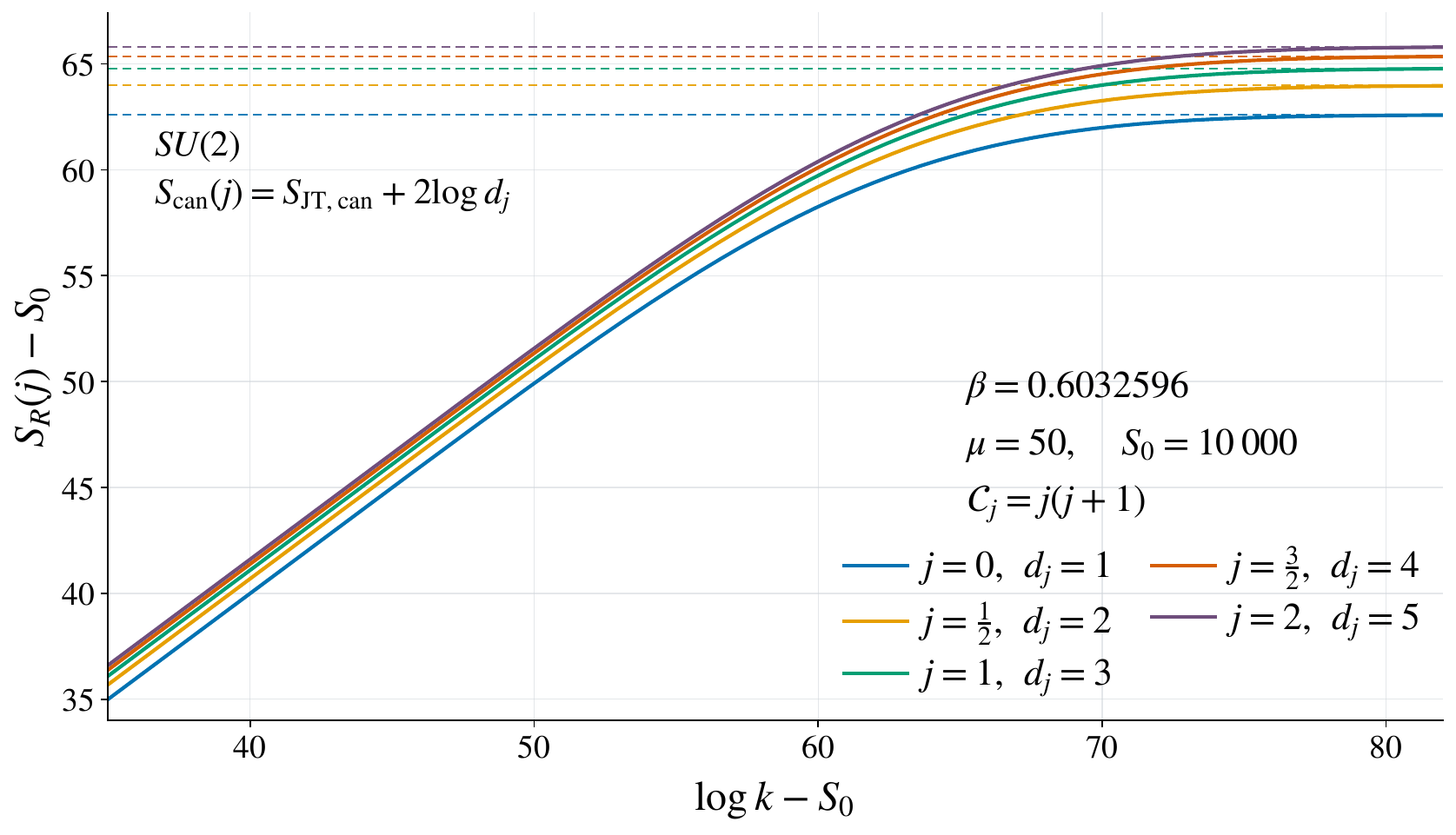}
  \caption{Plot of the symmetry-resolved Page curves as functions of $\log k- S_0$ for $G=\mathrm{SU}(2)$ in the canonical ensemble and for various values of the irreducible representation label $j$. The brane tension $\mu$ and the topological coupling $S_0$ are chosen much larger than one. The inverse temperature $\beta$ is chosen such that the expectation value of the energy of the JT gravity sector is $\langle E_{JT}\rangle_\beta = 50 $. As suggested by \eqref{eq:kpage}, the Page times of the various charge sectors are only controlled by the value $\dim Q = d_j$ in a given irreducible representation. The horizontal dashed lines correspond to the large-time saturation value given by \eqref{eq:ScanQ}. We do not show the $G=\mathrm{U}(1)$ case in the canonical ensemble since all curves collapse onto just one, see Sec.\,\ref{subsec:U(1)}.}
  \label{fig:SU2canonical}
\end{figure}
In Fig.\,\ref{fig:SU2canonical}, we show the outcome of this numerical analysis for the gauge group $G=\mathrm{SU}(2)$. In this case, the charge sectors are labeled by the spin $j$, which takes integer and half-integer values, with $\dim Q=2j+1$. The generators are normalized such that the Casimir is $C_j=j(j+1)$.
The curves are plotted as functions of $\log k - S_0$ for various choices of $j$. The horizontal dashed lines correspond to the predictions in \eqref{eq:ScanQ} for the late-time saturation values of the symmetry-resolved entanglement entropies.

Once the symmetry-resolved entanglement entropy $S_R(Q)$ is known for every $Q$, using the corresponding canonical probabilities $P(Q)$ \eqref{eq:probability_final expression}, the total canonical entropy follows from \eqref{eq:EEDecomp}. For a generic non-Abelian group, the dependence of both the fixed-charge entropy and the charge probabilities on $\mathcal{C}(Q)$ and $\dim Q$ makes this sum considerably more involved, and in general it has to be evaluated numerically. The Abelian case is simpler because all irreducible representations of $\mathrm{U}(1)$ are one-dimensional. We turn to this case in Sec.\,\ref{subsec:U(1)}.

\subsection{Microcanonical ensemble}
\label{subsec:microcanonical}
The microcanonical ensemble is more intricate and requires a more detailed discussion.  Indeed, by adding the BF action to JT gravity, the model has two contributions to the total energy. As we discuss below, for this reason, the replacements \eqref{eq:replacement_densityQ} are not sufficient to perform an accurate computation.

Consider a microcanonical window of width $\Delta E$ centered at total energy $E_*$, such that the allowed states satisfy
\begin{align}
    E_*-\frac{\Delta E}{2}\leq E_\mathrm{tot}\leq  E_*+\frac{\Delta E}{2}.
\end{align}
Since the JT gravity and BF model Hamiltonians decouple, the total energy in a fixed charge sector $Q$ is
\begin{align}
    E_\mathrm{tot}(Q)=E_\mathrm{JT}+\mathcal{C}(Q)\,,
\end{align}
where $\mathcal{C}(Q)$ is the BF contribution to the energy given by the Casimir of the group $G$.
For a given charge sector $Q$, $E_\mathrm{JT}$ must lie in the shifted interval
\begin{align}
    E_*-\frac{\Delta E}{2}-\mathcal{C}(Q)\leq E_\mathrm{JT}\leq  E_*+\frac{\Delta E}{2}-\mathcal{C}(Q),
    \label{eq:microcanonical_window}
\end{align}
i.e., the microcanonical window selects JT gravity states with energies in the interval above. The number of available JT gravity states is given by
\begin{align}
\label{eq:microentropy}
    e^{S_{\rm micr}(E_*,Q)}=e^{S_0}\int_{ E_*-\frac{\Delta E}{2}-\mathcal{C}(Q)}^{ E_*+\frac{\Delta E}{2}-\mathcal{C}(Q)}dE' \;\theta_\mathrm{JT}(E')\,,
\end{align}
where the density $\theta_\mathrm{JT}$ is defined in \eqref{eq:Z_nfrom JT}. The number of available states implicitly defines the microcanonical entropy $S_{\rm micr}(E_*,Q)$, which plays a very similar role to \eqref{eq:ScanQ} in the canonical ensemble. Note that $S_{\rm micr}(E_*,Q)$ is in general different from the full symmetry-resolved entanglement entropy, being only one of the contributions to its late-time value.
For a sufficiently narrow energy window, \eqref{eq:microentropy} reduces to
\begin{align}
\label{eq:microentropy_def}
   e^{S_{\rm micr}(E_*,Q)}=e^{S_0}\Delta E \theta_{\mathrm{JT}}(E_*-\mathcal{C}(Q))\Theta(E_*-\mathcal{C}(Q))\,,
\end{align}
where the last Heaviside $\Theta$  function takes into account that $E_\mathrm{JT}$ is a definite positive energy.
Thus, the effective microcanonical entropy $S_{\rm micr}(E_*,Q)$ depends explicitly on the charge sector through the shift of the energy available in the JT gravity sector.

Restricting the integral in \eqref{eq:rQ_gen} to the microcanonical window \eqref{eq:microcanonical_window}, while removing the Boltzmann weight, and using \eqref{eq:microentropy_def}, the equation for the reduced resolvent $r_Q$ becomes
\begin{equation}
\label{eq:r_Q_micro}
  \lambda r_Q(\lambda) = 1 + \frac{r_Q(\lambda)}{k \dim Q}\,
\frac{e^{S_0}\Delta E\theta_{\mathrm{JT}}(E_*-\mathcal{C}(Q))w(E_*-\mathcal{C}(Q))}{1 - r_Q(\lambda)w(E_*-\mathcal{C}(Q))/(\dim Q)^2}\Theta(E_*-\mathcal{C}(Q))  \,.
\end{equation}
Using again \eqref{eq:microentropy_def}, the microcanonical JT gravity partition function \eqref{eq:Z_nfrom JT} reduces to
\begin{align}
\label{eq:Z1_micro}
    Z_{1,\mathrm{JT}}\big|_{\rm micr}(Q)=e^{S_0}\int_{ E_*-\frac{\Delta E}{2}-\mathcal{C}(Q)}^{ E_*+\frac{\Delta E}{2}-\mathcal{C}(Q)}dE \;\theta_\mathrm{JT}(E)y(E)\simeq
    e^{S_{\rm micr}(E_*,Q)}y(E_*-\mathcal{C}(Q))\,,
\end{align}
where the function $y$ is defined in \eqref{eq:y_def}.
This implies for $w(E-\mathcal{C}(Q))$ that
\begin{equation}
    w(E-\mathcal{C}(Q))\simeq e^{-S_{\rm micr}(E_*,Q)}\,,
\end{equation}
which leads to the following resolvent equation
\begin{equation}
\label{eq:r_Q_micro_2}
  \frac{\lambda e^{-S_{\rm micr}(E_*,Q)}}{(\dim Q)^2} r^2_Q(\lambda) +\left(\frac{1}{k\dim Q}-\lambda-\frac{e^{-S_{\rm micr}(E_*,Q)}}{(\dim Q)^2}\right)r_Q(\lambda)+1=0  \,.
\end{equation}
Solving the equation and applying \eqref{eq:evaluesdensity}, we obtain
the symmetry-resolved eigenvalue density in the microcanonical ensemble\footnote{see \cite{Lu:2014jua} for discussions on the choice of the sign of the square root}
\begin{align}
\label{eq:microdensitystates}
    D_{Q,\mathrm{micr}}(\lambda)&=(\dim Q k -e^{S_{\rm micr}(E_*,Q)} \dim Q^2)\delta(\lambda)\Theta(\dim Q k -e^{S_{\rm micr}(E_*,Q)} \dim Q^2)\nonumber\\ &+\frac{e^{S_{\rm micr}(E_*,Q)}\; \dim Q^3\;k}{2\pi\lambda}\sqrt{(\lambda_+-\lambda)(\lambda-\lambda_-)}\Theta(\lambda-\lambda_-)\Theta(\lambda_+-\lambda),
\end{align}
where the endpoints of the continuous part of the spectrum are
\begin{align}
    \lambda_\pm= \frac{e^{-S_{\rm micr}(E_*,Q)}}{\dim Q^2 \;k}\left(e^{\frac{S_{\rm micr}(E_*,Q)}{2}}\sqrt{\dim Q}\pm\sqrt{k}\right)^2\,.
    \label{eq:lambdapm}
\end{align}
Due to the Heaviside function in \eqref{eq:microentropy_def}, these non-trivial solutions are valid only if the center of the energy window and the subsystem charge satisfy $E_*-\mathcal{C}(Q)>0$.

The first term \eqref{eq:microdensitystates}, which contains $\delta(\lambda)$, vanishes when
\begin{align}
   k\dim Q=e^{S_{\rm micr}(E_*,Q)}(\dim Q)^2,
\end{align}
or equivalently
\begin{align}
\label{eq:Pagetimefromresolvent}
    k=e^{S_{\rm micr}(E_*,Q)}\dim Q.
\end{align}
From the physical point of view, this value of $k$ signals the transition between the growing and the saturating regimes of the symmetry-resolved entanglement entropy, i.e., the two regimes of the Page curve. Thus, \eqref{eq:Pagetimefromresolvent} defines the fixed-charge sector Page time in the microcanonical ensemble.  The result in \eqref{eq:microdensitystates} shows that, in any charge sector, the eigenvalue density acquires a delta function at zero only after the Page time.

\begin{figure}
  \centering
  \includegraphics[scale=0.5]{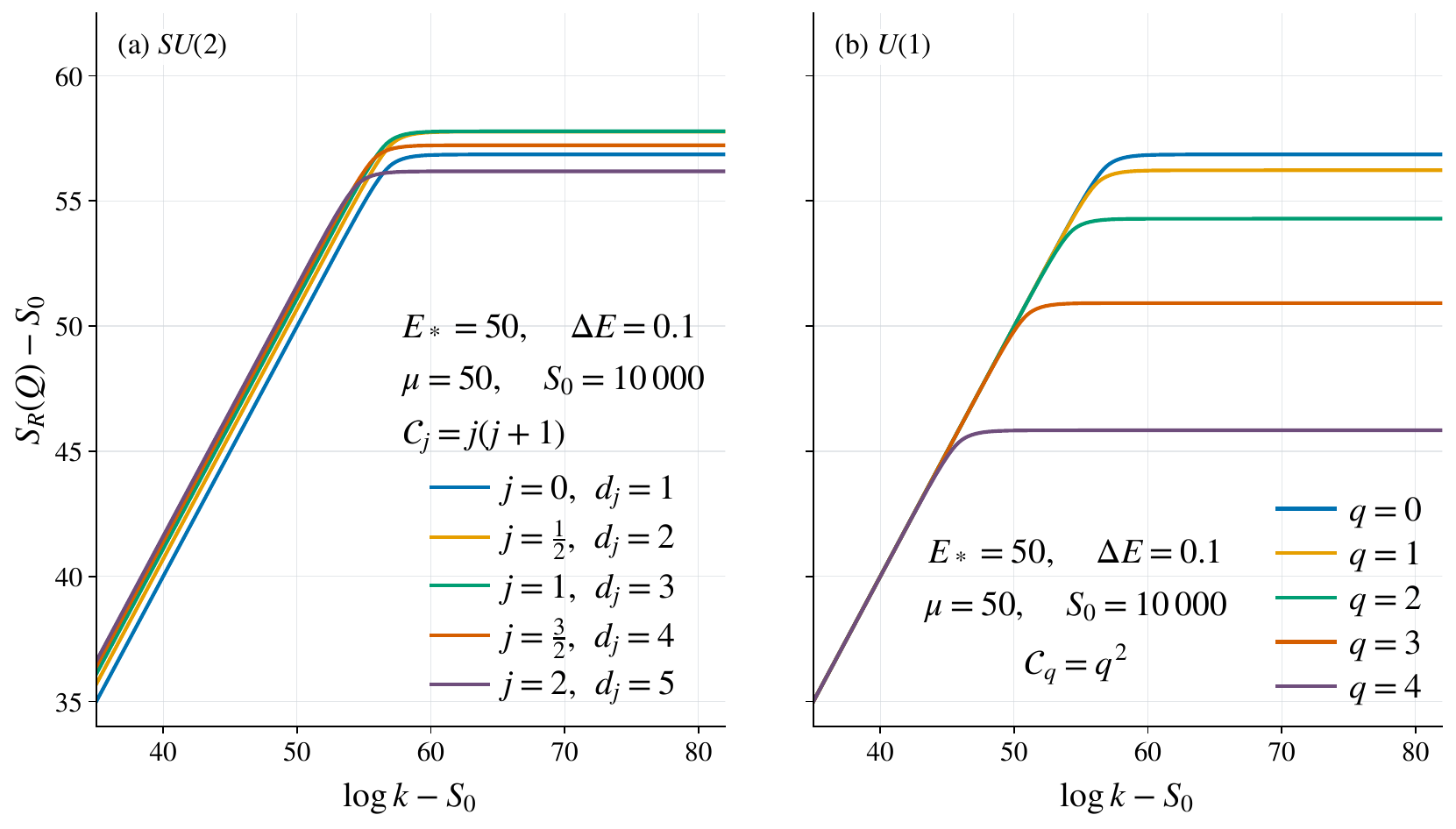}
  \caption{Microcanonical symmetry-resolved entanglement entropies for gauge groups $\mathrm{SU}(2)$ (left panel) and $\mathrm{U}(1)$ (right panel) for various values of $j$ integer and half-integer and $q$ integer respectively. The center of the microcanonical window is chosen to be $E_*=50$ while the size of the window is chosen to be $\Delta E= 0.1$ in both cases. For $G=\mathrm{SU}(2)$ there is a competition between $d_j=2j+1$ and $\mathcal{C}_j=j(j+1)$ leading to a non-monotonic behavior of the Page time with $j$, while for $G=\mathrm{U}(1)$ there is a monotonic decrease of Page times and saturation values for increasing values of $\vert q\vert $.
}
\label{fig:U1_SU2microcanonical}
\end{figure}

Substituting $D_{Q,\mathrm{micr}}(\lambda)$ into \eqref{eq:SREres}, we obtain the microcanonical symmetry-resolved entanglement entropy of the radiation
\begin{align}
    S_R(Q)
    &=
    \begin{cases}
        \displaystyle
        \log\!\left(k\dim Q\right)
        -\frac{k}{2e^{S_{\rm micr}(E_*,Q)}\dim Q},
        & k\leq e^{S_{\rm micr}(E_*,Q)}\dim Q,
        \\[3mm]
        \displaystyle
        S_{\rm micr}(E_*,Q)+2\log\dim Q
        -\frac{e^{S_{\rm micr}(E_*,Q)}\dim Q}{2k},
        & k\geq e^{S_{\rm micr}(E_*,Q)}\dim Q.
    \end{cases}
    \label{eq:SREE_microcan}
\end{align}
In Fig.~\ref{fig:U1_SU2microcanonical}, we show this quantity explicitly for $G=\mathrm{SU}(2)$ (left panel) and $G=\mathrm{U}(1)$ (right panel) as functions of $\log k - S_0$, for a representative choice of the parameters. For $G=\mathrm{SU}(2)$, we label the charge sectors by $j$, which takes integer and half-integer values, while for $G=\mathrm{U}(1)$ we denote the charge by $Q=q$ to distinguish it from the general case. In the first case, $\dim Q \equiv d_j = 2j+1$ and $\mathcal{C}(Q) \equiv \mathcal{C}_j = j(j+1)$, while in the second case $\dim Q \equiv d_q = 1$ and $\mathcal{C}(Q) \equiv \mathcal{C}_q = q^2$. All the curves display the expected growth, followed by saturation starting at the Page time given in \eqref{eq:Pagetimefromresolvent}. In the $\mathrm{U}(1)$ case, both the Page time and the late-time saturation value decrease monotonically as $\vert q\vert$ increases. This means that, by \eqref{eq:microentropy}, at a fixed value of the center of the microcanonical energy window, higher charge leaves less states to purify the Hawking radiation. In the $\mathrm{SU}(2)$ case, instead, the competition between $d_j$ and $\mathcal{C}_j$ makes them non-monotonic in the irreducible representation label $j$.

To reconstruct the full entanglement entropy of the radiation through \eqref{eq:EEDecomp}, we need the probability of each charge sector.
The probability in \eqref{eq:probability_final expression} are valid in the canonical ensemble. In the microcanonical ensemble, its expression is different for two reasons.
 In contrast to the canonical ensemble, where the BF contribution is weighted by $e^{-\beta\mathcal{C}(Q)}$, fixing the total energy has the sole effect of shifting the energy window available in the JT sector by $\mathcal{C}(Q)$, while leaving no Boltzmann factor from the BF sector. However, the charge distribution is non-uniform in the microcanonical energy window due to the charge dependence introduced in $Z_{1,\mathrm{JT}}\big|_{\rm micr}$, as in \eqref{eq:Z1_micro}. Taking into account the degeneracy $\dim Q$ of each charge sector, the
 charge-sector probability reads
\begin{align}
\label{eq:microcan_P}
    P_\mathrm{micr}(Q)=\frac{\dim Q Z_{1,\mathrm{JT}}\big|_{\rm micr}(Q)}{\sum_{Q'}\dim Q' Z_{1,\mathrm{JT}}\big|_{\rm micr}(Q')}.
\end{align}
By construction, $Z_{1,\mathrm{JT}}\big|_{\rm micr}(Q)$ vanishes whenever the center $E_*$ of the microcanonical window does not satisfy $E_*-\mathcal{C}(Q)>0$. Hence, only charge sectors compatible with the chosen energy window contribute to the microcanonical ensemble.

As already observed for the canonical ensemble, the suppression of charge sector probability in the microcanonical ensemble is controlled primarily by their Casimir energy $\mathcal{C}(Q)$, rather than directly by the dimension of the representation. Indeed, increasing $\mathcal{C}(Q)$ reduces the energy available to the JT gravity sector and therefore decreases the number of states compatible with the microcanonical window. This suppression competes with the multiplicity factor $\dim Q$ that appears in $P_{\mathrm{micr}}(Q)$. Although representations with larger dimensions often also have larger Casimirs, there is generally no one-to-one relation between these two quantities.

To finally write the total entanglement entropy of the radiation, it is convenient to introduce the set of charge sectors with support inside the chosen microcanonical energy window
\begin{align}
    \mathcal{A}(E_*,\Delta E)
    =
    \left\{
        Q\,\middle|\,E_*+\frac{\Delta E}{2}>\mathcal{C}(Q)
    \right\}\,.
\end{align}
Notice that this set implements the exact support of the allowed charge sectors,
which, in the limit of small $\Delta E$, reduces to the condition
$E_*>\mathcal C(Q)$ discussed before.
Substituting \eqref{eq:SREE_microcan} and \eqref{eq:microcan_P} into \eqref{eq:EEDecomp}, we obtain the total entanglement entropy in the microcanonical ensemble
\begin{align}
\label{eq:resumm_micro}
    S_{R,\mathrm{micr}} 
    &=
    -\sum_{Q\in\mathcal A}
    P_{\mathrm{micr}}(Q)\log P_{\mathrm{micr}}(Q)
    \\
    &\quad+
    \sum_{\substack{Q\in\mathcal A\\
                    k\leq e^{S_{\rm micr}(E_*,Q)}\dim Q}}
    P_{\mathrm{micr}}(Q)
    \left[
        \log\!\left(k\dim Q\right)
        -
        \frac{k}{2e^{S_{\rm micr}(E_*,Q)}\dim Q}
    \right]
    \nonumber\\
    &\quad
    +
    \sum_{\substack{Q\in\mathcal A\\
                    k\geq e^{S_{\rm micr}(E_*,Q)}\dim Q}}
    P_{\mathrm{micr}}(Q)
    \left[
        S_{\rm micr}(E_*,Q)
        +
        2\log\dim Q
        -
        \frac{e^{S_{\rm micr}(E_*,Q)}\dim Q}{2k}
    \right].\nonumber
\end{align}
The first term is the fluctuation entropy associated with the distribution over the admissible charge sectors, while the remaining two terms give the probability-weighted symmetry-resolved entropies before and after the corresponding charge-dependent Page times.

\subsection{Comparison of the ensembles}
\label{subsec:ensemble_comparison}
We conclude this analysis with a comment on the comparison between the results in the two considered ensembles. While in \cite{Penington:2019kki} they differ only by canonical-microcanonical corrections, in our analysis the further difference is due to the constraint on the allowed charge sectors arising by fixing the microcanonical window.
\begin{figure}
  \centering
  \includegraphics[scale=0.5]{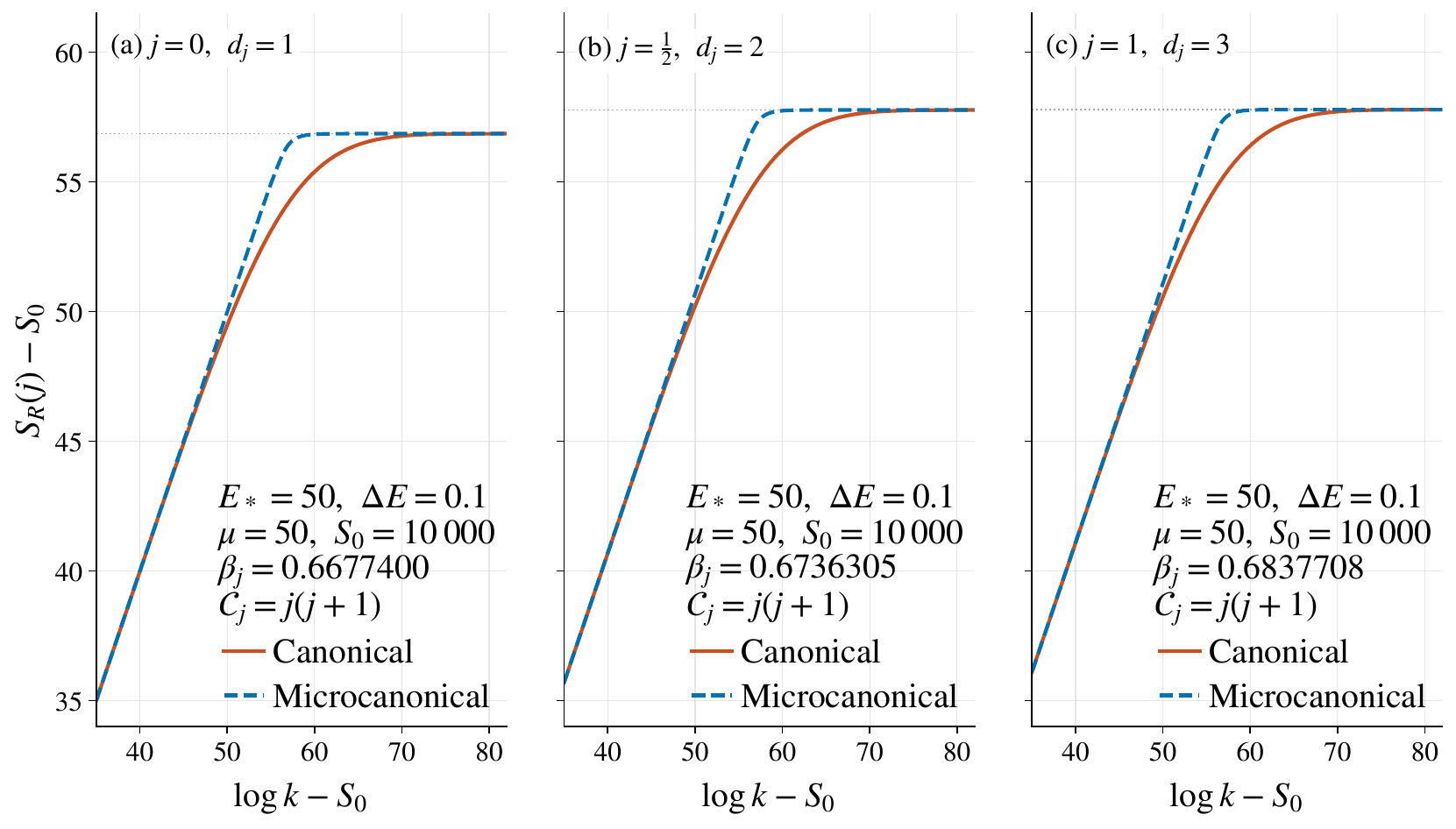}
  \caption{Comparison of the symmetry-resolved microcanonical (dashed) and canonical (solid) Page curves for $G=\mathrm{SU}(2)$ at selected values of $j$. To match the saturation values of the Page curves in the two ensembles, we tune the inverse temperature in the formula for the result in the canonical ensemble. The resulting inverse temperatures depend on the charge sector, and we therefore denote them by $\beta_j$. The largest deviations between the two ensembles occur around the Page transition.}
  \label{fig:SU2matched}
\end{figure}
A quantitative comparison of the symmetry-resolved entanglement entropies as functions of $\log k - S_0$, i.e.\ the symmetry-resolved Page curves, in the two ensembles considered is shown in Fig.~\ref{fig:SU2matched} for the gauge group $G=\mathrm{SU}(2)$ and three different charge sectors. We fix the parameters of the microcanonical curves as indicated in the panels, and we adjust the inverse temperature in the canonical ensemble by requiring that the saturation values of the Page curves in the two ensembles coincide. This results in different inverse temperatures in the three sectors, which we therefore denote by $\beta_j$. The figure clearly shows that the main deviations between the Page curves in the two ensembles occur around the Page time. This is not surprising, since the different canonical and microcanonical entropies \eqref{eq:ScanQ} and \eqref{eq:microentropy_def} enter in the expressions \eqref{eq:kpage} and \eqref{eq:Pagetimefromresolvent} respectively for the Page time.

\subsection{The special case of abelian gauge symmetry}
\label{subsec:U(1)}
Finally, we discuss the case in which the gauge symmetry group is abelian, i.e. $G=\mathrm{U}(1)$. On the one hand, this introduces simplifications in the computation, allowing for an explicit resummation over the charge sectors. On the other hand, it leads to the emergence of interesting physical properties.

The irreducible representations of $\mathrm{U}(1)$ are labeled by integers and, due to its abelian nature, are all one-dimensional, i.e. $\dim Q=1$ for any $Q$. In all the previous results for the canonical ensemble, the dependence of the entanglement entropies on the charge sector has entered only through $\dim Q$. Therefore, when $\dim Q=1$ for every $Q$, all the symmetry-resolved entanglement entropies coincide, i.e. entanglement equipartition emerges in the presence of an abelian gauge symmetry. More precisely, all the symmetry-resolved entanglement entropies receive contributions only from the JT gravity sector, namely $S^{(n)}_{R}(Q)=S^{(n)}_{R,{\rm JT}}$, where the expressions for $S^{(n)}_{R,{\rm JT}}$ were derived in \cite{Penington:2019kki}.

When the symmetry-resolved Rényi entropies satisfy exact equipartition, as in the present case, the total Rényi entropy $S^{(n)}_{R}$ can be decomposed into contributions from the different charge sectors, a decomposition that is not available in general.
As in the previous sections, to distinguish it from the general case, we label the $\mathrm{U}(1)$ charge sectors with the letter $q\in \mathbb{Z}$ instead of $Q$.
Using \eqref{eq:RDM_decompostions_gravity} in the definition of Rényi entropy of the (unresolved) reduced density matrix, we obtain
\begin{equation}
    S^{(n)}_{R}=S^{(n)}_{R}(q)+ \frac{1}{1-n}\log \left(\sum_{q\in\mathbb{Z}} P(q)^n \right)=S^{(n)}_{R,{\rm JT}}+ \frac{1}{1-n}\log \left(\sum_{q\in\mathbb{Z}} P(q)^n \right)\label{eq:renyi decomposition}\,,
\end{equation}
where we have used the fact that the symmetry-resolved Rényi entropy is independent of the charge sector and is given solely by the JT gravity contribution.
The formula \eqref{eq:renyi decomposition} can be regarded as the generalization of \eqref{eq:EEDecomp} to the total Rényi entropies, with the difference that it holds only in the presence of exact equipartition.

\begin{figure}
  \centering
  \includegraphics[scale=0.5]{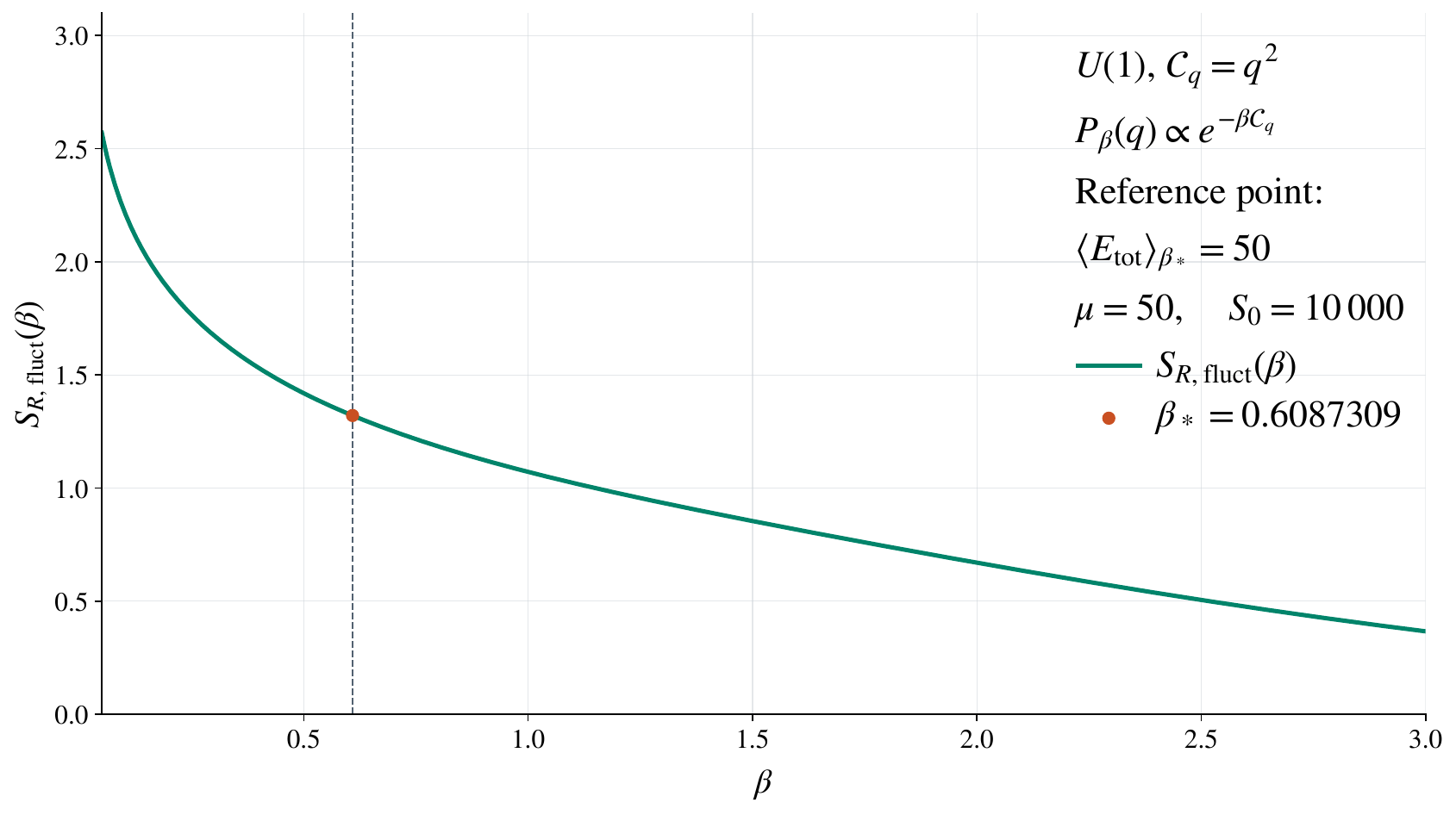}
  \caption{The exact fluctuation entropy \eqref{eq:SfluctU1} in the canonical ensemble as function of $\beta$ for a U(1) gauge group. The value $\beta_*$ signaled by the vertical dashed line indicates the inverse temperature corresponding to the expectation value of the total energy being $\langle E_{\mathrm{tot}}\rangle_{\beta_*}=50$.
  }
  \label{fig:Sfluct}
\end{figure}

The decomposition \eqref{eq:renyi decomposition} tells us that, if we know the symmetry-resolved Rényi entropies and the charge sector probabilities $P(q)$, we can determine the total Rényi entropies. Specializing the expression in \eqref{eq:probability_final expression} to the $\mathrm{U}(1)$ symmetry, the sum over the charge sectors can be performed explicitly. The $\mathrm{U}(1)$ Casimir is simply $\mathcal{C}_q=q^2$, and $\dim q=1$ for every charge sector. Thus,
\begin{equation}
    \sum_{q\in\mathbb{Z}} P(q)^n=\frac{\vartheta_3(0,e^{-\beta n})}{[\vartheta_3(0,e^{-\beta })]^n}\,,
\end{equation}
where $\vartheta_3(0,x)$ is the third Jacobi elliptic theta.
Using this resummation into
\eqref{eq:renyi decomposition}, we obtain
\begin{equation}
  S^{(n)}_{R}= S^{(n)}_{R,{\rm JT}}+ \frac{\log \vartheta_3(0,e^{-\beta n})-n\log \vartheta_3(0,e^{-\beta })}{1-n}  \,.
\end{equation}
In the replica limit $n\to 1$, we obtain the total entanglement entropy
\begin{equation}
\label{eq:EEtot_U1}
  S_{R}=S_{R,{\rm JT}}+(1-\beta\partial_\beta ) \log\left[\vartheta_3(0,e^{-\beta})\right]\,.
\end{equation}
Comparing with \eqref{eq:EEDecomp} and using that $S_{R}(q)=S_{R,{\rm JT}}$ in all charge sectors, we identify the fluctuation entropy as
\begin{align}
    \label{eq:SfluctU1}
    S_{R,\mathrm{fluct}}=(1-\beta\partial_\beta ) \log\left[\vartheta_3(0,e^{-\beta})\right]\,,
\end{align}
which implies that, compared to the uncharged model in \cite{Penington:2019kki}, the total entanglement entropy \eqref{eq:EEtot_U1} receives a temperature-dependent correction due to the presence of a conserved charge. This is exactly the fluctuation entropy \eqref{eq:SfluctU1}, which is plotted in Fig.\,\ref{fig:Sfluct} as a function of $\beta$ for a representative set of parameters.
\begin{figure}
  \centering
  \includegraphics[scale=0.5]{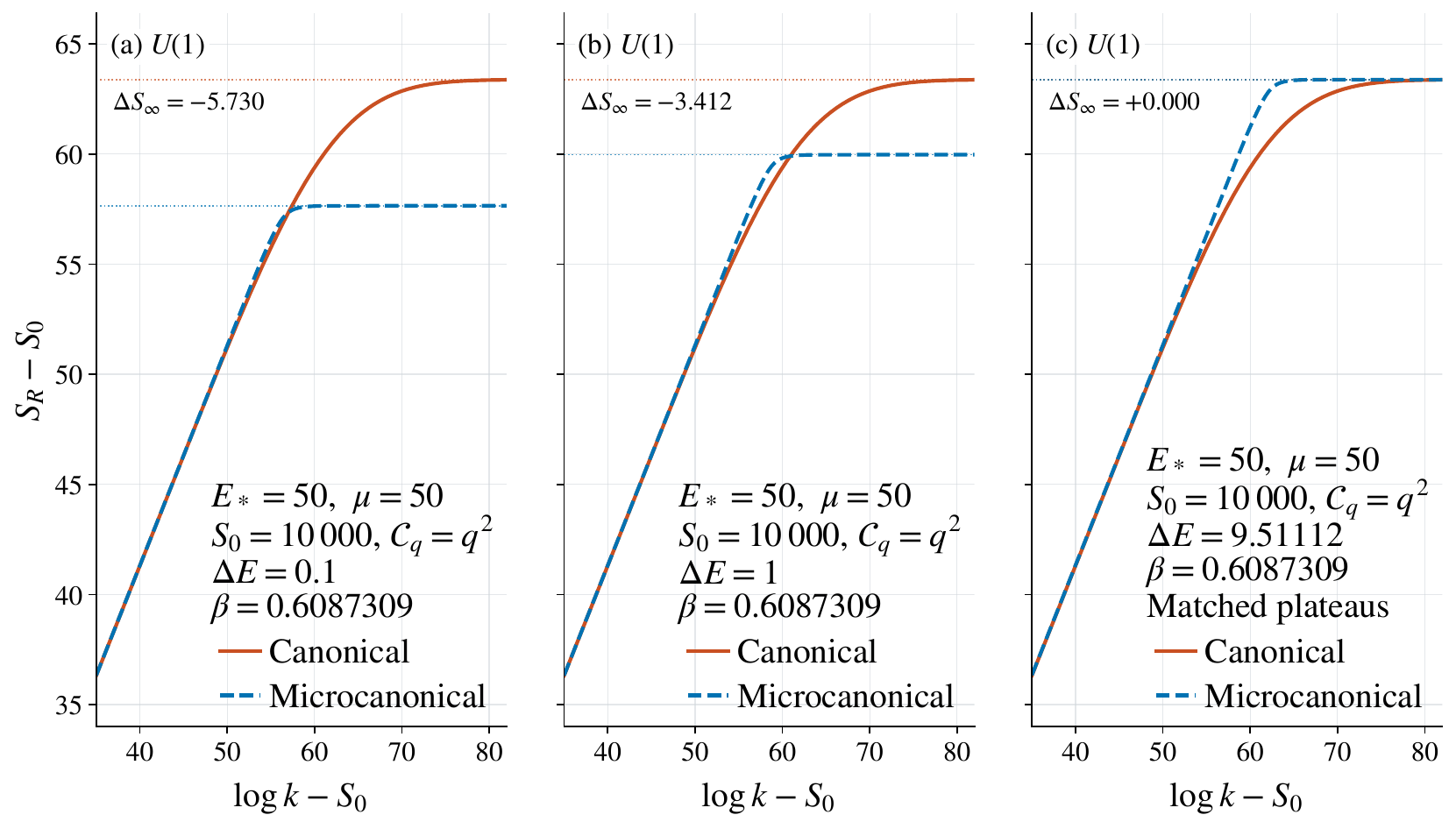}
  \caption{
  Comparison of the total entanglement entropy  in the microcanonical and canonical ensembles, given by \eqref{eq:resumm_micro} and \eqref{eq:renyi decomposition} (with $n\to 1$) respectively, plotted as functions of $\log k - S_0$, for a $\mathrm{U}(1)$ gauge group. The inverse temperature in the canonical ensemble corresponds to the vertical dashed line in Fig.~\ref{fig:Sfluct}, and is chosen so that the expectation value of the total canonical energy matches the center of the microcanonical window. The different panels correspond to different widths $\Delta E$ of the microcanonical window, increasing from left to right. As $\Delta E$ increases, the agreement between the late-time saturation values in the two ensembles improves.}
  \label{fig:U1resum}
\end{figure}

We conclude this subsection by comparing the total entanglement entropy in the canonical and microcanonical ensembles for the example of a $\mathrm{U}(1)$ gauge group. In Fig.~\ref{fig:U1resum}, we plot the two entanglement entropies, with $S_0$ subtracted, as functions of $\log k - S_0$. These are obtained after the resummations \eqref{eq:resumm_micro} for the microcanonical curves and \eqref{eq:renyi decomposition} (and the limit $n\to 1$) for the canonical curves, and are evaluated for a representative set of parameters. The canonical entanglement entropy is computed for the value of $\beta$ highlighted by the vertical dashed line in Fig.~\ref{fig:Sfluct}, while the microcanonical one is shown for different widths of the energy window, corresponding to the three panels. We observe that, as $\Delta E$ increases, the late-time saturation value of the microcanonical entanglement entropy increases, and only for very large $\Delta E$ do the plateaux of the two curves coincide. This is due to the fact that, as the microcanonical window widens, more states contribute to the entanglement entropy. 
For the narrow windows shown here the microcanonical plateau is
lower. Widening the window increases the available state count and can produce a matching
plateau, although the narrow-window approximation is no longer controlled there.
We stress that, even when the two saturation values coincide, the two Page curves still deviate from each other around the Page time, as observed in Fig.~\ref{fig:SU2matched} for the symmetry-resolved entanglement entropies in the case of non-Abelian gauge groups.

\subsection{Charged and neutral emission in the charged PSSY model}
\label{subsec:emission}

We conclude the analysis of the symmetry-resolved entanglement of the charged PSSY model with a discussion of what this model can teach us about black hole evaporation. It is natural to ask this question, since the Page times \eqref{eq:Pagetimefromresolvent} in different charge sectors of the microcanonical ensemble are equal to the total number of states which belong to this sector. As a consequence studying the Page time at different energies and charges gives insight into which final black holes states, after an emission process, are entropically preferred. In particular, we comment on how the model treats the emission of neutral and charged radiation, and under which conditions one is preferred over the other. We restrict this discussion again to the case with $G=\mathrm{U}(1)$, since, for this choice of gauge group, the charge dependence of the symmetry-sector probabilities and Page times is particularly transparent.

At fixed temperature, i.e.\ in the canonical ensemble, the charge-sector probabilities in \eqref{eq:probability_final expression} decrease as $e^{-\beta q^2}$, while the symmetry-resolved entanglement entropy curves are independent of $q$. In the microcanonical ensemble, increasing $\vert q\vert$ at fixed total energy reduces the energy available in the JT gravity sector and, hence, the number of states in \eqref{eq:microentropy}, which here we denote by $\Omega_q(E)=\Omega_{\mathrm{JT}}(E-q^2)$ for convenience. The corresponding Page time therefore decreases, according to \eqref{eq:Pagetimefromresolvent}. The charge-sector probabilities in \eqref{eq:microcan_P} also contain the brane preparation factor $y(E-q^2)$, where we have used that $\mathcal{C}(Q)=q^2$ for a $\mathrm{U}(1)$ gauge group. When its variation over the energy window is negligible, the charge dependence in \eqref{eq:microcan_P} is governed by the same state counting $\Omega_q(E)$. An earlier Page transition in a large-charge sector thus reflects the smaller number of available energy states. For non-Abelian groups, on the other hand, this reduction competes with the dimensionality $\dim Q>1$ of the irreducible representation.

To give these observations a dynamical interpretation, we treat evaporation as a quasi-static sequence of equilibrated states. We assume that equilibration within each energy and charge sector takes place on a timescale short compared with the macroscopic evolution of the black hole. This separation of timescales is motivated, among other things, by the rapid-mixing assumption of Hayden and Preskill, the fast-scrambling conjecture, and holographic shock-wave calculations~\cite{Hayden:2007cs,Sekino:2008he,Shenker:2013pqa}. As a consequence, transition rates may be averaged over the corresponding microcanonical shells.

Consider the emission process
\begin{align}
    (E,q)\longrightarrow(E-\omega,q-\delta q),
\end{align}
where $E$ is the total energy and $\omega$ and $\delta q$ denote the emitted energy and charge respectively. Defining
\begin{align}
    \varepsilon &= E-q^2,&\Delta\mathcal C &= q^2-(q-\delta q)^2=2q\delta q-(\delta q)^2,
\end{align}
the final JT gravity excitation energy is
\begin{align}
    \varepsilon'
    =\varepsilon-\omega+\Delta\mathcal C\,,
\end{align}
where $\varepsilon=0$ is the lowest allowed energy in the JT gravity sector. We note that the largest allowed value of $q$ defines the extremal charge of our model and gives the corresponding minimal energy $\varepsilon$ in the JT gravity sector.

For microscopically reversible dynamics, averaging uniformly over equally sized energy windows gives detailed balance between emission and the reverse absorption process, leading to the ratio between the rates
\begin{align}
    \frac{\gamma_{\mathrm{em}}(E,q,\omega,\delta q)}{\gamma_{\mathrm{abs}}(E-\omega,q-\delta q,\omega,\delta q)}&=\frac{\Omega_{q-\delta q}(E-\omega)}{\Omega_q(E)}\nonumber\\
    &=\exp\!\left[S_{\mathrm{micr}}(E-\omega,q-\delta q)-S_{\mathrm{micr}}(E,q)\right],
\end{align}
with $S_{\mathrm{micr}}(E,q)=\log\Omega_q(E)$. Thus, the emission-to-absorption ratio has the same dependence on the entropy change as semiclassical tunneling probabilities~\cite{Parikh:1999mf}. For a sufficiently small change in excitation energy, it reduces to
\begin{align}
    \frac{\gamma_{\mathrm{em}}(E,q,\omega,\delta q)}{\gamma_{\mathrm{abs}}(E-\omega,q-\delta q,\omega,\delta q)}&\simeq e^{-\beta_{\mathrm{micr}}(\varepsilon)(\omega-\Delta\mathcal C)},&\beta_{\mathrm{micr}}(\varepsilon)&=\partial_\varepsilon\log\Omega_{\mathrm{JT}}(\varepsilon)\,,
\end{align}
where we have used that \eqref{eq:microentropy_def} implies that $\Omega_q(E)=\Omega_{\rm JT}(\varepsilon)$.

To compare the emission of charged and neutral radiation, we additionally consider the transition matrix elements of this process. Let us define $\gamma_{\rm em}(E,q,\omega,\delta q)\equiv\gamma_{\delta q}(\omega)\equiv d\Gamma_{\delta q}/d\omega$. Due to Fermi's golden rule, in the limit of narrow microcanonical window $\Delta E$, we can write $\gamma_{\delta q}(\omega)$ as the product between the spectral density $\theta_{\rm JT}(\varepsilon-\omega+\Delta\mathcal{C}) $ and a function $\mathcal K_{\delta q}(E,q,\omega)$ encoding the remaining contribution.
This factorization of the transition rates also appears in calculations of neutral and charged scalar emission from near-extremal black holes \cite{Brown:2024ajk,Betzios:2025sct}. We, therefore, consider the ratio
\begin{align}
    \frac{\gamma_{\delta q}(\omega)}{\gamma_0(\omega)}&=\frac{\mathcal K_{\delta q}(E,q,\omega)}{\mathcal K_0(E,q,\omega)}\frac{\theta_{\mathrm{JT}}(x+\Delta\mathcal C)}{\theta_{\mathrm{JT}}(x)}\nonumber\\
    &=\frac{\mathcal K_{\delta q}(E,q,\omega)}{\mathcal K_0(E,q,\omega)}\frac{\sinh\!\left(2\pi\sqrt{2(x+\Delta\mathcal C)}\right)}{\sinh\!\left(2\pi\sqrt{2x}\right)}\,,
\end{align}
where we have defined $x=\varepsilon-\omega$ and we have used \eqref{eq:Z_nfrom JT}.
When both neutral and charged emission are allowed, we have both ${\delta q}=0$ and ${\delta q}\neq 0$ respectively, which implies, since the energy in the JT gravity sector has to be positive, $x>0$ and $x+\Delta\mathcal C>0$.
The corresponding kinematic ranges are
\begin{align}
    0<\omega<\varepsilon\qquad &\text{for neutral emission},\\
0<\omega<\varepsilon+\Delta\mathcal C\qquad &\text{for charged emission}.
\end{align}
As $\varepsilon$ decreases, the neutral window closes, whereas discharge can remain possible and increase the excitation energy.

Since $\theta_{\mathrm{JT}}$ 
is an increasing function of its argument, a discharge process with $\Delta\mathcal C>0$ has a larger final-state density than neutral emission with $\Delta\mathcal C=0$ at the same $\omega$. Thus,
for equal kernels $\mathcal{K}_{\delta q}=\mathcal{K}_0$, charged emission is favored. More generally, the charged emission dominates when
\begin{align}
    \frac{\mathcal K_{\delta q}}{\mathcal K_0}>\frac{\theta_{\mathrm{JT}}(x)}{\theta_{\mathrm{JT}}(x+\Delta\mathcal C)}.
\end{align}
For a given charged matter operator, the black hole contribution to $\mathcal{K}_{\delta q}$ can be obtained explicitly. In JT gravity coupled to a BF theory, the averaged squared matrix element for the transition from $(E,q)$ to $(E-\omega,q-{\delta q})$ can be read off from the spectral decomposition of the charged two-point function once the density of final black hole states has been factored out \cite{Iliesiu:2019lfc}. To determine the full $\mathcal{K}_{\delta q}$, one must also specify how this operator couples to the radiation field to produce an outgoing Hawking quantum of energy $\omega$ and charge ${\delta q}$. At leading order, the emission rate is proportional to the absolute square of this coupling, which does not enter the two-point function of the isolated black hole. For a near-extremal Reissner-Nordström black hole, this coupling can be determined by matching the matter field in the throat to radiation modes at infinity as in \cite{Rakic:2025svg}. This goes beyond the goal of this section and we postpone this effort for future investigations.
If we instead fix a positive $\Delta\mathcal C$ and adjust the parameter $x$, the density ratio favoring discharge increases as $x$ decreases. In contrast, creating charge from $q=0$ gives $\Delta\mathcal C=-({\delta q})^2$, implying that the charged emission is entropically suppressed with respect to the neutral one.

The process of emission, leading to the discharge of the black hole and to a corresponding deviation from or approach to extremality is characterized by
\begin{align}
    \varepsilon'-\varepsilon=\Delta\mathcal C-\omega.
\end{align}
In particular, $\varepsilon'-\varepsilon >0$ corresponds to the system moving away from extremality, while $\varepsilon'-\varepsilon <0$ describes the approach to it.
Neutral emission with $\Delta \mathcal{C}=0$ always lowers the excitation energy $\varepsilon'-\varepsilon$.
In contrast, charged emission, i.e. ${\delta q}\neq 0$, raises it when $\omega<\Delta\mathcal C$, lowers it when $\omega>\Delta\mathcal C$, and leaves it unchanged if they are equal.
For unit-charge discharge with ${\delta q}=1$ from a positive integer charge $q$, motion away from extremality therefore requires
\begin{align}
    \omega<2q-1.
\end{align}
In contrast, a charged channel can be entropically favored over neutral emission while still moving the black hole toward extremality.

This behavior has a direct qualitative counterpart in near-extremal Reissner–Nordström black holes, whose low-energy description contains JT gravity coupled to a $\mathrm{U}(1)$ sector \cite{Iliesiu:2020qvm}. Writing the excitation above extremality as $M-M_{\mathrm{ext}}(Q)$, the corresponding energy balance is
\begin{align}
    \Delta\varepsilon_{\mathrm{RN}}=M_{\mathrm{ext}}(Q)-M_{\mathrm{ext}}(Q-{\delta q})-\omega.
\end{align}
Neutral emission lowers this excitation energy, while sufficiently low-energy discharge increases it. Explicit near-extremal calculations likewise find that neutral cooling can be interrupted by charged emission, which moves the black hole away from extremality \cite{Brown:2024ajk}.
Our model reproduces this energy-balance mechanism from a state-counting perspective
and determines whether the charged emission has more allowed final states than the neutral one, once the energy is fixed. 
The relative emission rates, however, additionally depend on the microscopic details of how matter radiates out of the black hole. These details are not accounted for in our description. We hope to be able to go back to this question in future work.

\section{Quantifying the breaking of global symmetries}
\label{sec:symmetrybreaking}

In this section, we use the charged PSSY model as a controlled setting in which the violation of a naive global symmetry by quantum-gravitational effects can be studied quantitatively. Here, "naive" refers to a transformation that leaves the fixed-charge radiation density matrix invariant when only the semiclassical saddle described by a fully-disconnected diagram is retained. Previous computations have shown that the non-perturbative effects responsible for global symmetry violation can nevertheless give an $\mathcal O(1)$ contribution to suitable relative entropies once replica wormholes become relevant around the Page time \cite{Chen:2020ojn}. Our aim is to study this mechanism directly in the charged PSSY model by resumming the planar gravitational contributions, rather than relying on the island or quantum-extremal-surface prescription.
To achieve our goal, we exploit the quantum information tools reviewed in Sec.~\ref{sec:reviewquantuminfo}, in particular the symmetry-resolved relative entropy and the entanglement asymmetry.

\subsection{Measuring symmetry breaking via relative entropies}
\label{sec:RelEntBreaking}

In the coming sections, we aim to detect and quantify symmetry breakings in the charged PSSY model at the level of the radiation subsystem, i.e. as encoded in the reduced density matrix $\rho_R$. Due to the symmetry-resolved decomposition with respect to the gauge group discussed in Secs.\,\ref{sec:PSSY_symmetry_def} and \ref{sec:PSSY_symmetry}, it is necessary to further restrict our analysis to a generic fixed-charge reduced density matrix $\rho_R(Q)$.
The index structure of $\rho_R(Q)$ suggests to study the symmetry breaking of the unitary group $U(k)\times U(\dim Q)$
in every fixed-charge sector labeled by $Q$. The two factors have different physical meanings. The group $U(k)$ acts on the EOTW brane flavor index and is the naive global symmetry. By contrast, $U(\dim Q)$ acts on the index running over unitary irreducible representation labeled by $Q$ of the gauge group $G$.  We want to quantify the non-perturbative contributions to the  violation, if any, of these two symmetries.

To diagnose symmetry violation, we begin by comparing the normalized fixed-charge reduced density matrix $\rho_R(Q)$ with the reduced density matrix
\begin{align}
    \label{eq:SrelUrhoU}
    \sigma_R(Q)=U\rho_R(Q)U^\dagger\,,
\end{align}
obtained by transforming $\rho_R(Q)$ through a generic $U(k)\times U(\dim Q)$ transformation unitarily represented by $U$ on the radiation Hilbert space. If the reduced density matrix $\rho_R(Q)$ is symmetric with respect to $U(k)\times U(\dim Q)$, it commutes with every unitarily represented element of the group and, therefore, $\sigma_R(Q)=\rho_R(Q)$. We analyze the symmetry breaking of $U(k)\times U(\dim Q)$ at the level of the radiation subsystem 
through the symmetry-resolved relative entropy
\begin{align}
    S\!\left(\rho_R(Q)\middle\Vert\sigma_R(Q)\right)=\operatorname{Tr}\left(\rho_R(Q)\log\rho_R(Q)\right)-\operatorname{Tr}\left(\rho_R(Q)\log\sigma_R(Q)\right).
\end{align}
Indeed, this quantity is non-negative and vanishes if and only if
$\sigma_R(Q)=\rho_R(Q)$, resulting as a natural proxy of symmetry breaking. The relative entropy can be computed through the following replica trick
\begin{equation}
    \label{eq:relative-entropy-replica_lim}
S\!\left(\rho_R(Q)\middle\Vert\sigma_R(Q)\right)= \lim_{n\rightarrow 1}S^{(n)}\!\left(\rho_R(Q)\middle\Vert\sigma_R(Q)\right)\,,
\end{equation}
where
\begin{equation}
 \label{eq:relative-entropy-replica}
 S^{(n)}\!\left(\rho_R(Q)\middle\Vert\sigma_R(Q)\right)\equiv\frac{1}{n-1} \left[\log\operatorname{Tr}\rho_R(Q)^n-\log\operatorname{Tr}\left(\rho_R(Q)\sigma_R(Q)^{n-1}\right)\right]\,.
\end{equation}
The mixed moments appearing in this expression given by the products of powers of $\rho_R(Q)$ and $\sigma_R(Q)$ can be evaluated in a similar manner as the moments of $\rho_R(Q)$ and can subsequently be resummed using a modified resolvent method \cite{Kudler-Flam:2022jwd}.

In the coming sections we show that the symmetry $U(\dim Q)$ is not broken at any order and we argue that this is a consequence of the BF gauge constraint and of the irreducibility of $Q$.
We compute exemplary planar diagrams to provide a direct illustration of this invariance. The gauge constraint explains why it persists beyond the planar approximation. After clarifying this point, we focus on the remaining $U(k)$ symmetry. As opposed to $U(\dim Q)$, it is not protected by the gauge-constraint and has a non-vanishing relative entropy, signaling and quantifying its symmetry breaking.

\subsubsection{Invariance under $U(\dim Q)$}
\label{subsec:gauge_invariance}

To analyze the $U(\dim Q)$ symmetry and its possible breaking,
we begin by explicitly studying the planar diagrams with two boundaries. These enters in the computation of the quantity in \eqref{eq:relative-entropy-replica} evaluated at $n=2$. 
In this computation, we neglect the contribution from non-planar diagrams, following the discussion in Sec.\,\ref{sec:PSSY_symmetry_def} (see also \cite{Kudler-Flam:2022jwd}). 

For the present analysis, $\sigma_R(Q)$ is given by \eqref{eq:SrelUrhoU}, where $U$ is an element of $U(\dim Q)$ and acts trivially on the $U(k)$ indices of $\rho_R(Q)$.
Using the expression for the fixed-charge reduced density matrix \eqref{eq:RDM_decompostions_gravity}, the second term on the right-hand side of \eqref{eq:relative-entropy-replica} with $n=2$ reads 
\begin{align}
    \mathrm{Tr}\, \sigma_R(Q)\rho_R(Q)=\frac{1}{\mathcal{N}^2P(Q)^2}\sum_{\{i_l\}}\sum_{\{a_m \}}U_{a_1a_2}U_{a_3a_4}^\dagger\overline{\langle \psi_{i_1,a_2}(Q) \vert \psi_{i_2,a_3}(Q) \rangle\langle \psi_{i_2,a_4}(Q) \vert \psi_{i_1,a_1}(Q) \rangle}.
    \label{eq:secondmoment_relative}
\end{align}
Generalizing the construction of the diagrams in Sec.\,\ref{sec:PSSY_symmetry_def} to the overlaps with the index structure in \eqref{eq:secondmoment_relative},
the contribution to this second moment coming from the fully connected planar diagram is
\begin{align}
    \mathrm{Tr}\, \sigma_R(Q)\rho_R(Q)\vert_\mathrm{con}=\frac{k^2Z_{2,\mathrm{JT}}U_{a_1a_2}U_{a_3a_4}^\dagger}{\mathcal{N}^2P(Q)^2}\int dg_1 dg_2\; Q_{a_4 a_3}(g_1)Q_{a_2 a_1}(g_2)\mathcal{Z}_{2,G}(g_1,g_2)\,,
\end{align}
where $\mathcal{Z}_{2,G}(g_1,g_2)$ is defined in \eqref{eq:FTgroupirreducible representation}. Using the explicit expression in \eqref{eq:Z2G}, we obtain
\begin{align}
    \mathrm{Tr}\, \sigma_R(Q)\rho_R(Q)\bigg\vert_\mathrm{conn}=\frac{k^2Z_{2,\mathrm{JT}}U_{a_1a_2}U_{a_3a_4}^\dagger}{\mathcal{N}^2P(Q)^2 \dim Q}\delta_{a_4 b}\delta_{a_3 a}\delta_{a_2 a}\delta_{a_1 b}e^{-2\beta\mathcal{C}(Q)}=\mathrm{Tr}\rho_R^2(Q)\bigg\vert_{\rm conn}.
\end{align}
Comparing with the first term on the right-hand side of \eqref{eq:relative-entropy-replica}, we find that the fully connected diagram gives no contribution to $S^{(2)}\!\left(\rho_R(Q)\middle\Vert\sigma_R(Q)\right)$. The same can be straightforwardly verified for the contributions from the disconnected diagrams. This implies that the $S^{(2)}\!\left(\rho_R(Q)\middle\Vert\sigma_R(Q)\right)$ is identically zero. 
The generalization of this computation to planar diagrams with $n$ boundaries and the corresponding quantity $S^{(n)}\!\left(\rho_R(Q)\middle\Vert\sigma_R(Q)\right)$ can be obtained in a similar manner. For generic $n$, we find $S^{(n)}\!\left(\rho_R(Q)\middle\Vert\sigma_R(Q)\right)=0$ and, therefore, by \eqref{eq:relative-entropy-replica_lim}, $S\!\left(\rho_R(Q)\middle\Vert\sigma_R(Q)\right)=0$. This means that the symmetry $U(\dim Q)$ is not broken, i.e. $\rho_R(Q)$ is invariant under $U(\dim Q)$.

The calculation above is a particular manifestation of the gauge constraint.
To make this more transparent, we revisit the statement of \cite{Donnelly:2016auv} on the nature of a bipartite Hilbert space in gauge theories which we briefly mentioned in Sec.\,\ref{sec:model_def}.
The physical symmetry inherited from the gauge sector with gauge group $G$ after bipartition is the surface symmetry $G_S$. Consequently, each tensor factor of this bipartition transforms under a representation of $G_S$. In our case we additionally have $G\simeq G_S$. Consider now the irreducible representation of $G$ labeled by $Q$. Once we restrict to a fixed-charge sector $Q$, the Hilbert space of the radiation and the one of the black hole factorize. In particular, the fixed-charge Hilbert space of the radiation, that we previously denoted $\mathcal{H}_R^{(Q)}$, is a tensor product between the space $V_Q$ associated with the degrees of freedom of the gauge theory and $\mathcal{M}_{R,Q}$ which contains the gravitational degrees of freedom.

More precisely, we focus on the unitary irreducible representation
\begin{align}
    Q:G\rightarrow U(V_Q),
\end{align}
where $U(V_Q)$ is the group of unitary automorphisms on $V_Q$. After choosing an orthonormal basis for $V_Q$, we may therefore write $U(V_Q)\simeq U(\dim Q)$. This identification alone does not guarantee that $\rho_R(Q)$ is invariant under the group $U(\dim Q)$. This invariance instead follows from the gauge constraint, which holds in every realization of the ensemble.

To verify this fact, consider the normalized fixed-charge reduced density matrix in an arbitrary realization. Since the complete state is a singlet, tracing out the black hole implies
\begin{align}
    \left[\rho_R(Q),\boldsymbol{1}_{\mathcal{M}_{R,Q}}\otimes Q(g)\right]=0\qquad\text{for every }g\in G.
\end{align}
We now rewrite the fixed-charge reduced density matrix as
\begin{align}
    \rho_R(Q)=\sum_{i,j=1}^{k}\vert i\rangle\langle j\vert\otimes X_{ij},\qquad X_{ij}\in\operatorname{End}(V_Q).
\end{align}
The invariance under $Q(g)$ implies that each $X_{ij}$ commutes with $Q(g)$ for every $g\in G$. Since $Q$ is irreducible, Schur's lemma gives
\begin{align}
    X_{ij}=x_{ij}\boldsymbol{1}_{V_Q}\,,
\end{align}
with $x_{ij}$ complex number such that $x_{ij}=x^*_{ji}$.
Thus, the entire reduced density matrix is of the form
\begin{align}
\label{eq:factorized_rep}
    \rho_R(Q) =\Phi(Q)\otimes\frac{\boldsymbol{1}_{V_Q}}{\dim Q},\qquad\operatorname{Tr}\Phi(Q)=1,
\end{align}
where $\Phi(Q)$ is a reduced density matrix on $\mathcal{M}_{R,Q}$.

Crucially, Schur's lemma applies separately to every realization, since the singlet constraint holds in each realization. The factorization above, therefore, holds before ensemble averaging. The matrix $\Phi(Q)$ may differ between realizations, but the normalized identity on $V_Q$ is always the same. Non-planar and non-perturbative corrections consistent with the gauge constraint can affect the ensemble moments of $\Phi(Q)$, but cannot change this identity factor. Since $U(\dim Q)$ acts only on $V_Q$, the invariance remains exact both before and after the Page time. In particular, for $U=\boldsymbol{1}_{\mathcal{M}_{R,Q}}\otimes Y$ with $Y\in U(\dim Q)$, we have
\begin{equation}
    \sigma_R(Q)=U\rho_R(Q)U^\dagger=\rho_R(Q)\,,
    \end{equation}
    leading to
 \begin{equation}   S\!\left(\rho_R(Q)\middle\Vert\sigma_R(Q)\right)=0
\end{equation}
in every realization of the ensemble.

This argument extends to the full density matrix $\rho_R$, which is invariant under $G_S\simeq G$ and block diagonal in the charge sectors. The block-wise invariance under $U(\dim Q)$ therefore implies invariance of $\rho_R$ under
\begin{align}
    \mathcal{U} =\left\{ \bigoplus_Q \boldsymbol{1}_{\mathcal{M}_{R,Q}}\otimes Y_Q: Y_Q\in U(\dim Q)\right\}.
\end{align}
We should keep in mind that this invariance of the reduced density matrix does not imply an additional physical symmetry of the full system. The invariance of $\rho_R$ under the surface symmetry $G_S$ is proven by choosing  $Y_Q=Q(g)$ with the same group element $g$ in every charge sector.
More generally, the invariance under $Y_Q$ chosen independently follows from the identity factor in each one of the spaces $V_Q$ and is a consequence of the gauge constraint after bipartition.

\subsubsection{$U(k)$ symmetry breaking}
\label{subsec:Uk_breaking}

The breaking of the $U(k)$ symmetry associated with unitary rotations of the brane flavors in the PSSY model was discussed \cite{Chen:2020ojn}. In appendix C.2 of \cite{Chen:2020ojn}, the authors find that \eqref{eq:relative-entropy-replica} with $n=2$ is non-vanishing after the Page time. In this section, we detect the breaking of the same symmetry in the charged PSSY model. Focusing on the fixed-charge reduced density matrix, we extend the analysis of \cite{Chen:2020ojn} and quantify the symmetry breaking by computing \eqref{eq:relative-entropy-replica} for generic $n$ and the relative entropy \eqref{eq:relative-entropy-replica_lim} resumming all the contributions from planar diagrams using the resolvent method as in \cite{Kudler-Flam:2022jwd}.

We begin our analysis with a useful observation. We focus on the second term on the right-hand side of \eqref{eq:relative-entropy-replica}, where $\sigma_R(Q)$ is given by \eqref{eq:SrelUrhoU} with $U$ being a generic element of $U(k)$ acting non-trivially on the brane flavor indices and trivially on the ones of the gauge group. Given $n\geq 2$, restricting to the fully connected diagram only, we have
\begin{align}
    \label{eq:relativeUk_n_conn}\mathrm{Tr}\left[\rho_R(Q)\sigma_R^{n-1}(Q)\right]\bigg\vert_{\mathrm{conn}}=\frac{\sum_{i,j} U_{ii} U_{jj}^\dagger}{k^2}\mathrm{Tr}\left[\rho_R^n(Q)\right]\bigg\vert_{\mathrm{conn}}=c(U)\;\mathrm{Tr}\left[\rho_R^n(Q)\right]\bigg\vert_{\mathrm{conn}}\,,
\end{align}
where
\begin{align}
    c(U)=\frac{\vert\mathrm{Tr}\,U\vert^2}{k^2}\leq 1.
\end{align}
This result is obtained by adapting the computation in Sec.\,\ref{subsec:gauge_invariance} inserting in the diagrammatic expansion the elements of $U(k)$ instead of the ones of $U(\dim Q)$.
Notice that the expression in \eqref{eq:relativeUk_n_conn} is the same for a given group element $U$ and its inverse. The coefficient $c(U)=1$ when $U=e^{i\phi}\mathbf{1}_k$. Thus, the ratio $c$ provides a measure of how close $U$ is to a global phase rotation.

On the other hand, the contribution from the fully disconnected diagrams implies that
\begin{equation}
    \label{eq:relativeUk_n_disconn}\mathrm{Tr}\left[\rho_R(Q)\sigma_R^{n-1}(Q)\right]\bigg\vert_{\mathrm{disc}}=\mathrm{Tr}\left[\rho_R^n(Q)\right]\bigg\vert_{\mathrm{disc}}\,,
\end{equation}
which comes simply from the cyclicity of the trace leading to $\mathrm{Tr}[\sigma_R(Q)]=\mathrm{Tr}[\rho_R(Q)]$. In other words, when $U$ and $U^\dagger$ are inserted on a single-boundary diagram, they do not affect the computation of the trace.
Due to \eqref{eq:relativeUk_n_disconn}, retaining only the fully disconnected contributions, at early times, \eqref{eq:relative-entropy-replica} and the relative entropy \eqref{eq:relative-entropy-replica_lim} are zero, meaning that no symmetry breaking is detected. However, \eqref{eq:relativeUk_n_conn} suggests that a symmetry breaking is detected late after the Page time. In the rest of this subsection, we derive explicit expressions for the late-time non-vanishing relative entropy in different statistical ensembles.

To obtain the relative entropy, we need the contributions from all replica
contractions. In the planar limit these are labeled by non-crossing
permutations $\tau\in \mathrm{NC}_n\subset S_n$. Let $n_i$ denote the length
of the $i$-th cycle of $\tau$ and $C(\tau)$ the number of cycles: for each contraction, the corresponding replicated
geometry decomposes into $C(\tau)$ connected components of lengths $n_i$.
The cyclic permutation implementing the replica trace is denoted by $\eta$, and
$k^{C(\eta^{-1}\circ\tau)}$ counts the closed brane-flavor index loops.

Let us preliminarily consider $\mathrm{Tr}\,\rho_R^n(Q)$.
The contribution of a given $\tau$ to $\mathrm{Tr}\,\rho_R^n(Q)$ can be written as
\begin{equation}
\zeta(\tau)=\frac{(k\dim Q)^{C(\eta^{-1}\circ\tau)}}
{\big(k Z_{1,\mathrm{JT}}\dim Q\,e^{-\beta \mathcal{C}(Q)}\big)^{n}}
\prod_{i=1}^{C(\tau)}Z_{n_i,\mathrm{JT}}\,z_{n_i,G}(Q),
\qquad
z_{n,G}(Q)=\frac{Z_{n,G}(Q)}{(\dim Q)^n}.
\label{eq:Wtau}
\end{equation}
where $Z_{n_i,G}(Q)$ is the BF partition function of a connected component of length $n_i$, given in \eqref{eq:fullyconnectedBFpartition}.
We now go back to the first term on the right-hand side of \eqref{eq:relative-entropy-replica} and, by cyclicity of the trace, we reshuffle it as
\begin{equation}
\mathrm{Tr}\!\left[\rho_R(Q)\,\sigma_R^{\,n-1}(Q)\right]
=\mathrm{Tr}\!\left[U^\dagger\rho_R(Q)U\,\rho_R^{\,n-1}(Q)\right]
=\mathrm{Tr}\!\left[\sigma_R'(Q)\,\rho_R^{\,n-1}(Q)\right].
\label{eq:reshuffle}
\end{equation}
In the replicated geometry associated with a given contraction, the sheet carrying $\sigma_R'(Q)$ is distinguished since $U$ and $U^\dagger$ act on
the brane-flavor indices at its two ends. Let $n_1$ be the length of the cycle
of $\tau$ containing this sheet. The weights $\zeta(\tau)$ are unchanged by this
insertion, except for the flavor loops through $U$ and $U^\dagger$. There are two possibilities. 
When $n_1=1$,
the sheet is an isolated one-boundary component. Its two flavor
indices are contracted with each other, so $U$ and $U^\dagger$ lie on the same
loop and give $U^\dagger U=\boldsymbol  1$. The weight $\zeta(\tau)$ is completely unchanged and no factor $c$
appears. On the other hand, if $n_1>1$, the sheet belongs to a longer component, and its two flavor
indices lie on two different loops. Each of these closes on a $U$ or a
$U^\dagger$, and the factor $k^2$ of the two loops is replaced by
$|\mathrm{Tr}\,U|^2=c(U)\,k^2$. The weight is multiplied by $c(U)$, independently
of $n_1$ and of the rest of $\tau$, as in \eqref{eq:relativeUk_n_conn}.
Thus, we can write
\begin{equation}
\mathrm{Tr}\!\left[\rho_R(Q)\sigma_R^{\,n-1}(Q)\right]
=\sum_{\substack{\tau\in \mathrm{NC}_n\\ n_1=1}}\zeta(\tau)
+c(U)\sum_{\substack{\tau\in \mathrm{NC}_n\\ n_1\ge2}}\zeta(\tau)
\equiv A_n+c\,B_n .
\label{eq:AB}
\end{equation}
The two sums are fixed as follows. For $U=\boldsymbol 1$ we have $c(U)=1$ and
$\sigma_R(Q)=\rho_R(Q)$, so $A_n+B_n=\mathrm{Tr}\,\rho_R^n(Q)$. For $A_n$, the isolated
sheet has no contraction with the others, so, since $\mathrm{Tr}\,\rho_R(Q)=1$,
the contribution is simply its average, i.e. the identity on the $k\dim Q$-dimensional space
$\boldsymbol 1/(k\dim Q)$.
The term $A_n$ corresponds to those $\tau$ leaving the first sheet fixed, i.e. $\tau(1)=1$. Removing the first sheet whose contribution is $\boldsymbol 1/(k\dim Q)$, we are left with all non-crossing permutations $\mathrm{NC}_{n-1}$ of the remaining $n-1$ sheets preserving the number of flavor loops. The remaining $n-1$ sheets therefore sum to
$\mathrm{Tr}\,\rho_R^{\,n-1}(Q)$, and
\begin{equation}
A_n=\frac{1}{k\dim Q}\,\mathrm{Tr}\,\rho_R^{\,n-1}(Q),\qquad
B_n=\mathrm{Tr}\,\rho_R^{\,n}(Q)-A_n .
\end{equation}
Plugging these expressions in \eqref{eq:AB} gives
\begin{equation}
\mathrm{Tr}\!\left[\rho_R(Q)\sigma_R^{\,n-1}(Q)\right]
=\frac{1-c(U)}{k\dim Q}\,\mathrm{Tr}\!\left[\rho_R^{\,n-1}(Q)\right]
+c(U)\,\mathrm{Tr}\!\left[\rho_R^{\,n}(Q)\right].
\label{eq:6.20}
\end{equation}
This is the same structure as the relative term in \cite{Kudler-Flam:2022jwd}: here, we have generalized it to the comparison between two  fixed-charge reduced density matrices. The result holds for any $Q$ and in the planar limit.

Given the similarity with the result in \cite{Kudler-Flam:2022jwd}, we follow their approach and use \eqref{eq:6.20} in the resolvent formula for the symmetry-resolved relative entropy \eqref{eq:relative-entropy-replica_lim}. We obtain 
\begin{align}
    \label{eq:RelativeEntropyWCM}
    S(\rho_R(Q)\Vert\sigma_R(Q))=-(1-c(U))\int_0^\infty d\lambda D_Q(\lambda)\left(\frac{1}{k\dim Q}-\lambda\right)\log \lambda\,,
\end{align}
where $D_Q(\lambda)$ is the fixed-charge sector eigenvalue density \eqref{eq:SReigenvaluedensity}, i.e. the eigenvalue density of $\rho_R(Q)$. This is due to the fact that \eqref{eq:6.20} holds for a fixed-charge sector.
The computation of $D_Q(\lambda)$ is discussed in Sec.\,\ref{sec:PSSY_symmetry}. We exploit those results to study the relative entropy \eqref{eq:RelativeEntropyWCM} in different statistical ensembles of the charged PSSY model.

We start from the canonical ensemble, where we apply the same approximations as for the symmetry-resolved entanglement entropy in Sec.\,\ref{subsec:canonical}. Similar to the analysis of the entanglement entropy, we again expect that the relative entropy in the canonical ensemble differs from the microcanonical one after the Page time. Since the canonical expression after the Page time is not derived in 
\cite{Kudler-Flam:2022jwd}, in the following we perform the computation.

For notational convenience, we change variables compared to Sec.\,\ref{sec:PSSY_symmetry}, defining 
\begin{align}
    E=\frac{s^2}{2},\qquad
    \varrho(s)=s\,\theta_{\mathrm{JT}}(s^2/2) =\frac{s}{2\pi^2}\sinh(2\pi s)\,.
\end{align}
Furthermore, we introduce the helpful combinations
\begin{equation}
    K_Q=k\dim Q\,,\qquad
    \varrho_Q(s)=(\dim Q)^2e^{S_0}\varrho(s)\,,\qquad
    w_Q(s)=\frac{e^{-\beta s^2/2}y(s^2/2)}{(\dim Q)^2Z_{1,\mathrm{JT}}}\,.
\end{equation} 
Following Appendix F of \cite{Penington:2019kki}, we approximate
\begin{align}
\label{eq:density_evalues_canonical}
D_Q(\lambda)\approx\int_0^{s_{k,Q}}ds\,\varrho_Q(s)\delta\left(\lambda-\lambda_{0,Q}-w_Q(s)\right),
\end{align}
where
\begin{equation}
\label{eq:lambda_0_relentr_Uk_res}
    \lambda_{0,Q} =\frac{1}{K_Q}\int_{s_{k,Q}}^\infty ds\,\varrho_Q(s)w_Q(s)
    =\frac{e^{S_0}}{k\dim Q\,Z_{1,\mathrm{JT}}}\int_{s_{k,Q}}^\infty ds\,\varrho(s)e^{-\beta s^2/2}y(s^2/2).
\end{equation}
The thermal cutoff $s_{k,Q}$ is defined implicitly via
\begin{align}
\label{eq:k_canonical}
    k=\dim Q\,e^{S_0}\int_0^{s_{k,Q}}ds\,\varrho(s).
\end{align}
This approximation amounts to choosing a cutoff in the domain of eigenvalues so that the number of states in each charge sector is exactly $k \dim Q$, and uniformly distributing the Boltzmann weight of the eigenvalues which are left out from the new domain. All the expressions \eqref{eq:density_evalues_canonical}-\eqref{eq:k_canonical} can be alternatively obtained by performing the substitutions  \eqref{eq:replacement_densityQ} in the computation of \cite{Penington:2019kki}.

Plugging \eqref{eq:density_evalues_canonical} into \eqref{eq:RelativeEntropyWCM}, we obtain
\begin{align}
        \label{eq:SRrelentr_int}
        S\!\left(\rho_R(Q)\middle\Vert\sigma_R(Q)\right)\simeq(1-c(U))\int_0^{s_{k,Q}}ds\,\varrho_Q(s)\left[\lambda_{0,Q}+w_Q(s)-\frac{1}{K_Q}\right]\log\left[\lambda_{0,Q}+w_Q(s)\right]\,,
\end{align}
which can be further rewritten as
\begin{align}
    \label{eq:RelEApprox}
        S\!\left(\rho_R(Q)\middle\Vert\sigma_R(Q)\right) \simeq(1-c(U))\left[-S_R(Q)-\frac{1}{K_Q}\int_0^{s_{k,Q}}ds\,\varrho_Q(s)\log\left[\lambda_{0,Q}+w_Q(s)\right]\right].
\end{align}
At large $s$ we can approximate $\varrho(s)\approx\frac{s}{4\pi^2}e^{2\pi s}$, which allows to rewrite the leading contribution to the cutoff equation as
\begin{align}
    \frac{k}{\dim Q e^{S_0}}\approx \frac{s_{k,Q}e^{2\pi s_{k,Q}}}{8\pi^3}.
\end{align}
This transcendental equation is formally solved by the Lambert-$W$ function as \cite{Penington:2019kki}
\begin{align}
    s_{k,Q}\approx\frac{1}{2\pi}W\left(16\pi^4 \frac{k}{\dim Q e^{S_0}}\right).
\end{align}
In the late-time regime after the Page time, i.e. $k\gg \dim Q e^{S_0}$, we can asymptotically expand the $W$-function in its argument, obtaining
\begin{align}
    s_{k,Q}\approx \frac{1}{2\pi}\left[ \log\frac{k}{\dim Q e^{S_0}}-\log \log\frac{k}{\dim Q e^{S_0}} + \mathcal{O}(1) \right].
\end{align}
In the same regime, far beyond the Page time and when the cutoff lies beyond the thermally populated energies, the scaling in \eqref{eq:lambda_0_relentr_Uk_res} allows us to neglect $\lambda_{0,Q}$ with respect to $w_Q(s)$ in the logarithm in \eqref{eq:RelEApprox}. By defining
\begin{align}
    L_Q=\log\frac{k}{\dim Q\,e^{S_0}},
\end{align}
and using also that, as discussed in Sec.\,\ref{subsec:canonical}, $S_R(Q)$ saturates to \eqref{eq:ScanQ} at late times we obtain within our approximations
\begin{align}
    \label{eq:latetimerelentr_can}S\!\left(\rho_R(Q)\middle\Vert\sigma_R(Q)\right)\simeq(1-c(U))\left[\frac{\beta}{8\pi^2}L_Q^2\right]+\mathrm{subleading}.
\end{align}
When applied to total reduced density matrices via the resummation \eqref{eq:relativeentropydecomp}, this computation provides a more refined derivation of the asymptotic $(\log k)^2$ scaling from \cite{Kudler-Flam:2022jwd}. On the other hand, when considering fixed-charge reduced density matrices, as in the case of our interest, it gives the same asymptotic growth as $(\log k)^2$ much later than the Page time.

We now move to the computation in the microcanonical ensemble.
In this case, we have to plug the symmetry-resolved eigenvalue density \eqref{eq:microdensitystates} derived before into \eqref{eq:RelativeEntropyWCM}. Also for this ensemble, it is convenient to define the auxiliary quantities
\begin{equation}
    N_Q=(\dim Q)^2e^{S_{\rm micr}(E_*,Q)}\,,
    \qquad
    \kappa_Q=\frac{K_Q}{N_Q}=\frac{k}{\dim Q\,e^{S_{\rm micr}(E_*,Q)}}\,.
\end{equation}
After performing the integral and some algebra, we obtain
\begin{align}
        \label{eq:relativeentropy_micro}S\!\left(\rho_R(Q)\middle\Vert\sigma_R(Q)\right)=
    \begin{cases}
        (1-c)\left[1+\dfrac{\kappa_Q}{2}+\dfrac{1-\kappa_Q}{\kappa_Q}\log(1-\kappa_Q)\right],&0<\kappa_Q<1,\\[6pt]
        \dfrac32(1-c),&\kappa_Q=1,\\[4pt]
        \infty, &\kappa_Q>1.
    \end{cases}
\end{align}
The three branches which are identified by different rescaled time windows originate from the presence of Heaviside theta functions in \eqref{eq:microdensitystates}. 
The divergence in \eqref{eq:relativeentropy_micro} after the Page time has a simple interpretation. In the the late-time regime, the fixed-charge reduced density matrix in the microcanonical ensemble is rank deficient \cite{Kudler-Flam:2022jwd}. A generic $U(k)$ rotation changes its support, and therefore the support of $\rho_R(Q)$ is no longer contained in the support of $\sigma_R(Q)=U \rho_R(Q) U^\dagger$. Since the relative entropy has the general property
\begin{align}
    \operatorname{supp}\rho_R(Q)\not\subseteq\operatorname{supp}\sigma_R(Q) \quad\Longrightarrow\quad S\!\left(\rho_R(Q)\middle\Vert\sigma_R(Q)\right)=\infty,
\end{align}
the late-time behavior in \eqref{eq:relativeentropy_micro} is consistent.

\begin{figure}
  \centering
  \includegraphics[scale=0.45]{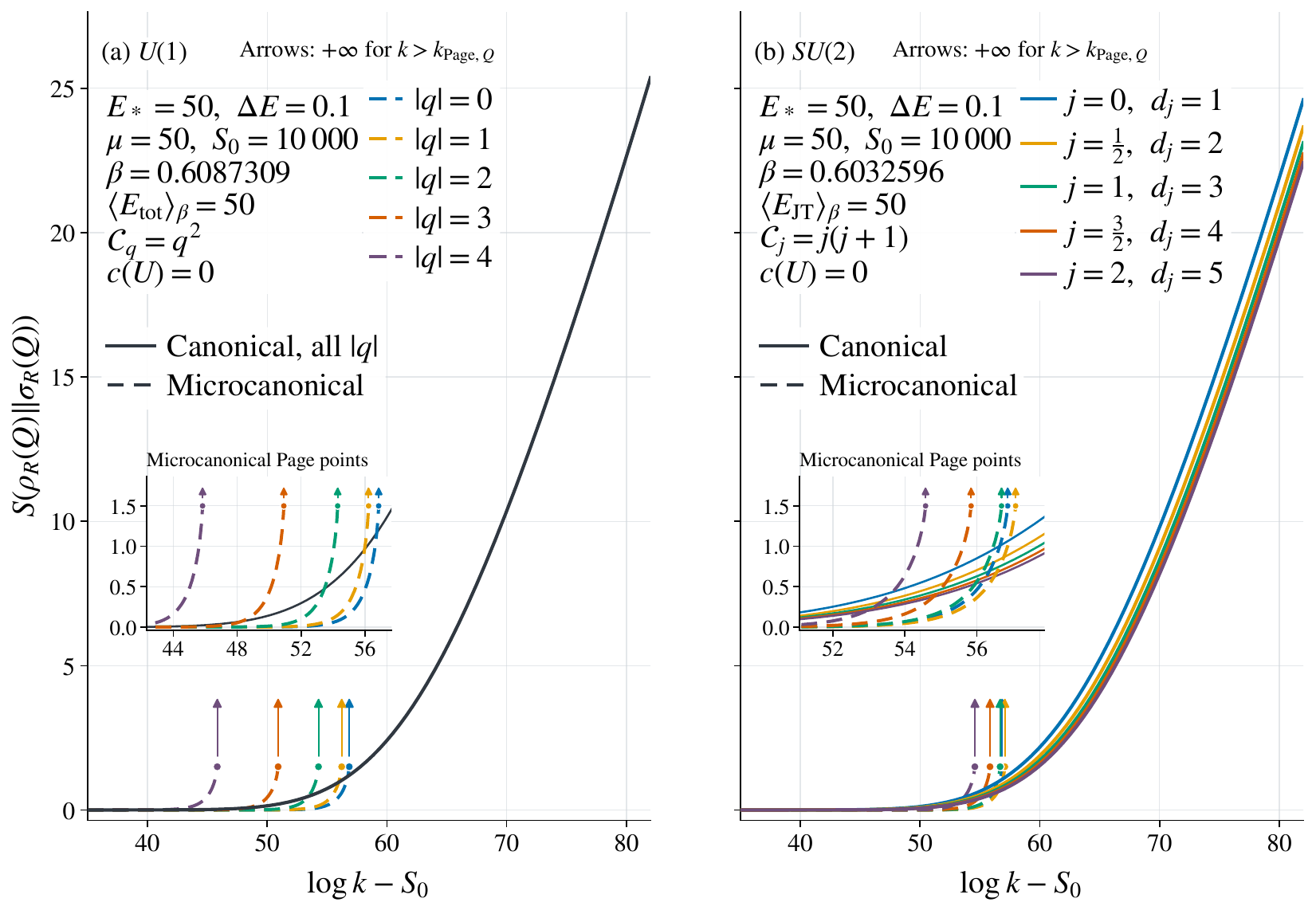}
  \caption{
Relative entropy \eqref{eq:relative-entropy-replica_lim} between two fixed-charge reduced density matrices differing by a $U(k)$ transformation. The curves are plotted as functions of the shifted time $\log k -S_0$ and reported for an exemplary set of parameters, a fixed choice of $U\in U(k)$, and various charge sectors. In the left panel, the gauge group of the charged PSSY model is $\mathrm{U}(1)$, while in the right panel $G=\mathrm{SU}(2)$. Each panel shows both the results in the canonical ensemble (solid curves) and the microcanonical one (dashed curves), \eqref{eq:SRrelentr_int} and 
  \eqref{eq:relativeentropy_micro} respectively. The microcanonical curves stop growing when they reach the regime $\kappa_Q>1$, with the arrows pointing upward indicating the divergence.
}
\label{fig:relativeentropy}
\end{figure}

The behavior of the relative entropy \eqref{eq:relative-entropy-replica_lim} as a function of $\log k-S_0$ for the charged PSSY model both in the canonical and microcanonical ensemble is shown in Fig.\,\ref{fig:relativeentropy}. The curves are obtained for the choice of parameters displayed in the panels, different charge sectors and for a transformation $U\in U(k)$ such that $c(U)=0$. In the left panel, the gauge group is $G=\mathrm{U}(1)$, while in the right panel $G=\mathrm{SU}(2)$. In both the panels, the relative entropy in the canonical ensemble \eqref{eq:SRrelentr_int} (solid curves) and that in the microcanonical ensemble \eqref{eq:relativeentropy_micro} (dashed curves) are shown. The upward arrows indicate the Page time, at which the microcanonical relative entropy diverges due to $\kappa_Q>1$.

We can appreciate and understand the rank deficiency of the microcanonical fixed-charge reduced density matrix from a random matrix theory perspective.
We denote the number of black hole states per dimension of the irreducible representation as 
\begin{align}
    m_Q=\frac{N_Q}{\dim Q} =\dim Q\,e^{S_{\rm micr}(E_*,Q)}\,,
\end{align}
and we construct

\begin{equation}
  \Phi(Q)=\frac{X_QX_Q^\dagger}{\operatorname{Tr}(X_QX_Q^\dagger)}
  \,,\qquad
  X_Q\in\mathbb{C}^{k\times m_Q}  \,,
\end{equation}
where the entries of the rectangular matrix $X_Q$ are independent complex random variables.
Taking also into account that any realization of the fixed-charge reduced density matrix has to satisfy the gauge constraint, we can write $\rho_R(Q)$ as
\begin{align}
\rho_R(Q)=\Phi(Q)\otimes\frac{\boldsymbol{1}_{V_Q}}{\dim Q}\,,
\end{align}
whose rank is almost surely
\begin{align}
    \operatorname{rank}\rho_R(Q)=\dim Q\,\min(k,m_Q)=\min(K_Q,N_Q).
\end{align}
The number of zero eigenvalues is, therefore,
\begin{align}
    n_0=\max(K_Q-N_Q,0).
\end{align}
Thus, for $K_Q>N_Q$, or, equivalently, $\kappa_Q>1$, a generic $U(k)$ rotation changes the support and gives an infinite relative entropy, consistently with \eqref{eq:relativeentropy_micro}.

On the other hand, in the canonical ensemble, we find a finite relative entropy even after the transition due to the unboundedness of the energy spectrum. In terms of the random fixed-charge reduced density matrix whose entries now run over all energy states, this means
\begin{align}
    \rho_{R}(Q)=\frac{X_Q\Lambda_QX_Q^\dagger}{\mathrm{Tr}X_Q\Lambda_QX_Q^\dagger}\otimes\frac{\boldsymbol{1}_{V_Q}}{\dim Q}
\end{align}
where $\Lambda_Q$ contains the Boltzmann weights. Thus, even after the Page time
\begin{align}
    \mathrm{rank}\,\rho_R(Q)=K_Q\,,
\end{align}
leading to the absence of zero eigenvalues and a finite relative entropy.

\subsection{Measuring symmetry breaking via entanglement asymmetry}
\label{subsec:asymmetry}

Previously, we have observed that $U(k)$ is broken at the level of the fixed-charge reduced density matrix. To quantify this symmetry breaking more precisely, we compute the entanglement asymmetry \eqref{eq:EAsy_def} of $\rho_R(Q)$ with respect to $U(k)$. For this purpose, we have to compute the symmetrization of $\rho_R(Q)$ by averaging over the group $U(k)$. Using the  Haar measure normalized to one, i.e. $\int_{U(k)}dU=1$ and the representation \eqref{eq:factorized_rep} for the fixed-charge reduced density matrix, we find
\begin{equation}
\label{eq:symmetrized_RDM}
    \bar{\rho}_R(Q)=\int_{U(k)}dU\,(U\otimes\boldsymbol{1}_{V_Q})\rho_R(Q)(U^\dagger\otimes\boldsymbol{1}_{V_Q})
    =\frac{\boldsymbol{1}_k}{k}\otimes\frac{\boldsymbol{1}_{V_Q}}{\dim Q}\,,
\end{equation}
where we have exploited the identity
\begin{align}
    \int_{U(k)}dU\,U\vert i\rangle\langle j\vert U^\dagger=\frac{\delta_{ij}}{k}\boldsymbol{1}_k\,.
\end{align}
The symmetrization is performed for the normalized density matrix in each realization. Consequently, the result is exact and does not require an ensemble average or a planar approximation. The moments and von Neumann entropy of \eqref{eq:symmetrized_RDM} are simply
\begin{equation}
    \operatorname{Tr}\bar{\rho}_R(Q)^n=(k\dim Q)^{1-n}\,,
    \end{equation}
    and
    \begin{equation}
    \label{eq:entropy_symmRDM}
    S(\bar{\rho}_R(Q))=\log(k\dim Q)\,,
\end{equation}
which do not receive corrections from replica wormholes. In other words, the replica wormholes affect only the entropy of the unsymmetrized density matrix, i.e. the second term on the right-hand side of \eqref{eq:EAsy_def}.

Using \eqref{eq:entropy_symmRDM} into \eqref{eq:EAsy_def}, the entanglement asymmetry of $\rho_R(Q)$ is given by
\begin{equation}
    \label{eq:U_kAsy}
    \Delta S_R(Q)=S(\bar{\rho}_R(Q))-S_R(Q)=\log(k\dim Q)-S_R(Q).
\end{equation}
Let us comment this result. At early times, according to \eqref{eq:SRdisc}, the symmetry-resolved entanglement entropy is given by $\log (k\dim Q)$ meaning that $\Delta S_R(Q)$ is initially vanishing when only the disconnected saddle is retained. After the Page time, $S_R(Q)$ saturates as a function of $k$, and the entanglement asymmetry grows as $\log k$.
This finding can be physically explained by saying that, at early time, the collected radiation is not enough to detect the symmetry breaking and therefore the breaking of $U(k)$ cannot be detected. After the Page time, we have enough information to establish the breaking of the global symmetry, as expected for models of quantum gravity \cite{Misner:1957mt,Polchinski:2003bq,Banks:2010zn, Harlow:2018jwu,Harlow:2020bee}.
Our result exhibits the same phenomenology discussed in \cite{Ares:2023ggj}, where the entanglement asymmetry has been computed for Haar random states. In the system considered in the present paper, we have added explicit contributions from a gravity model via the JT gravity action.  

\begin{figure}
  \centering
  \includegraphics[scale=0.45]{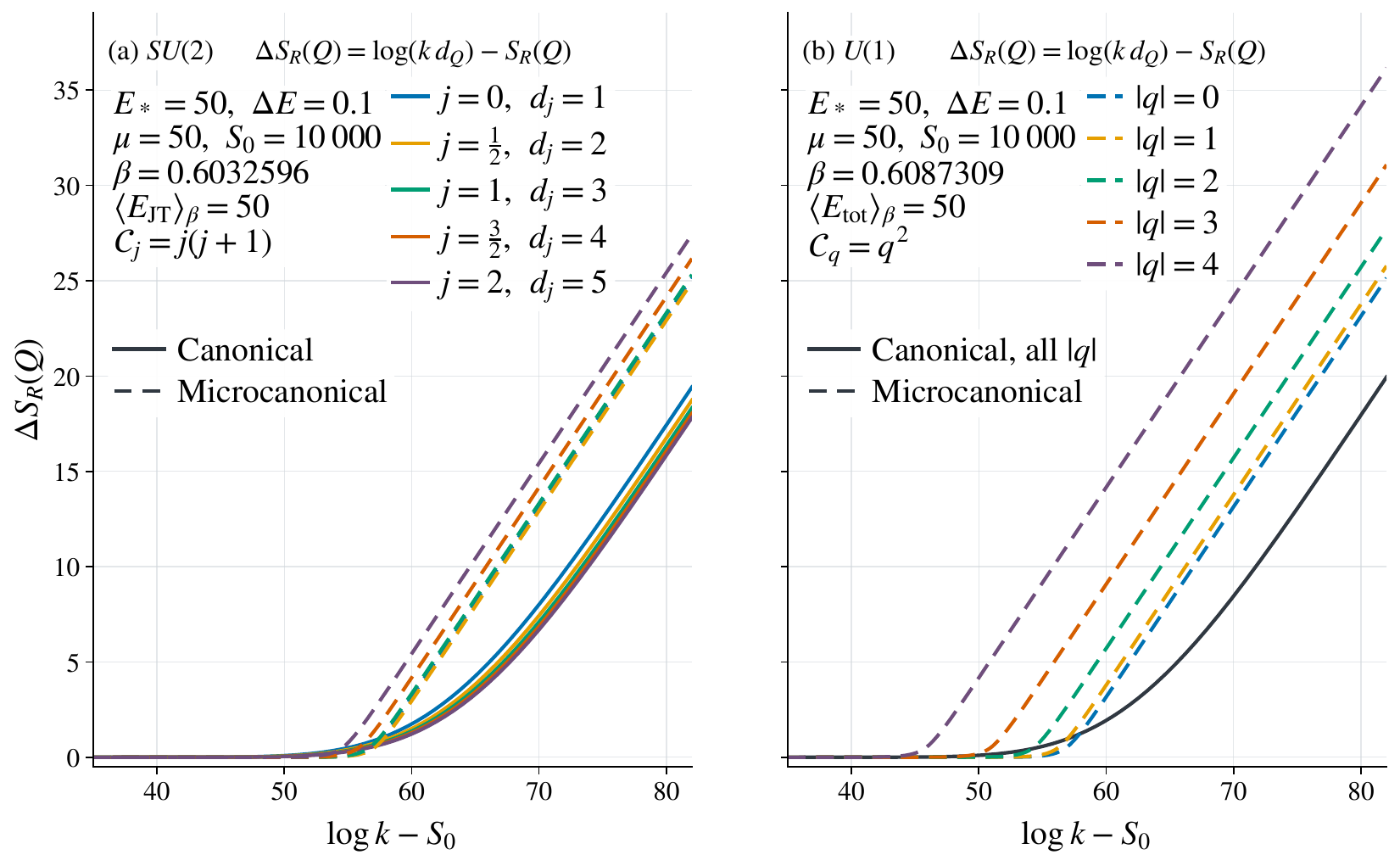}
  \caption{
  Entanglement asymmetry \eqref{eq:U_kAsy} of the fixed-charge reduced density matrix in the charged PSSY with gauge groups  $\mathrm{SU}(2)$ (left panel) and $\mathrm{U}(1)$ (right panel). The curves are plotted as functions of the shifted time $\log k -S_0$ and reported for an examplary set of parameters and various charge sectors. Each panel shows both the results in the canonical ensemble (solid curves) and the microcanonical one (dashed curves), where $S_R(Q)$ is computed in Sec.\,\ref{subsec:canonical} and 
  Sec.\,\ref{subsec:microcanonical} respectively.
}
\label{fig:easymmetry}
\end{figure}

The two regimes of the entanglement asymmetry that we have described above can be seen in Fig.\,\ref{fig:easymmetry}, where we show \eqref{eq:U_kAsy} as a function of $\log k-S_0$. We  report $\Delta S_R(Q)$ for selected values of the parameters of the model and various choice of charge sectors. The two panels concern different choices of the gauge group $G$, namely $\mathrm{SU}(2)$ in the left panel and $\mathrm{U}(1)$ in the right one. The second term in \eqref{eq:U_kAsy} is different if we consider the system in the canonical or the microcanonical ensemble. Both the choices are considered in each panel (solid curves for the canonical ensemble, dashed curves for the microcanonical one) and $S_R(Q)$ is computed as explained in Sec.\,\ref{subsec:canonical} and 
  Sec.\,\ref{subsec:microcanonical} respectively.

According to the discussion in Sec.\,\ref{subsec:gauge_invariance}, the average over the surface symmetry group $G_S$
or the protected $U(\dim Q)$ factors  leaves the
fixed-charge reduced density matrix unchanged and gives zero entanglement
asymmetry.

Our analysis extends to the total reduced density matrix of the radiation obtained by the direct sum of all the fixed-charge contributions. Since the average over the group $U(k)$ does not affect the the gauge sector, the symmetrized total density matrix is given by
\begin{align}
    \bar{\rho}_R=\bigoplus_Q P(Q)\frac{\boldsymbol{1}_k}{k}\otimes\frac{\boldsymbol{1}_{V_Q}}{\dim Q}.
\end{align}
Using that the entanglement asymmetry is a relative entropy, the decomposition \eqref{eq:relativeentropydecomp} and the fact that $\rho_R(Q)$ and $\bar\rho_R(Q)$ both correspond to the same probability $P(Q)$ in the charge sector decomposition of $\rho_R$ and $\bar\rho_R$ respectively, we obtain
\begin{align}
    \Delta S_R=\sum_Q P(Q)\Delta S_R(Q).
\end{align}

We conclude this section with a note on the differences between the entanglement asymmetry and the relative entropy as quantum information measures. In principle, both quantities quantify the loss of the approximate $U(k)$ invariance once quantum gravity corrections are included. However, there are important differences between the two. The main difference lies in the fact that the entanglement asymmetry measures the distance between the symmetrized and non symmetric states, whereas the relative entropy measures the distinguishability between two reduced density matrices which differ by a specific $U(k)$ rotation. Considering a fixed $U(k)$ element, the relative entropy is (in the microcanonical ensemble) particularly sensitive to small eigenvalues and rank deficiencies. 
On the other hand, the computation of the entanglement asymmetry (at least with respect to the $U(k)$ symmetry) amounts to finding the deficit of the entropy of the original state with respect to $\log(k\dim Q)$.
We stress that the $U(k)$ group in the (charged) PSSY model does not
describe a genuine global symmetry of the theory, but rather reflects the invariance of the amplitudes of the disconnected diagrams under unitary rotations of the brane flavor.

We postpone the discussion of the breaking of a more realistic global symmetry in a gravity model including quantum corrections to future work.

\section{Discussion}\label{sec:disc}

In this work, we study how symmetry-sensitive quantum information measures behave when quantum gravitational corrections are included in a model of evaporation of charged semi-classical black holes.
We achieve this by generalizing the PSSY model \cite{Penington:2019kki} via the addition of a gauge constraint with associated symmetry $G$ and the corresponding conserved charge. This extension is described in Sec. \ref{sec:model_def}.
At the level of the subsystem Hilbert space this amounts to adding additional representation and state indices making the full state transforming as a singlet under the group $G_S\simeq G$. To supply the gravity input for computing overlaps and higher moments thereof we couple pure JT gravity to a gauge theory with gauge group $G$ and appropriate boundary conditions on the EOTW brane. 
We choose the gauge theory to be a topological BF type theory, since in the abelian case this model describes a sector of near-extremal Reissner–Nordström black holes, and, more generally, pure JT gravity can also locally be formulated as a BF model with $SL(2,\mathbb{R})$ symmetry.
The boundary conditions we impose on the scalar $B$-field and the gauge potential $A_\mu$  allows the states to be labeled by irreducible representations of the gauge group and, thus, the black hole subsystem can be found in different charge sectors.
In this model, the reduced density matrix of the radiation subsystem decomposes into fixed subregion charge sector.

The moments of the fixed-charge reduced density matrix of the radiation subsystem can be computed generalizing the approach from \cite{Penington:2019kki}. We discuss the technical aspects of the computations in Sec.\,\ref{subsec:leading_entropies} and Appendix \ref{appendix-n2n3}, providing explicit expressions for the early and late time symmetry-resolved entanglement entropies of the radiation in \eqref{eq:SRdisc} and \eqref{eq:SRconn1} respectively.
To obtain the expression of the symmetry-resolved entanglement entropy at any value of the time parameter $\log k$, in Sec. \ref{subsec:resolvent} we generalize the resolvent method in \cite{Penington:2019kki} to a fixed-charge block of the reduced density matrix, finding the eigenvalue density of that individual block. This symmetry-resolved resolvent method recovers the symmetry-sector decomposition of the entanglement entropy \eqref{eq:EEDecomp}.

We study the symmetry-resolved entanglement entropy for the system in the canonical and microcanonical ensemble in Secs.\,\ref{subsec:canonical} and \ref{subsec:microcanonical} respectively.
The symmetry-resolved entanglement entropy in the  microcanonical ensemble gives a direct state-counting interpretation of the Page time. The fixed-charge radiation Hilbert space has dimension $k\dim Q$, while the number of available black hole states is $(\dim Q)^2e^{S_{\rm micr}(E_*,Q)}$. Equating these two dimensions gives $k_{\mathrm{Page}}=\dim Qe^{S_{\rm micr}(E_*,Q)}$, which crucially depends on the considered charge sector. 
Interestingly, this is in qualitative agreement with the findings in \cite{Murciano:2022lsw}, where the black hole was modeled to be described by Haar random states with $\mathrm{U}(1)$ symmetry.
The fixed-charge sector Page time does not behave monotonically with $\dim Q$. Indeed, the Casimir of the gauge group $\mathcal{C}(Q)$ now competes with the energy of the JT gravity sector. Increasing $\mathcal{C}(Q)$ reduces the number of available JT gravity states, while increasing $\dim Q$ enhances the number of states in the full charge sector. On the other hand, the symmetry-resolved entropy in the canonical ensemble depends only on the charge sector by the dimensionality of the irreducible representation $Q$. Consequently, the canonical Page time increases monotonically with $\dim Q$, as we can see in Fig.\,\ref{fig:SU2canonical}. 
For $G=\mathrm{U}(1)$, where $\dim Q=1$ in any charge sector, we have exact equipartition of the symmetry-resolved entanglement entropy in the canonical ensemble. This is not the case in the microcanonical ensemble, where we find a smaller Page times and lower saturation values $S_{\mathrm{micr}}(E_*,Q)$ as the charge $Q\in \mathbb{Z}$ increases.  For non-abelian groups such monotonic behavior is not guaranteed, as we demonstrate in Fig.\,\ref{fig:U1_SU2microcanonical} by comparing $G=\mathrm{SU}(2)$ and $G=\mathrm{U}(1)$. A thorough analysis for the (symmetry-resolved) entanglement entropy in the presence of the abelian gauge group $G=\mathrm{U}(1)$ is reported in Sec.\,\ref{subsec:U(1)}. In comparing the results for the two statistical ensembles, once the parameters are chosen such that the saturation values match, we observe that the main corrections due to the temperature in the canonical ensemble appear around the Page time (see Fig.\,\ref{fig:SU2matched}).

In Sec.\,\ref{subsec:emission}, we leverage the state counting in the charged
PSSY model in the microcanonical ensemble with a $\mathrm{U}(1)$ gauge symmetry
to develop an entropic argument establishing whether charged or neutral
emission of the black hole is favored.
Under the assumption of quasi-static evaporation, we derive a criterion for when
the emission of charged Hawking quanta dominates over that of neutral ones.
While the full answer ultimately depends on the microscopic details of how the
radiation is coupled to the operators that carry energy and charge away from the
black hole, the microcanonical state counting reveals two distinct effects.
First, comparing the emissions at the same energy $\omega$, we find that a discharge process of an initially charged black hole leaves more final states available than neutral emission. This preference in the state counting does not by itself determine whether the black hole moves away from extremality. The latter requires the released Casimir energy $\Delta\mathcal{C}$ to exceed the emitted energy $\omega$. Second, for a black hole which has initial $\mathrm{U}(1)$ charge $q=0$, neutral emission leaves more final states available than charged emission at the same $\omega$. 
Although the details depend on the available evaporation channels near extremality, state counting obtained from the microcanonical symmetry-resolved Page curves reveals a clear entropic bias toward discharge near extremality, compatible with results in the literature \cite{Brown:2024ajk, Rakic:2025svg}.

Finally, in Sec.\,\ref{sec:symmetrybreaking} we compute the relative entropy between two reduced states differing by a unitary and the associated entanglement asymmetry in order to grasp the fate of the apparent $U(k)\times U(\dim Q)$ invariance of the fixed-charge reduced density matrix.
The two factors have different origins. The group $U(\dim Q)$ is associated with the possibility of freely choosing a basis in the gauge sector. As discussed in Sec.\, \ref{subsec:gauge_invariance}, since the full state is a singlet in every realization of the ensemble, Schur's lemma forces the density matrix of the BF sector to be proportional to the identity. The $U(\dim Q)$ invariance, just as is the case for the symmetry $G\simeq G_S$, holds before ensemble averaging and remains exact. As a consequence, the relative entropy and the entanglement asymmetry vanish. Since the appearance of unitary irreducible representations of $G$ and $U(\dim Q)$ is a result of enforcing the gauge constraint after a bipartition, these symmetries are not global symmetries of the full theory.

In contrast, the $U(k)$ symmetry is broken by non-perturbative effects as already noted in \cite{Chen:2020ojn} for the relative purity. In Sec. \ref{subsec:Uk_breaking}, we resum the planar contributions for the model in both the microcanonical and canonical ensembles. By using the shifted thermal cutoff approximation, in the canonical case we explicitly derive and report in \eqref{eq:latetimerelentr_can} the asymptotic $(\log k)^2$ growth of the relative entropy between two fixed-charge reduced density matrices differing by a $U(k)$ transformation. The different behavior in the two ensembles is traced back to the support of the fixed-charge reduced density matrix in the two cases, as already discussed in \cite{Kudler-Flam:2022jwd}.

In Sec.\,\ref{subsec:asymmetry}, we contrast the relative entropy for an arbitrary $U(k)$ rotation with the entanglement asymmetry which involves the average of the fixed-charge density matrix over all allowed $U(k)$ rotations of the state.
For the $U(k)$ group action considered here, in each charge sector, the average reduced density matrix is that of a maximally mixed state. Thus, the entanglement asymmetry corresponds to the excess entropy one would obtain when ignoring non-perturbative corrections. As a minor consequence, the entanglement asymmetry remains finite in the microcanonical ensemble, even when the microcanonical relative entropy diverges after Page time.

We see that the symmetry-sensitive quantum information measures studied here, such as symmetry-resolved entaglement entropy and relative entropy, and entanglement asymmetry, can be exploited to gain insight into certain properties of quantum gravity, in particular into the evaporation of charged black holes and the fate of different types of apparent global symmetries as they might appear for reduced density matrices. 
It would be interesting to apply this machinery to more realistic models of charged black hole evaporation and, more generally, quantum gravity. The first concrete example in this direction would be to study a real-time setup, extending the discussion in Sec. \ref{subsec:emission}.
A black hole of initial charge $q$ which starts evaporating has many possibilities to end up in a state of the same or different charge. Furthermore, each possible charge at a given time can in principle be reached by many different sequences of emissions, each contributing to the probability of the black hole being in a specific charge sector. It would be of interest to track the symmetry-resolved entanglement entropies and their associated probabilities of the various allowed charge sectors as time passes and the black hole evaporates, in dependence on the initial mass and charge of the black hole.

{Recently, also other quantum information probes, such as capacity of entanglement, have been considered in this context \cite{Arias:2026dkh, Arias:2026nps}. It would be desirable apply the symmetry resolution to these quantities to study the insights we can extract on black hole evaporation. }

Regarding the
symmetry-resolved relative entropy and the entanglement asymmetry, it would be interesting to test these quantities on a naive global symmetry which is not $k$-dependent and directly tied to the amount of black hole states as the $U(k)$, or not associated to a protected surface symmetry, such as $U(\dim Q)$.
A possible starting point would be to extend the (charged) PSSY model by another term in the action which supplies a global symmetry on the single-boundary geometry which is not protected by a gauge constraint. The most simple extension could be a quantum rotor living on the EOTW brane.
Higher moments of $\rho_R$ could then mix different charge sectors, breaking the symmetry. Calculating the relative entropies and entanglement asymmetry are two complementary approaches to detect and potentially quantify this symmetry breaking by non-perturbative effects.
\st{It remains open whether the entanglement asymmetry or relative entropy for a more conventional global symmetry should saturate for large $k$ or continues growing as we have found in Secs.} \ref{subsec:Uk_breaking} and \ref{subsec:asymmetry}.
\st{As is the case for the symmetry-resolved entanglement entropy, studying all these quantities in a more realistic real-time model could shed light on these aspects.}
{
For a more conventional global symmetry, the entanglement asymmetry was recently computed in \cite{Benini:2026jbf} for an exact $\mathrm{U}(1)$ symmetry of the matter sector of JT gravity coupled to a CFT. As in our analysis, the asymmetry vanishes before the Page time. After it, it first grows linearly in time, which may be seen as the counterpart of our growth with $\log k$, and only at later times, it grows logarithmically in time, as $\tfrac12\log t$. In our model the von Neumann entropy of the symmetrized state, $S(\bar\rho_R(Q))=\log(k\dim Q)$, is given exactly by the disconnected saddle, as in the intermediate regime of \cite{Benini:2026jbf}, where $S(\rho_S)$ is still governed by the saddle with no island. It would be interesting to understand how the two behaviors are connected, for example by testing a $k$-independent global symmetry in the charged PSSY model, as suggested above.}
{On the other hand, island models in which the dressing of charged island operators renders them gauge invariant, while allowing their global charge to be detected in the bath, have been studied in \cite{Geng:2025gns}. This construction implies the existence of a conserved global charge. For an initially symmetric state, one would expect the entanglement asymmetry of the radiation with respect to the exact global symmetry of the combined system to vanish. While how the semiclassical charge of the Hawking radiation depends on the island charge is not known, it would nevertheless be interesting to compute the symmetry-resolved entanglement entropies of the radiation with respect to this global charge, and to investigate whether they exhibit the same equipartition that we find for a gauged $\mathrm{U}(1)$ symmetry in the canonical ensemble in Sec.\,\ref{subsec:U(1)}.}

An insightful application of the entanglement asymmetry is the study of
out-of-equilibrium dynamics \cite{Ares:2022koq,Murciano:2023qrv,Ares:2023kcz,Rylands:2023yzx,Joshi:2024sup}. In that context, it has been found that,
in some cases, the larger the initial symmetry breaking of a system, the faster
it relaxes to a symmetric state. This phenomenon has been dubbed the quantum
Mpemba effect \cite{Ares:2025onj}. It would be interesting to understand whether a similar
question can be addressed in quantum gravitational systems. Preliminary results
were found in \cite{Benini:2024xjv} in a holographic model, but a fully non-perturbative
analysis has not yet been performed.

Finally, it would be interesting to extend the symmetry resolution
to measures of entanglement between different parts of the
radiation subsystem, for example, considering the logarithmic negativity. For the uncharged PSSY model this was already done by \cite{Dong:2021oad}. Their replica calculations can be extended to the charged PSSY model with minor modifications and additional constraints induced by the charge conservation. In the simplest case of $G=\mathrm{U}(1)$, the corresponding decomposition of the partially transposed reduced density matrix is organized by the charge imbalance between the two radiation subsystems \cite{Cornfeld:2018wbg,Murciano:2021djk}.
In the microcanonical ensemble, one could determine whether the charge dependence of the Page time found in \eqref{eq:Pagetimefromresolvent} 
affects the emergence of entanglement between the radiation subsystems and how the corresponding charge-imbalanced negativity depends on their relative sizes.
It would also be interesting to see how the Page time in different charge sectors changes across the various phases established in \cite{Dong:2021oad}, and if the presence of charge possibly introduces new phases. The symmetry-resolved  negativity would further establish the behavior of quantum correlations between distinct parts of the radiation subsystems in the charge sectors where the total radiation has low entanglement with the black hole.

\acknowledgments 

We thank Wayne W. Weng and Jiuci Xu for their support in the initial stages of this project.
We thank Filiberto Ares, Hao Geng, Jonathan Karl and Sara Murciano for helpful discussions and comments. 
The work of GDG is supported by the ERC Consolidator grant (number: 101125449/acronym: QComplexity).  Views and opinions expressed are however those of the author only and do not necessarily reflect those of the European Union or the European Research Council. Neither the European Union nor the granting authority can be held responsible for them.
RM~and~TK~acknowledge the support of the German Research Foundation (DFG) through the Collaborative Research Center ToCoTronics, Project-ID 258499086 (SFB 1170), as well as Germany’s Excellence Strategy through the W{\"u}rzburg-Dresden Cluster of Excellence on Complexity,  Topology and Dynamics in Quantum Matter - ctd.qmat (EXC 2147, Project-ID 390858490). RM furthermore acknowledges hospitality from the Shanghai Institute for Mathematics and Interdisciplinary Sciences (SIMIS), and associated travel support under STCSM Grant 25HB2701900. 


\begin{appendix}

\section{Computational details on the BF model overlaps}\label{appendix-n2n3}

In this appendix, we provide computational details on the BF-model contribution
to the black hole state amplitudes associated with the diagrams with $n=2$ and $n=3$ boundaries. This analysis complements the discussion in Sec.\,\ref{subsec:leading_entropies}, showing that the cut-and-glue
method reproduces the result of the brute-force computation of the fully
connected BF amplitude with $n=2$ boundaries. Moreover, we report the steps for the computation
of the BF amplitude associated with the fully-connected diagram with $n=3$ boundaries, which helps clarify the
result discussed in the main text for generic $n$.

\begin{figure}
\begin{subfigure}{.5\textwidth}
  \centering
  \includegraphics[width=150pt]{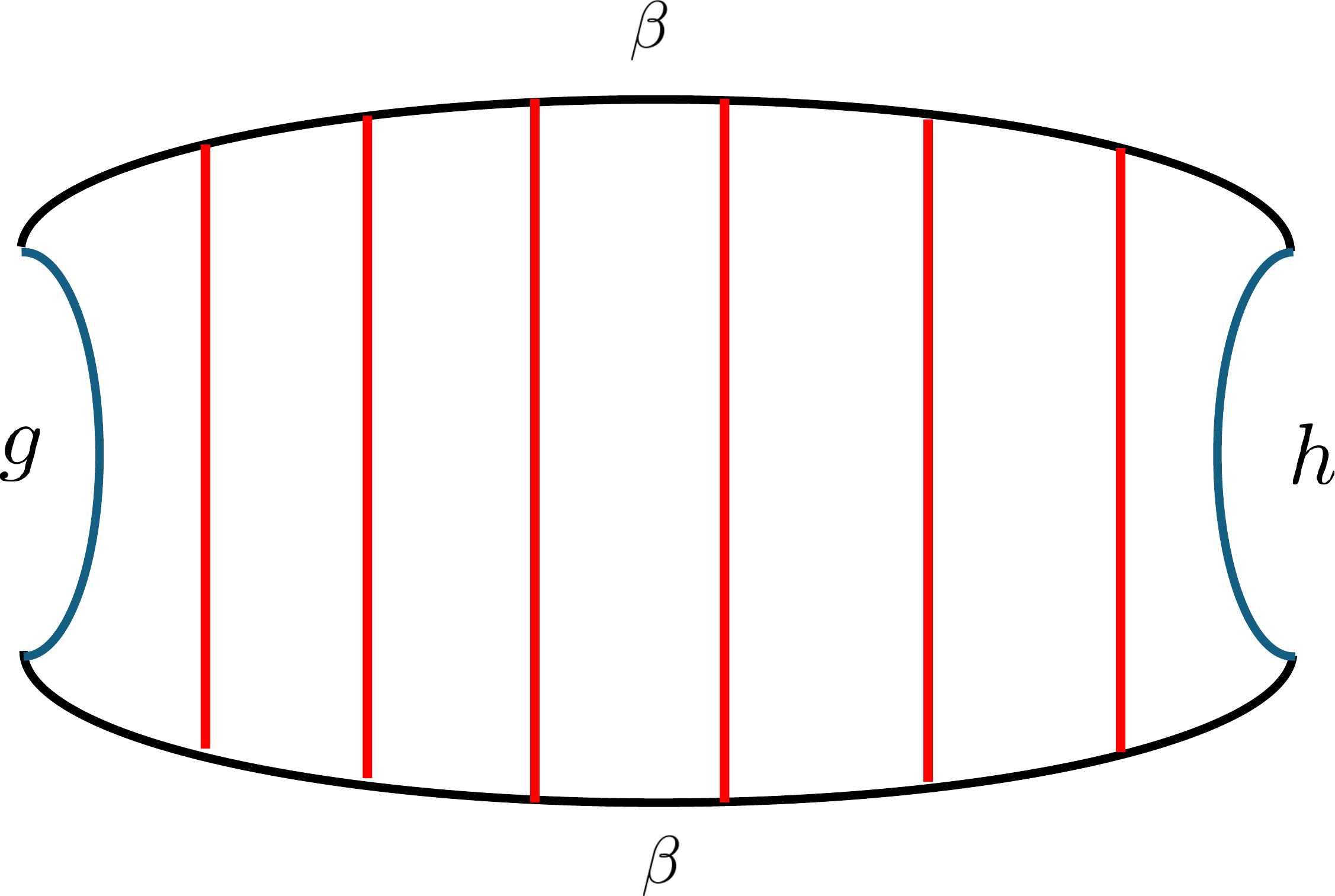}
  \caption{Vertical}
  \label{fig:VerticalSlicing}
\end{subfigure}
\begin{subfigure}{.5\textwidth}
  \centering
  \includegraphics[width=150pt]{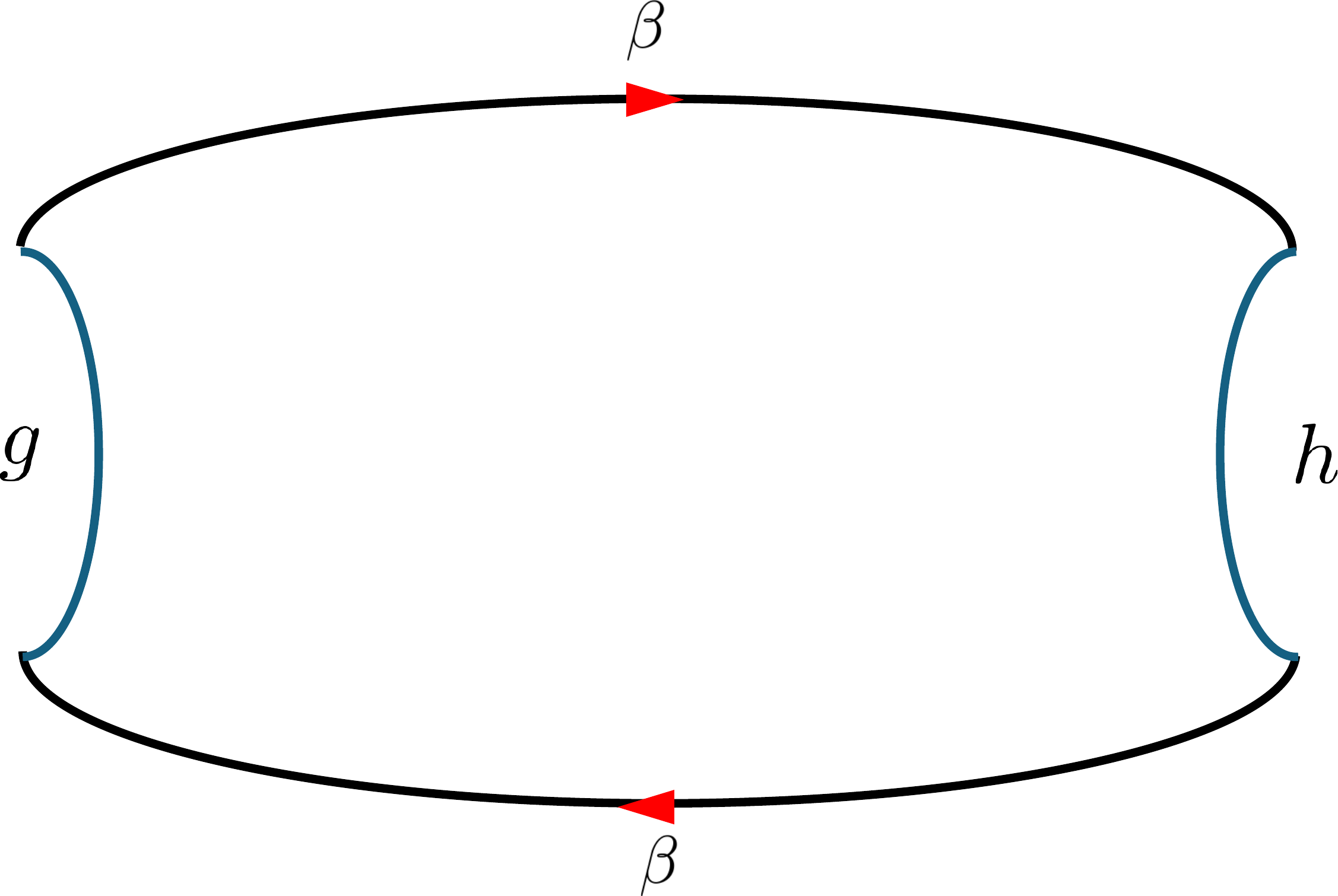}
  \caption{Radial}
  \label{fig:RadialSlicing}
\end{subfigure}
\caption{Comparison of vertical and radial slicing for the scattering of two group elements $g$ and $h$ into each other through Euclidean time evolution.}
\label{fig:Slicings}
\end{figure}

We start from an alternative computation of $\mathcal{Z}_{n,G}(g_1,\dots,g_n)$ in \eqref{eq:FTgroupirreducible representation} with $n=2$ to verify the result found in \eqref{eq:Z2G}. This amplitude can be seen as a the partition function of the BF model on a connected geometry with a group element inserted at each of the two boundaries. For convenience, we fix $g^{-1},\,h\in G$ at the boundaries. 
The computation of the partition function can be though of both in the vertical and in the radial slicing. The two slicings are represented in Fig.\,\ref{fig:Slicings}. In this appendix, we consider the vertical slicing, according to which the partition $Z_2(g^{-1},h)$ can be seen as the scattering in Euclidean time between the two group elements at the boundaries, namely
\begin{align}
    \mathcal{Z}_{2,G}(g^{-1},h)=\langle h\vert e^{-2\beta H}\vert g\rangle\,,
\end{align}
where we have used the basis of eigenstates of the group elements introduced in Sec.\,\ref{sec:model_def}. 
Using the change of basis \eqref{eq:group_element} to the fixed representation eigenstates, we obtain
\begin{align}
   \mathcal{Z}_{2,G}(g^{-1},h)&= \sum_{Q,Q',a,b,c,d} Q_{ab}^*(h)Q'_{cd}(g) \langle Q,a,b\vert Q',c,d \rangle e^{-2\beta\mathcal{C}(Q')}\dim Q'^{\frac{1}{2}}\dim Q'^{\frac{1}{2}}\\
   &=\sum_{Q,a,b}\dim Q\, Q_{ab}(g)Q_{ba}(h^{-1})e^{-2\beta\mathcal{C}(Q)}=\sum_{Q}\dim Q\, \chi_Q(g h^{-1})e^{-2\beta\mathcal{C}(Q)}\,.
\end{align}
Setting $g^{-1}=g_1$ and $h=g_2$ we retrieve \eqref{eq:Z2G}.
The transformation to the fixed charge partition function $Z_{2,G}(Q)$ through \eqref{eq:FTgroupirreducible representation} proceeds as discussed in the main text. This calculation confirms the validity of the cut-and-glue techniques discussed and used in the main text, which become crucial for $n>2$. In what follows, we apply it to show the explicit procedure to obtain the partition function $\mathcal{Z}_3(g_1,g_2,g_3)$ on a connected geometry with a group element on each of the three boundaries and the fixed-charge partition function $Z_{3,G}(Q)$ on the same geometry.

Following the cut-and-glue prescription of Sec.\,\ref{subsec:behaviourlatetimes}, $\mathcal{Z}_3(g_1,g_2,g_3)$ is computed from the contributions of three single-boundary geometries, which read
\begin{align}
    \mathcal{Z}_{1,G}(g_3^{1/2}h_3h_1^{-1}g_1^{1/2}) &=\sum_{Q'}\dim Q' \chi_{Q'}(g^{-1/2}_1h_1h_3^{-1}g^{-1/2}_3)e^{-\beta\mathcal{C}(Q')},
\end{align}
\begin{align}
    \mathcal{Z}_{1,G}(g_1^{1/2}h_1h_2^{-1}g_2^{1/2}) &=\sum_{Q''}\dim Q'' \chi_{Q''}(g^{-1/2}_2h_2h_1^{-1}g^{-1/2}_1)e^{-\beta\mathcal{C}(Q'')},
\end{align}
and
\begin{align}
    \mathcal{Z}_{1,G}(g_2^{1/2}h_2h_3^{-1}g_3^{1/2}) &=\sum_{Q'''}\dim Q''' \chi_{Q'''}(g^{-1/2}_3h_3h_2^{-1}g^{-1/2}_2)e^{-\beta\mathcal{C}(Q''')}.
\end{align}
These correspond to the partition functions of the three geometries represented in Fig.\,\ref{fig:Glue3} starting from the wedge on the top of the figure and continuing in clockwise direction. The gluing is performed multiplying the three contributions and integrating over all the possible choices of the group elements $h_1$, $h_2$ and $h_3$. Expanding all the characters and using \eqref{eq:Schur}, we are left with a single sum over the irreducible representations and $\mathcal{Z}_{3,G}(g_1,g_2,g_3)$ reads
\begin{align}
\nonumber
   &\mathcal{Z}_{3,G}(g_1,g_2,g_3)=\sum_Q(\dim Q)^3 e^{-3\beta\mathcal{C}(Q)}
  \int dh_1\,dh_2\,dh_3\,\; Q_{a_1b_1}(g_1^{-1/2})Q_{b_1c_1}(h_1)Q_{c_1d_1}(h_3^{-1})Q_{d_1a_1}(g_3^{-1/2})\\
    &\times Q_{a_2b_2}(g_2^{-1/2})Q_{b_2c_2}(h_2)Q_{c_2d_2}(h_1^{-1})Q_{d_2a_2}(g_1^{-1/2}) Q_{a_3b_3}(g_3^{-1/2})Q_{b_3c_3}(h_3)Q_{c_3d_3}(h_2^{-1})Q_{d_3a_3}(g_2^{-1/2}).
\end{align}
Performing the integrals amounts to impose $b_1=d_2, c_1=c_2,b_2=d_3,c_2=c_3,b_3=d_1$, and $c_3=c_1$, leading to the expression
\begin{align}
\label{eq:fixedg_n3_conn_app}
    \mathcal{Z}_{3,G}(g_1,g_2,g_3)=\sum_Q \dim Q \chi_Q(g_1^{-1}g_2^{-1}g_3^{-1})e^{-3\beta \mathcal{C}(Q)}\,,
\end{align}
which is \eqref{eq:Zn_conn_g} for $n=3$.
We finally plug \eqref{eq:fixedg_n3_conn_app} in \eqref{eq:FTgroupirreducible representation}, obtaining
\begin{align}
    Z_{3,G}(Q)&=\sum_{Q'} \int dg_1dg_2dg_3\;\dim Q' Q_{aa}(g_1)Q_{bb}(g_2)Q_{cc}(g_3) Q_{de}'(g_1^{-1})Q_{ef}'(g_2^{-1})Q_{fd}'(g_3^{-1})e^{-3\beta\mathcal{C}(Q')}\\
    &=\frac{\delta_{ad}\delta_{ae}\delta_{be}\delta_{bf}\delta_{cf}\delta_{cd}}{\dim Q^2}e^{-3\beta\mathcal{C}(Q)}=\frac{1}{\dim Q}e^{-3\beta\mathcal{C}(Q)}\,,
\end{align}
which, as expected, corresponds to \eqref{eq:fullyconnectedBFpartition} with $n=3$.

\end{appendix}

\bibliographystyle{nb.bst}
\bibliography{Refs}
\end{document}